\documentclass[reprint,aps,prb,twocolumn,superscriptaddress]{revtex4-2}
\usepackage[utf8]{inputenc}
\usepackage{newunicodechar}
\newunicodechar{₁}{$_1$}
\newunicodechar{₂}{$_2$}
\newunicodechar{ℓ}{\ell}
\newunicodechar{₄}{$_4$}
\newunicodechar{₃}{$_3$}
\usepackage{placeins}
\usepackage{graphicx}
\usepackage{amsfonts}
\usepackage{amsmath}
\usepackage{amssymb}
\usepackage{bbm}
\usepackage{blindtext}  

\usepackage{bm}
\usepackage{braket}
\usepackage{bbold}
\usepackage{color}
\usepackage{comment}
\usepackage{hyperref}
\usepackage{latexsym}
\usepackage{multirow}
\usepackage{subfigure}
\usepackage{soul}
\usepackage{tikz}
\usetikzlibrary{decorations.pathreplacing}
\usetikzlibrary{positioning, arrows.meta}
\usepackage{tabularx}
\usepackage{upgreek}
\usepackage{verbatim}
\usepackage{xcolor}
\hypersetup{
    colorlinks=true,
    linkcolor=blue,
    urlcolor=blue,
    filecolor=blue,
    citecolor=blue
    }

\begin{document}
\title{Neural-network-assisted Hamiltonian reconstruction from dynamical spin structure factors of cuprate ladders}

\author{Myron Theocharakis}
\affiliation{Department of Physics and Arnold Sommerfeld Center for Theoretical Physics (ASC),
Ludwig-Maximilians-Universität München, Theresienstr. 37, München D-80333, Germany}
\affiliation{Munich Center for Quantum Science and Technology, Schellingstr. 4, Munich D-80799, Germany}

\author{Hannah Lange}
\affiliation{Department of Physics and Arnold Sommerfeld Center for Theoretical Physics (ASC),
Ludwig-Maximilians-Universität München, Theresienstr. 37, München D-80333, Germany}
\affiliation{Munich Center for Quantum Science and Technology, Schellingstr. 4, Munich D-80799, Germany}
\affiliation{Max-Planck-Institute for Quantum Optics, Hans-Kopfermann-Str.~1, Garching D-85748, Germany}

\author{Tizian Blatz}
\affiliation{Department of Physics and Arnold Sommerfeld Center for Theoretical Physics (ASC),
Ludwig-Maximilians-Universität München, Theresienstr. 37, München D-80333, Germany}
\affiliation{Munich Center for Quantum Science and Technology, Schellingstr. 4, Munich D-80799, Germany}

\author{Annabelle Bohrdt}
\affiliation{Department of Physics and Arnold Sommerfeld Center for Theoretical Physics (ASC),
Ludwig-Maximilians-Universität München, Theresienstr. 37, München D-80333, Germany}
\affiliation{Munich Center for Quantum Science and Technology, Schellingstr. 4, Munich D-80799, Germany}

\date{\today}
\begin{abstract}
The essential low-energy physics of the copper-oxide compounds that exhibit high-temperature superconductivity is widely believed to be governed by effective single-band Hamiltonians with only a handful of microscopic parameters. Yet, these parameters are not known a priori. Spectroscopic measurements such as the dynamical spin structure factor resolve magnetic excitations in momentum and energy and are highly sensitive to such couplings. However, inferring the parameters from a measured spectrum is a hard inverse problem, as every candidate parameter set requires an expensive many-body simulation and distinct sets can produce nearly indistinguishable spectra. Here, we introduce a machine-learning-driven inference pipeline that reconstructs microscopic Hamiltonian parameters from a single measured spectrum. It is based on the following steps: i) Space-filling sampling designs and tensor-network simulations generate a database of spectra, from which ii) a convolutional network distills multi-scale features, iii) a Gaussian process locates the optimal parameters globally, iv) and a differentiable neural surrogate refines them locally. Benchmarked on simulated spectra of doped cuprate ladders with known parameters, the pipeline recovers the couplings of extended Fermi-Hubbard and $t$--$J$ models accurately, although the nearest-neighbor interaction between holes remains difficult to determine from the spin spectrum. Applied to resonant inelastic x-ray scattering data on the cuprate ladder compound Sr$_{14}$Cu$_{24}$O$_{41}$, the pipeline infers parameters in agreement with previous studies of the extended Fermi-Hubbard description, among them an attractive interaction between doped holes, and extends the analysis to $t$--$J$ models that had not been examined in this context. Being agnostic to the model and the probe, the pipeline opens a route to systematic Hamiltonian reconstruction across quantum materials.
\end{abstract}
\maketitle

\section{Introduction}
\label{sec:intro}

Identifying the minimal microscopic model that captures
high-temperature superconductivity in cuprates remains
one of the central open problems in condensed
matter physics~\cite{Keimer2015,Arovas2022}. Despite the structural complexity
of the real materials, it is widely believed that the essential
low-energy physics of these compounds is governed by
a comparably small number of degrees of freedom. Doped holes reside
predominantly on the oxygen $2p$ orbitals, but their strong
hybridization with the surrounding Cu $3d_{x^2-y^2}$ states
binds them into Zhang--Rice singlets centered on the copper
sites~\cite{Zhang1988,Tjeng1997}, collapsing the three-band Emery description~\cite{Emery1987}
to effective single-band models. Depending
on the regime of interest this is either the single-band
Hubbard model or, in the strong-coupling limit $U \gg t$~\cite{Schrieffer1966,Chao1978}, the
$t$--$J$ model. The form of these effective models is deceptively simple.
They are specified by only a handful of parameters,
yet these (few) couplings are not known a priori for a given
material. Their values are decisive as they e.g. fix the magnetic
exchange, set the shape of the excitation spectrum,
and control the strength of the pairing correlations. A
reliable, quantitative determination of these parameters
from experiment is therefore essential for any predictive
theory of the cuprates.

A particularly appealing experimental observable for these couplings is the dynamical spin structure factor $S(q,\omega)$, which resolves the spectrum of magnetic excitations in momentum and energy. This observable is now accessible with increasing precision through resonant inelastic x-ray scattering (RIXS), which has evolved into a powerful momentum-resolved probe with energy resolutions reaching the few-tens-of-meV scale~\cite{RevModPhys.83.705, PhysRevB.99.205130}. One material particularly well suited to such a measurement is Sr$_{14}$Cu$_{24}$O$_{41}$, whose Cu$_2$O$_3$ trellis layer realizes well-separated two-leg ladders, a geometry that is equally convenient for numerical simulation. Recent high-resolution Cu~$L_3$-edge RIXS measurements on this compound by Padma~\textit{et al.}~\cite{Padma2025} exposed a tension with the doped Hubbard ladder, which predicts an intense quasiparticle spin-flip branch that is essentially absent from the experimental data. Reconciling theory and experiment required augmenting the single-band Hubbard model with an attractive nearest-neighbor
interaction, a correction whose magnitude, and the parameter set accompanying it, was obtained by fitting the measured two-triplon dispersion. This raises a more general question. Given a measured $S(q,\omega)$, can the full set of microscopic parameters be inferred systematically?

Answering this question means solving an inverse problem: rather than computing a spectrum from known couplings, one seeks the couplings that reproduce a measured spectrum. This is difficult for two related reasons. First, the only available route from a set of trial parameters to a predicted $S(q,\omega)$ is the forward model, which itself is a demanding numerical calculation. For a doped ladder each evaluation requires computing the ground state, time-evolving it, and Fourier transforming the result. We carry out these steps with matrix-product-state (MPS) methods, specifically the density-matrix renormalization group (DMRG)~\cite{White1992, Schollwoeck2011, syten1} for the ground state and the time-dependent variational principle (TDVP)~\cite{PhysRevB.91.155115, PhysRevLett.107.070601} for the real-time evolution. Exhaustively scanning the parameter space is, therefore, computationally prohibitive even though the ladder geometry of the lattice is convenient for tensor networks simulations. Second, the inverse problem is ill-conditioned. Distinct combinations of parameters can produce nearly indistinguishable spectra, so that the recovered parameters depend sensitively on how the discrepancy between two spectra is quantified.

Machine learning has emerged as a natural tool for such spectroscopic inverse problems. Convolutional networks trained on simulated spectra have been used to discriminate between candidate spin models in inelastic neutron scattering, and
a sequence of works has combined autoencoder-based feature compression with generative forward surrogates to extract continuous Hamiltonian parameters, notably for spin-ice materials studied by Samarakoon~\textit{et  al.}~\cite{Samarakoon2020}. More recently, Chitturi~\textit{et al.}~\cite{Chitturi2023} represented $S(q,\omega)$ implicitly
with a sinusoidal coordinate network (SIREN)~\cite{Sitzmann2020}, yielding a differentiable forward model whose gradients drive parameter estimation directly, while deep-kernel Gaussian-process surrogates have been developed to
interpolate spectral functions across parameter space with high data efficiency~\cite{jantre2026dataefficientsurrogatemodelingspectral}. 

\begin{figure*}[t]
    \centering
    \input{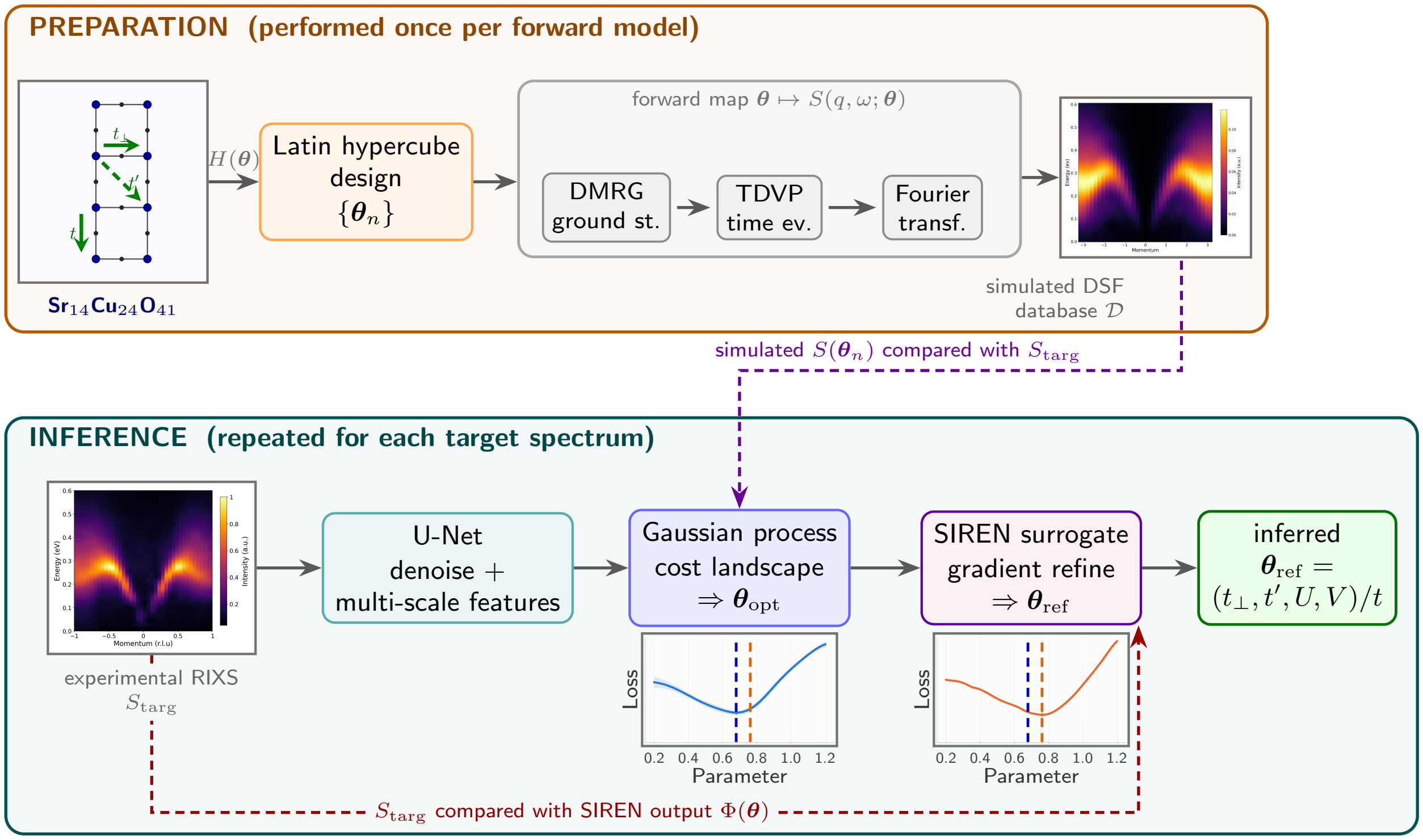}
    \caption{Overview of the inference pipeline.
    \textbf{Upper panel (preparation)} is executed once per forward model. The Sr$_{14}$Cu$_{24}$O$_{41}$ ladder fixes a parametrized Hamiltonian $\hat{\mathcal{H}}(\boldsymbol{\theta})$ with $\boldsymbol{\theta} = (t_\perp, t', U, V)/t$. Parameter sets $\boldsymbol{\theta}_n$ are drawn on an orthogonal Latin hypercube design, and each set is propagated through a DMRG ground-state calculation, TDVP time evolution, and a Fourier transform, yielding the database $\mathcal{D}$ of simulated dynamical spin structure factors.
    \textbf{Lower panel (inference)} is repeated for each target spectrum. The experimental RIXS spectrum is denoised by the U-Net, which also extracts multi-scale feature representations. Gaussian-process regression models the resulting cost landscape and returns a global estimate $\boldsymbol{\theta}_{\mathrm{opt}}$, which the differentiable SIREN surrogate refines by gradient descent to $\boldsymbol{\theta}_{\mathrm{ref}}$. Dashed arrows mark where simulated and experimental spectra are compared. The same database $\mathcal{D}$ trains both the U-Net and the SIREN, so no forward-model evaluation is required at inference time.}
    \label{fig:pipeline}
\end{figure*}

Building on this line of work, we introduce an inference pipeline designed specifically for the expensive-forward-model setting, and apply it to the RIXS spectrum of Sr$_{14}$Cu$_{24}$O$_{41}$. The pipeline rests on three components, summarized in Fig.~\ref{fig:pipeline}. Training data are generated by sampling the parameter space with orthogonal Latin hypercube designs~\cite{lin2022latinhypercubesspacefillingdesigns} (Fig.~\ref{fig:pipeline}, preparation panel first two boxes), which guarantee uniform coverage of the parameter space and thereby extract the maximum information from a fixed DMRG/TDVP budget (Fig.~\ref{fig:pipeline}, preparation panel forward map). A U-Net convolutional network~\cite{Ronneberger2015} (Fig.~\ref{fig:pipeline}, inference panel), trained as a denoiser, extracts multi-scale feature representations of any input spectrum and provides further information on the comparison between simulated and experimental spectra, as detailed in Sec.~\ref{sec:unet}. This comparison is quantified through a cost function, which is modeled across parameter space by Gaussian-process regression (GP)~\cite{Rasmussen2006} (Fig.~\ref{fig:pipeline}, inference panel). GP is used to locate the global optimum from comparatively few evaluations, after which the
SIREN surrogate (Fig.~\ref{fig:pipeline}, inference panel) provides a differentiable approximation of the forward model for gradient-based local refinement. We validate the complete pipeline on synthetic spectra with known ground truth for two candidate forward models, the extended
Fermi--Hubbard model and the $t$--$J$--$V$ model, and then apply it to the experimental data, obtaining parameter estimates compatible with previously reported values and equipped with uncertainties calibrated on the synthetic benchmarks.

The remainder of the paper is organized as follows. Section~\ref{sec:models} introduces the physical system and the two considered Hamiltonians. Section~\ref{sec:method} then develops the inference methodology in a system-independent fashion, comprising the orthogonal Latin hypercube sampling (Sec.~\ref{sec:olhd}), the DMRG/TDVP forward model (Sec.~\ref{sec:forward}), the Pearson cost function and Gaussian-process surrogate (Sec.~\ref{sec:gp}), the U-Net feature extractor (Sec.~\ref{sec:unet}), and the SIREN refinement (Sec.~\ref{sec:siren}). Section~\ref{sec:results} presents the parameters inferred from experiment, together with the derived exchange couplings and their uncertainties. Section~\ref{sec:discussion} discusses the residual discrepancy between simulation and experiment in terms of the RIXS cross-section, and Sec.~\ref{sec:conclusion}
concludes.

\section{Models and experimental system}
\label{sec:models}

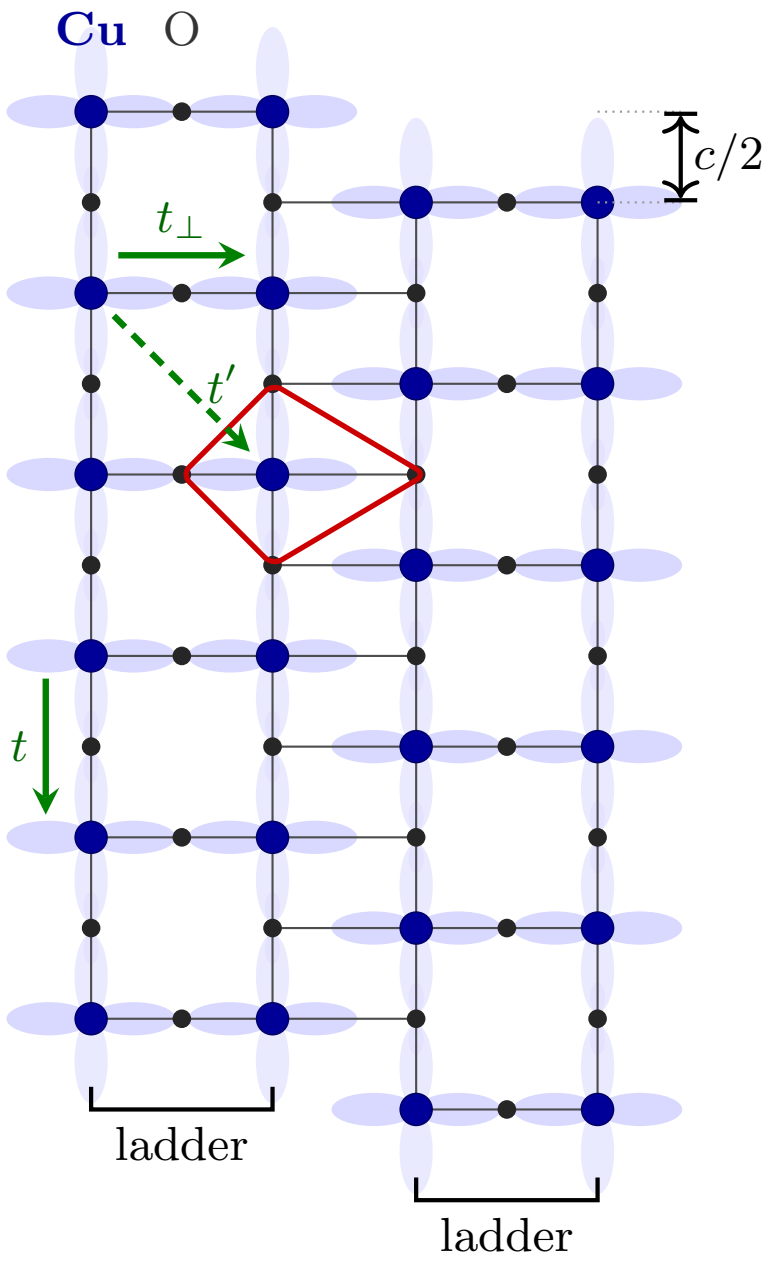
\begin{figure}
  \centering
  \begin{tikzpicture}[
    scale=1.0,
    Cu/.style={circle, fill=blue!60!black, minimum size=6pt, inner sep=0pt, draw=blue!40!black, line width=0.3pt},
    O/.style={circle, fill=black!85, minimum size=3.5pt, inner sep=0pt},
    bond/.style={thin, black!70},
    hoparrow/.style={->, >=stealth, very thick, green!50!black},
    hopdash/.style={->, >=stealth, very thick, green!50!black, densely dashed},
  ]

  \def\dx{1.2}      
  \def\dy{1.2}      
  \def\gap{0.95}     
  \def\NR{6}        

  \pgfmathsetmacro{\xA}{0}            
  \pgfmathsetmacro{\xB}{\dx}          
  \pgfmathsetmacro{\xC}{\dx+\gap}     
  \pgfmathsetmacro{\xD}{2*\dx+\gap}   

  \pgfmathsetmacro{\Loff}{-\dy/2}

  \foreach \r in {0,...,5} {
    \pgfmathsetmacro{\yy}{-\r*\dy}
    \foreach \xx in {\xA, \xB} {
      \fill[blue!30, opacity=0.5] (\xx, \yy) ++( 0.28, 0) ellipse (0.28 and 0.11);
      \fill[blue!30, opacity=0.5] (\xx, \yy) ++(-0.28, 0) ellipse (0.28 and 0.11);
      \fill[blue!20, opacity=0.4] (\xx, \yy) ++(0,  0.28) ellipse (0.11 and 0.28);
      \fill[blue!20, opacity=0.4] (\xx, \yy) ++(0, -0.28) ellipse (0.11 and 0.28);
    }
  }
  \foreach \r in {0,...,5} {
    \pgfmathsetmacro{\yy}{\Loff - \r*\dy}
    \foreach \xx in {\xC, \xD} {
      \fill[blue!30, opacity=0.5] (\xx, \yy) ++( 0.28, 0) ellipse (0.28 and 0.11);
      \fill[blue!30, opacity=0.5] (\xx, \yy) ++(-0.28, 0) ellipse (0.28 and 0.11);
      \fill[blue!20, opacity=0.4] (\xx, \yy) ++(0,  0.28) ellipse (0.11 and 0.28);
      \fill[blue!20, opacity=0.4] (\xx, \yy) ++(0, -0.28) ellipse (0.11 and 0.28);
    }
  }

  \foreach \r in {0,...,5} {
    \pgfmathsetmacro{\yy}{-\r*\dy}
    \pgfmathsetmacro{\xmid}{(\xA+\xB)/2}
    \fill[blue!15, opacity=0.4] (\xmid, \yy) ++(0.14, 0) ellipse (0.10 and 0.05);
    \fill[blue!15, opacity=0.4] (\xmid, \yy) ++(-0.14, 0) ellipse (0.10 and 0.05);
  }
  \foreach \r in {0,...,5} {
    \pgfmathsetmacro{\yy}{\Loff - \r*\dy}
    \pgfmathsetmacro{\xmid}{(\xC+\xD)/2}
    \fill[blue!15, opacity=0.4] (\xmid, \yy) ++(0.14, 0) ellipse (0.10 and 0.05);
    \fill[blue!15, opacity=0.4] (\xmid, \yy) ++(-0.14, 0) ellipse (0.10 and 0.05);
  }
  \foreach \r in {0,...,4} {
    \pgfmathsetmacro{\ymid}{-(\r+0.5)*\dy}
    \foreach \xx in {\xA, \xB} {
      \fill[blue!15, opacity=0.4] (\xx, \ymid) ++(0, 0.14) ellipse (0.05 and 0.10);
      \fill[blue!15, opacity=0.4] (\xx, \ymid) ++(0,-0.14) ellipse (0.05 and 0.10);
    }
  }
  \foreach \r in {0,...,4} {
    \pgfmathsetmacro{\ymid}{\Loff - (\r+0.5)*\dy}
    \foreach \xx in {\xC, \xD} {
      \fill[blue!15, opacity=0.4] (\xx, \ymid) ++(0, 0.14) ellipse (0.05 and 0.10);
      \fill[blue!15, opacity=0.4] (\xx, \ymid) ++(0,-0.14) ellipse (0.05 and 0.10);
    }
  }

  \foreach \r in {0,...,4} {
    \pgfmathsetmacro{\ya}{-\r*\dy}
    \pgfmathsetmacro{\yb}{-(\r+1)*\dy}
    \draw[bond] (\xA, \ya) -- (\xA, \yb);
    \draw[bond] (\xB, \ya) -- (\xB, \yb);
  }
  \foreach \r in {0,...,5} {
    \pgfmathsetmacro{\yy}{-\r*\dy}
    \draw[bond] (\xA, \yy) -- (\xB, \yy);
  }

  \foreach \r in {0,...,4} {
    \pgfmathsetmacro{\ya}{\Loff - \r*\dy}
    \pgfmathsetmacro{\yb}{\Loff - (\r+1)*\dy}
    \draw[bond] (\xC, \ya) -- (\xC, \yb);
    \draw[bond] (\xD, \ya) -- (\xD, \yb);
  }
  \foreach \r in {0,...,5} {
    \pgfmathsetmacro{\yy}{\Loff - \r*\dy}
    \draw[bond] (\xC, \yy) -- (\xD, \yy);
  }

  \foreach \r in {1,...,5} {
    \pgfmathsetmacro{\yy}{-\r*\dy}
    \draw[bond] (\xB, \yy) -- (\xC, \yy);
  }
  \foreach \r in {0,...,4} {
    \pgfmathsetmacro{\yy}{-(\r+0.5)*\dy}
    \draw[bond] (\xB, \yy) -- (\xC, \yy);
  }

  \foreach \r in {0,...,5} {
    \pgfmathsetmacro{\yy}{-\r*\dy}
    \node[O] at ({(\xA+\xB)/2}, \yy) {};
  }
  \foreach \r in {0,...,5} {
    \pgfmathsetmacro{\yy}{\Loff - \r*\dy}
    \node[O] at ({(\xC+\xD)/2}, \yy) {};
  }
  \foreach \r in {0,...,4} {
    \pgfmathsetmacro{\ymid}{-(\r+0.5)*\dy}
    \node[O] at (\xA, \ymid) {};
    \node[O] at (\xB, \ymid) {};
  }
  \foreach \r in {0,...,4} {
    \pgfmathsetmacro{\ymid}{\Loff - (\r+0.5)*\dy}
    \node[O] at (\xC, \ymid) {};
    \node[O] at (\xD, \ymid) {};
  }

  \def\plr{2}                          
  \pgfmathsetmacro{\plY}{-\plr*\dy}
  \coordinate (oW) at ({(\xA+\xB)/2}, \plY);                
  \coordinate (oE) at ({(\xB+1.5*\xC)/2}, \plY);                
  \coordinate (oN) at (\xB, {\plY+0.5*\dy});                
  \coordinate (oS) at (\xB, {\plY-0.5*\dy});                
  \draw[red!80!black, line width=1.0pt, rounded corners=2pt]
    (oW) -- (oN) -- (oE) -- (oS) -- cycle;

  \foreach \r in {0,...,5} {
    \pgfmathsetmacro{\yy}{-\r*\dy}
    \node[Cu] at (\xA, \yy) {};
    \node[Cu] at (\xB, \yy) {};
  }
  \foreach \r in {0,...,5} {
    \pgfmathsetmacro{\yy}{\Loff - \r*\dy}
    \node[Cu] at (\xC, \yy) {};
    \node[Cu] at (\xD, \yy) {};
  }

  \pgfmathsetmacro{\harY}{-1*\dy}
  \draw[hoparrow] ({\xA+0.18}, {\harY+0.25}) -- ({\xB-0.18}, {\harY+0.25});
  \node[above, font=\small\bfseries, green!40!black] at ({(\xA+\xB)/2}, {\harY+0.25}) {$t_\perp$};

  \pgfmathsetmacro{\tpYa}{-1*\dy}
  \pgfmathsetmacro{\tpYb}{-2*\dy}
  \draw[hopdash] ({\xA+0.15}, {\tpYa-0.15}) -- ({\xB-0.15}, {\tpYb+0.15});
  \node[right, font=\small\bfseries, green!40!black] at ({(\xA+\xB)/2 + 0.05}, {(\tpYa+\tpYb)/2}) {$t'$};

  \pgfmathsetmacro{\tYa}{-3*\dy}
  \pgfmathsetmacro{\tYb}{-4*\dy}
  \draw[hoparrow] ({\xA-0.3}, {\tYa-0.15}) -- ({\xA-0.3}, {\tYb+0.15});
  \node[left, font=\small\bfseries, green!40!black] at ({\xA-0.3}, {(\tYa+\tYb)/2}) {$t$};

  \node[font=\small\bfseries, blue!60!black] at (\xA, 0.55) {Cu};
  \node[font=\small, black!80] at ({(\xA+\xB)/2}, 0.55) {O};

  \pgfmathsetmacro{\botYone}{-5*\dy - 0.6}           
  \pgfmathsetmacro{\botYtwo}{\Loff - 5*\dy - 0.6}    
  \draw[thick] (\xA, {\botYone+0.15}) -- (\xA, \botYone) -- (\xB, \botYone) -- (\xB, {\botYone+0.15});
  \node[below, font=\small] at ({(\xA+\xB)/2}, \botYone) {ladder};
  \draw[thick] (\xC, {\botYtwo+0.15}) -- (\xC, \botYtwo) -- (\xD, \botYtwo) -- (\xD, {\botYtwo+0.15});
  \node[below, font=\small] at ({(\xC+\xD)/2}, \botYtwo) {ladder};

  \pgfmathsetmacro{\arrX}{\xD + 0.55}
  \draw[thin, black!40, densely dotted] (\xD, 0) -- (\arrX, 0);
  \draw[thin, black!40, densely dotted] (\xD, \Loff) -- (\arrX, \Loff);
  \draw[thick, |<->|] (\arrX, 0) -- (\arrX, \Loff)
    node[midway, right, font=\small\itshape, inner sep=2pt] {$c/2$};

\end{tikzpicture}
  \caption{Trellis lattice structure of the Cu$_2$O$_3$ ladder planes  in Sr$_{14}$Cu$_{24}$O$_{41}$. Cu (blue) and O (black) sites form two-leg ladders with effective hopping amplitudes along the legs ($t$), rungs ($t_\perp$), and diagonals ($t'$). Neighboring ladders are displaced by $c/2$ along the leg direction and connected by geometrically frustrated $90^\circ$ bonds. The transparent lobes present in the figure represent the Cu~$3d_{x^2-y^2}$ and O~$2p_\sigma$ orbitals whose strong hybridization underlies the Zhang--Rice singlet formation that reduces the multi-orbital problem to an effective single-band description~\cite{PhysRevB.37.3759}.}
  \label{fig:trellis}
\end{figure}

We focus on the cuprate Sr₁₄Cu₂₄O₄₁, whose crystal structure contains two distinct copper-oxygen sublattices (Fig.~\ref{fig:trellis}), a Cu$_2$O$_3$ trellis layer and a CuO₄ chain layer, separated by planes of Sr atoms.  The Sr atoms have their shells completely filled with no available valence orbitals to mediate electronic or magnetic interactions, so they electronically isolate the two sublattices from each other.  The chains additionally act as a charge reservoir. Substituting Sr atoms with Ca atoms transfers holes from the chains to the ladders, thereby setting the ladder hole density~$\delta$.  The chains do produce their own weak excitations, but at energies and momenta cleanly separated from those of the trellis sublattice, allowing the chain contribution to be identified and excluded from the experimental spectrum prior to modeling~\cite{scheie2025}.
 
The remaining Cu$_2$O$_3$ trellis sublattice (Fig.~\ref{fig:trellis}) is the input our forward model.  It is built from CuO₄ plaquettes arranged such that the Cu sites form two-leg ladders running along the crystallographic $c$~axis.  Within a ladder, the leg and rung bonds are $180^\circ$~Cu--O--Cu bonds coupling Cu~$3d_{x^2-y^2}$ orbitals with O~$2p_\sigma$ orbitals, giving rise to strong superexchange.  Once the multi-orbital problem is reduced to an effective single-band description, these bonds generate three distinct hopping amplitudes:~$t$ along the legs, $t_\perp$ along the rungs, and $t'$ along the diagonals of the ladder.  Throughout this work, energies are quoted in units of the leg hopping~$t$, and wherever a conversion to absolute units is required we use the value $t = 0.38$\,eV determined for this compound by Padma \textit{et al.}~\cite{Padma2025}.  Adjacent ladders within the same trellis plane are displaced by half a lattice constant $c/2$ along the leg direction, creating $90^\circ$ bonds (Fig.~\ref{fig:trellis}) whose coupling is suppressed by two distinct mechanisms.  First, the two Cu~$3d_{x^2-y^2}$ orbitals at the ends of a $90^\circ$ bond overlap with orthogonal lobes of the bridging oxygen (one with~$2p_x$, the other with~$2p_y$). What survives is the much weaker Hund's coupling. Second, each Cu in one ladder is connected by inter-ladder bonds to two anti-correlated Cu sites in the neighboring ladder, and the leading-order contributions from these two bonds cancel by the antiferromagnetic correlations of the neighboring ladder, geometrically frustrating the residual coupling~\cite{scheie2025}.  We therefore model the system as a single two-leg ladder, in line with previous work on this material family~\cite{Padma2025}.

We compare the simulated dynamical spin structure factor $S(q,\omega)$ against the experimental target extracted from the RIXS measurements of Padma \textit{et al.}~\cite{Padma2025}. Their extraction procedure subtracts non-magnetic contributions (elastic line, phonons) from the raw spectra, normalizes to the orbital excitation cross-section, and divides by the single-ion spin-flip scattering amplitude $R_{\text{spin}}$ to isolate the magnetic signal. This last step relies on the relation $I_{\text{spin}} \propto R_{\text{spin}} \times S(q,\omega)$, which corresponds to the leading-order contribution from the non-spin-conserving channel in the ultrashort core-hole lifetime expansion of the RIXS cross-section~\cite{Jia2014, PhysRevX.6.021020, PhysRevB.99.205130}. However, other contributions, notably from the spin-conserving channel~\cite{PhysRevX.6.021020, PhysRevB.99.205130}, are not separated by this procedure and may remain as a systematic correction to the extracted spectrum. We return to this point in Sec.~\ref{sec:discussion}.

Doped holes in cuprates predominantly occupy oxygen~$2p$ orbitals rather than Cu sites. The strong hybridization between an O hole and the surrounding Cu~$3d_{x^2-y^2}$ orbitals might suggest that a three-band model is necessary. However, in a perturbative analysis, Zhang and Rice~\cite{Zhang1988} showed that it is possible to construct a new basis set of wave functions that are centered at the copper sites. This new basis consists of additional holes delocalized over the $p$-sites, forming singlets with the neighboring $d$-hole~\cite{Zhang1988}. These so-called \textit{Zhang--Rice singlets} have also been observed, both experimentally and numerically, see e.g. Refs.~\cite{Ye2013,ye2023visualizingzhangricesingletmolecular,Tjeng1997,Harada2002,Li2021}. Following Zhang and Rice, one projects onto the low-energy subspace spanned by the Cu spins and the Zhang--Rice singlets, which excludes doubly occupied Cu sites and yields the single-band $t$-$J$ model~\cite{Zhang1988},
\begin{align}
\hat{\mathcal{H}}_{tJ} =&\hat{\mathcal{P}}_G\hat{\mathcal{H}}_t\hat{\mathcal{P}}_G +  \sum_{\alpha} J_\alpha \sum_{\langle i,j \rangle_\alpha} (\hat{\mathbf{S}}_i \cdot \hat{\mathbf{S}}_j - \frac{1}{4} \hat{n}_i \hat{n}_j), \label{eq:tJ}
\end{align}
with the Gutzwiller projector $\hat{\mathcal{P}}_G$ projecting on singly occupied sites and the kinetic term
\begin{align}
\hat{\mathcal{H}}_t=-\sum_{\alpha}\sum_{\langle i,j \rangle_\alpha, \sigma} t_\alpha \left( \hat{c}^{\dagger}_{i\sigma} \hat{c}_{j\sigma} + \text{h.c.} \right), \label{eq:kinetic}
\end{align}
where $\langle \cdot,\cdot\rangle$, denotes pairs connected by a bond of type $\alpha \in \{\text{leg}, \text{rung}, \text{diag}\}$, each with its own hopping amplitude $t_\alpha \in \{t, t_\perp, t'\}$. Here $t$ acts on the leg bonds between consecutive sites along the same leg, $t_\perp$ on the rung bonds between the two sites of the same rung (Fig~\ref{fig:pipeline} first box of upper pannel), and $t'$ on the diagonal bonds connecting a site on one leg to the next-nearest site on the opposite leg. The exchange couplings $J_\alpha$ are resolved by bond type in the same way, with $J$, $J_\perp$, and $J'$ acting on the leg, rung, and diagonal bonds, respectively. Similar expressions have been obtained e.g. in Refs.~\cite{Schuettler1992,Jefferson1992,Belinicher1993,Belinicher1994,Feiner1996,Feiguin2023}. In some of the works, additional terms like density-density interactions, or further-range hopping terms are introduced~\cite{Xu2024,Jiang2021}.

When allowing for larger occupations, an effective single-band Fermi-Hubbard model can be derived~\cite{Schuettler1992,Feiner1996,Feiguin2023,Jiang2021},
\begin{align}  
\hat{\mathcal{H}}_\mathrm{FH}= \hat{\mathcal{H}}_t
+ U \sum_{i} \hat{n}_{i\uparrow} \hat{n}_{i\downarrow}
\label{eq:FH}.
\end{align}

In this work we consider both single-band descriptions as candidate forward models for our inference pipeline, each supplemented with a nearest-neighbor density-density interaction
\begin{align}
\hat{\mathcal{H}}_V = V \sum_{\langle i,j\rangle} \hat{n}_i \hat{n}_j.
\label{eq:V}
\end{align}
between nearest neighbors.

The need for such a term is motivated by experiment. Recent RIXS~\cite{Padma2025} and inelastic neutron scattering (INS)~\cite{scheie2025} measurements on Sr₁₄Cu₂₄O₄₁, compared with numerics for the single-band Hubbard model, have revealed qualitative discrepancies in the dynamical spin structure factor (explicitly shown in Fig.~\ref{fig:FH_comparison}). To reconcile theory and experiment, Refs.~\cite{Padma2025, scheie2025} proposed the inclusion of a nearest-neighbor attractive interaction $V<0$, mostly limited to nearest-neighbor terms on the order of $V \approx -t$. With this addition good quantitative agreement between the simulated and experimental data is reached. This attraction could potentially be induced by electron-phonon interactions~\cite{Li2025,Tohyama2024,Tang2024,Shen2024,Chen2021,Wang2021,Feiguin2023}.

\subsection{$t$--$J$--$V$ model}
\label{sec:tj_model}

The first forward model that we consider in this work is the $t$--$J$ model of Eq.~\eqref{eq:tJ} supplemented with the nearest-neighbor interaction $\hat{\mathcal{H}}_V$ of Eq.~\eqref{eq:V}, giving the full $t$--$J$--$V$ Hamiltonian $\hat{\mathcal{H}}_{tJV} = \hat{\mathcal{H}}_{tJ} + \hat{\mathcal{H}}_V$. The exchange couplings are inherited from virtual doubly-occupied intermediate states, which cost energy $U-V$ in the presence of the nearest-neighbor interaction, giving $J_\alpha = 4t_\alpha^2/(U-V)$~\cite{Padma2025}. Since the exchange couplings are fully determined by $J_\alpha = 4t_\alpha^2/(U - V)$, we parametrized the Hamiltonian as $\boldsymbol{\theta} = \{t_{\perp}/t, t'/t, U/t, V/t \}$.

\subsection{Extended Fermi--Hubbard model}
\label{sec:fh_model}

The second forward model considered in this work is the Fermi-Hubbard model of Eq.~\eqref{eq:FH} supplemented with the same nearest-neighbor interaction $\hat{\mathcal{H}}_V$ of Eq.~\eqref{eq:V}, giving $\hat{\mathcal{H}} = \hat{\mathcal{H}}_{\mathrm{FH}} + \hat{\mathcal{H}}_V$, with the hopping amplitudes $t_\alpha$ as in Eq.~\eqref{eq:kinetic} and $U>0$ the on-site Coulomb repulsion. In contrast to the $t$--$J$--$V$ model, $U$ here explicitly enters the Hamiltonian and acts directly on the charge degrees of freedom. We parametrize this Hamiltonian with the same $\boldsymbol{\theta}$.

\section{Methods}
\label{sec:method}

The inference pipeline is summarized in Fig.~\ref{fig:pipeline}, and the subsections below present its components in the order in which they are most naturally introduced. Sections~\ref{sec:olhd} and~\ref{sec:forward} describe how parameter sets are drawn and how each set is propagated through the DMRG/TDVP forward model, producing the database $\mathcal{D}$ on which every subsequent stage is trained. Section~\ref{sec:gp} then defines the cost function and its Gaussian-process surrogate, Sec.~\ref{sec:unet} introduces the U-Net that denoises the experimental target and supplies the feature-level refinement of that cost, and Sec.~\ref{sec:siren} describes the SIREN surrogate used for gradient-based refinement. Section~\ref{sec:benchmark} validates the assembled pipeline on synthetic spectra with known ground truth.

\subsection{Dataset generation via orthogonal Latin hypercube designs}
\label{sec:olhd}

Two competing requirements constrain the construction of the dataset. On one hand, training the neural networks of our pipeline, the U-Net of Sec.~\ref{sec:unet} and the SIREN of Sec.~\ref{sec:siren}, demands a large and diverse set of simulated dynamical spin structure factors (DSFs). On the other hand, each DSF requires a full DMRG ground-state calculation followed by TDVP time evolution (Sec.~\ref{sec:forward}). These simulations are computationally expensive, which limits the number of DSFs that can be generated within a reasonable time. The sampling strategy must therefore maximize the information content of the dataset for a given computational budget.

\begin{figure}
    \centering
    \makebox[\linewidth][c]{\includegraphics[width=1.1\linewidth]{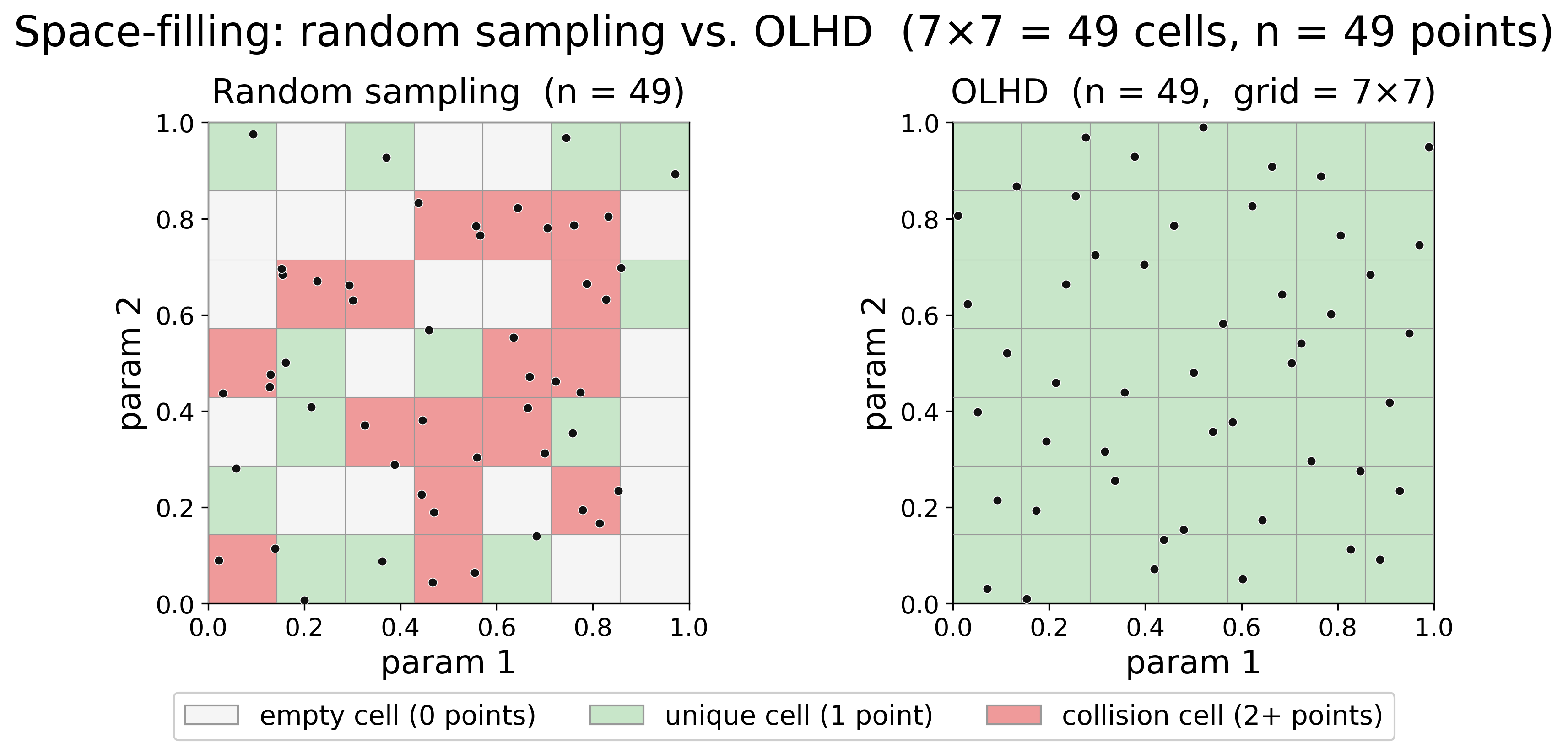}}
    \caption{Comparison of random sampling (left) and an orthogonal Latin hypercube design with parameters OLHD($N{=}49$, $k{=}2$, $s{=}7$,  $f{=}2$) (right) for 49 points in a two-dimensional parameter space. The grid cells are colored by occupancy. White indicates an empty cell, green a cell containing exactly one point, and red a cell containing  two or more points (a collision). The OLHD places exactly one sample  in every cell of the $7\times 7$ grid, eliminating both collisions and gaps. Random sampling, by contrast, leaves large regions of the parameter space unsampled while clustering multiple points in others. Crucially, the uniform-coverage guarantee of the OLHD generalizes to higher-dimensional projections, ensuring that the $s^f$ cells of every $f$-dimensional subspace are each sampled exactly once. Within each occupied cell, the OLHD sample is placed at a random position rather than at the cell center. Center placement would force every sample sharing a bin along a given axis to carry the exact same value of that parameter, whereas the random jitter spreads samples continuously within their cells, producing a more diverse training set for Neural Network training.}
    \label{fig:placeholder}
\end{figure}

A naive approach is to draw each parameter independently from a uniform distribution over its allowed range. However, this leads to clustering (Fig.~\ref{fig:placeholder} left pannel). In a $k-$dimensional space with $N$ samples, the probability of such collisions grows rapidly, and large portions of the parameter space can remain unsampled.

To overcome this problem we utilize Latin hypercube sampling (LHS)~\cite{lin2022latinhypercubesspacefillingdesigns}, where the range of each parameter is divided into $N$ equally spaced bins, and exactly one sample is placed in each bin, guaranteeing that no region along any individual parameter axis is over, or under-sampled. However, samples that are well-spread along each axis individually can still cluster when projected onto multi-dimensional subspaces. Orthogonal Latin hypercube designs (OLHDs)~\cite{lin2022latinhypercubesspacefillingdesigns, hedayat1999orthogonal} generalize this idea to multiple dimensions. Rather than ensuring uniform coverage along each parameter axis independently, an OLHD enforces balance across multi-dimensional subspaces of the parameter space, so that clustering and gaps are suppressed not only marginally but also in the joint distribution of parameters. Fig.~\ref{fig:placeholder} contrasts OLHD to random sampling in two dimensions. The OLHD places exactly one sample in every cell of the grid, eliminating both the collisions and the empty regions produced by random sampling. Within each occupied cell we draw the sample at a random position rather than at the cell center. This benefits the training of the U-Net and the SIREN models discussed in the following sections. With center placement, all samples sharing a bin along a given axis would carry exactly the same value of that parameter. The random jitter instead spreads them continuously within their cells, producing a more diverse training set at no cost to the coverage guarantee.

An OLHD is organized as an $N \times k$ design matrix, where each of the $k$ columns corresponds to a factor (i.e., a variable or parameter of the design) and each row represents a single sample from the $k-$dimensional parameter space. Two further quantities, the number of levels $s$ and the strength $f$, control respectively how finely each factor's range is binned and the dimensionality of the uniformity guarantee: an OLHD of strength $f$ ensures that every $f$-dimensional projection of the parameter space is filled uniformly, i.e., any $f$ columns of the design matrix yield all $s^f$ possible combinations of levels exactly once. Appendix~\ref{app:olhd} gives the existence conditions for an $\mathrm{OLHD}(N,k,s,f)$ and details its construction.

Applied to the two forward models of Sec.~\ref{sec:models}, both of which have $k=4$ free parameters once all energies are measured in units of $t$, we sample the ranges
\begin{align}
    &t_{\perp}/t \in [0.2, 1.2], \quad  t^\prime/t \in [-0.6, 0.4],  \nonumber\\
    &U/t \in [6.0, 10.0], \quad V/t \in [-2.0, 2.0], \label{eq:param_ranges}
\end{align}

Meeting both requirements, a large training set for the neural networks and uniform coverage for the regression of the cost landscape, within the available computational budget requires combining two designs of different strength $f$. Their parameters are given in Appendix~\ref{app:olhd}. The union of the two designs, $\approx 9200$ simulated DSFs, forms the database $\mathcal{D}$ from which every later stage of the pipeline draws. The U-Net (Sec.~\ref{sec:unet}) and the SIREN (Sec.~\ref{sec:siren}) are trained on all of it, while the Gaussian-process regression (Sec.~\ref{sec:gp}) is conditioned on a thinned subset of the cost evaluations on $\mathcal{D}$, as described there. For the $t$--$J$ family, one of the two designs was generated before the attractive interaction was introduced and therefore samples only $(t_\perp/t,\, t'/t,\, U/t)$ at $V=0$. This $V$-free database is reused for the plain $t$--$J$ refit.

\subsection{Forward model: computation of $S(q,\omega)$}
\label{sec:forward}

For each parameter set $\boldsymbol{\theta} \in \mathcal{D}$ of Sec.~\ref{sec:models} sampled from the OLHDs of Sec.~\ref{sec:olhd}, we compute the corresponding dynamical spin structure factor $S(q,\omega)$ using matrix-product-state (MPS) methods. We simulate two-leg ladders of $L$ rungs with open boundary conditions at a hole doping of approximately $6.25\%$. For each sample, the ladder length $L$ is drawn from a uniform distribution over the integers $\{26, \dots, 35\}$. The motivation for varying the system size is discussed in Sec.~\ref{sec:unet}. All spectra are interpolated onto a common $40 \times 160$ grid in momentum and energy, regardless of the original system size. The calculation proceeds from the real-time, real-space spin-spin correlation function
\begin{equation}\label{eq:Crt}
  C(\vec{r},t)
  = e^{iE_0 t}\,
    \langle \Psi_0 |\,
      \hat{S}^z_{\vec{r}}\;
      e^{-i\hat{\mathcal{H}} t}\;
      \hat{S}^z_{\vec{r}_0}
    \,| \Psi_0 \rangle \,,
\end{equation}
where $|\Psi_0\rangle$ is the ground state with energy $E_0$ and $\vec{r}_0$ denotes the excitation site, placed near the center of the system to minimize boundary effects.

The ground state is obtained via DMRG~\cite{White1992, Schollwoeck2011, Hubig2015}, and the correlator of Eq.~\eqref{eq:Crt} is evaluated by evolving $\hat{S}^z_{\vec{r}_0}|\Psi_0\rangle$ with two-site TDVP~\cite{PhysRevB.91.155115, PhysRevLett.107.070601}. The numerical details, including the Fourier transform that yields the dynamical spin structure factor from Eq.~\eqref{eq:Crt}, are given in Appendix~\ref{app:numerics}.

\subsection{Cost function and Gaussian process regression}
\label{sec:gp}

Inferring parameters from a measured spectrum requires two ingredients beyond the forward model itself. First, a cost function $\mathcal{L}(\boldsymbol{\theta})$ that quantifies the discrepancy between a simulated spectrum $S_{\mathrm{sim}}(\boldsymbol{\theta})$ and the experimental target $S_{\mathrm{targ}}$, so that inference becomes the minimization of $\mathcal{L}$ over parameter space. Second, a surrogate model that predicts the cost landscape at parameter values $\boldsymbol{\theta} \notin \mathcal{D}$, since the computational cost of the forward model prohibits evaluating it repeatedly during the minimization.

To quantify the agreement between a simulated spectrum $S_{\mathrm{sim}}(\boldsymbol{\theta})$ and a target spectrum $S_{\mathrm{targ}}$ we define a cost function based on the Pearson correlation \cite{Chitturi2023}
\begin{equation}
    r(S_{\mathrm{sim}},S_{\mathrm{targ}}) = \frac{\sum_i (S_i^{\mathrm{sim}} - \bar{S}^{\mathrm{sim}})(S_i^{\mathrm{targ}} - \bar{S}^{\mathrm{targ}})}{\sqrt{\sum_i (S_i^{\mathrm{sim}} - \bar{S}^{\mathrm{sim}})^2 \sum_i (S_i^{\mathrm{targ}} - \bar{S}^{\mathrm{targ}})^2}},
\end{equation}
where the sums run over all pixels of the spectra treated as flattened vectors. The Pearson correlation satisfies $r(S,aS+b)=1$ for any positive constant $a$ and offset $b$, making it insensitive to differences in overall normalization and background level between experimental and simulated spectra. Since perfect agreement corresponds to $r=1$, we define the cost as
\begin{equation} \label{eq:pearson_loss}
    \mathcal{L}(\boldsymbol{\theta}) = 1 - r\!\left(S_{\mathrm{sim}}(\boldsymbol{\theta}),\, S_{\mathrm{targ}}\right).
\end{equation}

As a surrogate model we employ Gaussian process (GP) regression~\cite{Rasmussen2006, Samarakoon2020, skopt}, which interpolates the cost landscape $\mathcal{L}(\boldsymbol{\theta})$ itself and thereby allows us to locate its global minimum. GP places a prior distribution (a multivariate Gaussian Distribution) directly over functions, specified by a mean function $m(\boldsymbol{\theta})$ and a covariance kernel $k(\boldsymbol{\theta}, \boldsymbol{\theta}')$. Further implementation details can be found in Appendix~\ref{app:gp}.

\begin{figure}
    \centering
    \includegraphics[width=\linewidth]{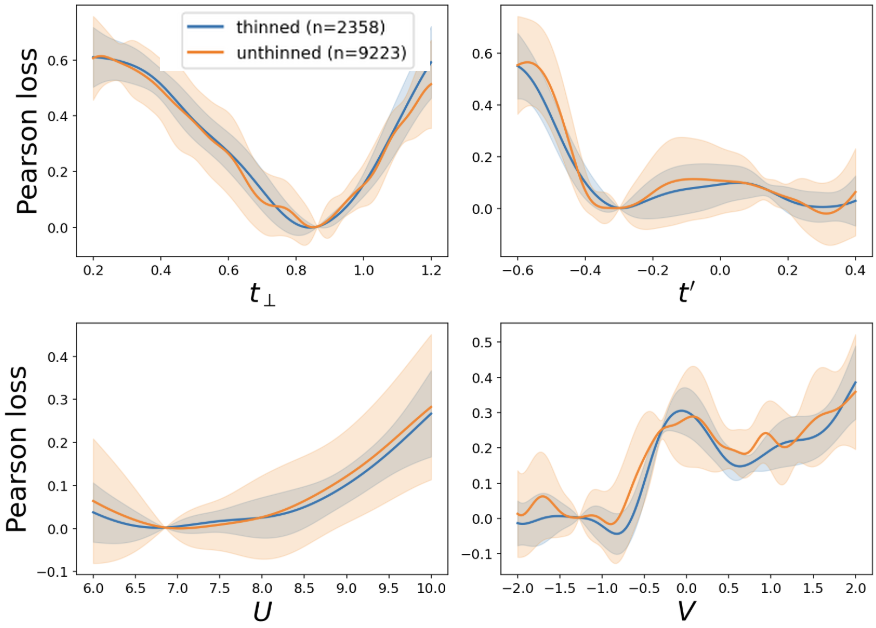}
    \caption{GP-regressed cost landscape before and after thinning the OLHD dataset. Each panel sweeps one Hamiltonian parameter while holding the remaining three fixed at their values in the lowest-cost sample $\boldsymbol{\theta}_0$, following the extraction procedure of Eq.~\eqref{eq:theta_opt}, comparing the posterior mean of a GP conditioned on the full set of $9223$ OLHD cost evaluations with that of a GP conditioned on the $2358$ points retained after thinning. Shaded bands show the GP posterior standard deviation. The two posterior means agree closely across the full parameter range, confirming that thinning does not significantly alter the regressed cost landscape while substantially reducing the cost of fitting the GP.}
    \label{fig:thinning}
\end{figure}

Fitting a Gaussian process is computationally demanding as training scales as $\mathcal{O}(N^3)$ with the number of training points~$N$, since it requires inverting the $N \times N$ covariance matrix~$\mathbf{K}$. Conditioning the GP on the full set of OLHD cost evaluations is therefore impractical. Moreover, although the OLHD guarantees uniform coverage in parameter space, neighboring samples often yield nearly identical cost values, providing redundant information to the surrogate model. We therefore thin the dataset before fitting the GP. Starting from the cost evaluations on the full database $\mathcal{D}$ of Sec.~\ref{sec:olhd}, the thinning proceeds as follows. Within any ball of radius $r$ in parameter space, only the sample with the lowest cost is retained~\cite{Blatz2024}. If the number of surviving points still exceeds a certain threshold ($T$) that we fix, the radius is increased and the procedure is repeated until the surviving number of points $N' \leq T$ is met. The GP is then conditioned on the resulting subset of $N'$ points. Fig.~\ref{fig:thinning} compares the GP posterior obtained from the full and thinned datasets, confirming that this reduction leaves the regressed cost landscape essentially unchanged.

Conditioning the GP on the $N'$ evaluated cost values yields a posterior distribution with an analytically computable mean $\bar{\mathcal{L}}(\boldsymbol{\theta}_*)$ and variance at any test point $\boldsymbol{\theta}_*$; the closed-form expressions are given in Appendix~\ref{app:gp}.

The parameter estimate is extracted from this posterior in two steps. First, the sample with the lowest evaluated cost among the OLHD points, $\boldsymbol{\theta}_0$, is identified. Second, the regressed landscape is scanned along each parameter axis in turn. For parameter $i$, the remaining three parameters are held fixed at their values in $\boldsymbol{\theta}_0$ while $\theta_i$ is varied across its full range of Eq.~\eqref{eq:param_ranges}, and the posterior mean $\bar{\mathcal{L}}$ is evaluated along this line. The minimum of each of the four resulting curves defines the corresponding component of the GP estimate,
\begin{equation} \label{eq:theta_opt}
    \theta_{\mathrm{opt},i} = \arg\min_{\theta_i} \bar{\mathcal{L}}\bigl(\theta_i \,;\, \theta_{j} = \theta_{0,j} \text{ for } j \neq i\bigr).
\end{equation}
Fig.~\ref{fig:thinning} shows such one-dimensional scans. Since $\boldsymbol{\theta}_0$ is already the best point in the dataset, the scans refine it by exploiting the interpolation of the GP between samples. By construction they do not follow joint displacements of several parameters, which is one motivation for the subsequent gradient-based refinement of Sec.~\ref{sec:siren}, in which all four parameters are updated simultaneously.

\subsection{U-Net feature extraction}
\label{sec:unet}

\begin{figure}[t]
    \centering
    \resizebox{\columnwidth}{!}{\begin{tikzpicture}[
    x=1cm, y=1cm,
    block/.style={draw=blue!60, fill=blue!15, minimum width=0.5cm, minimum height=0.4cm},
    dblock/.style={draw=blue!60, fill=blue!35, minimum width=0.5cm, minimum height=0.4cm},
    sblock/.style={draw=blue!60, fill=blue!25, minimum width=0.5cm, minimum height=0.4cm},
    conv/.style={-{Stealth[length=2.2mm]}, thick, blue!60!black},
    skip/.style={-{Stealth[length=2.2mm]}, thick, gray!55, dashed},
    pool/.style={-{Stealth[length=2.6mm]}, very thick, red!65!black},
    upconv/.style={-{Stealth[length=2.6mm]}, very thick, green!50!black},
    outconv/.style={-{Stealth[length=2.2mm]}, thick, green!50!black},
    lab/.style={font=\large\sffamily},
    biglab/.style={font=\Large\sffamily},
    dimlab/.style={font=\large\sffamily, text=black!75},
  ]

  \node[block, minimum width=0.22cm, minimum height=2.6cm] (in) at (0,0) {};
  \node[lab, above=0.22cm of in] {1};
  \node[biglab, left=0.15cm of in, align=center] {input\\$S(q,\omega)$};
  \node[dimlab, below=0.12cm of in] {$160\times40$};

  \node[block, minimum height=2.6cm] (e1a) at (1.5,0) {};
  \node[block, minimum height=2.6cm] (e1b) at (2.25,0) {};
  \node[lab, anchor=south] at (1.875,1.52) {8};
  \draw[conv] (in) -- (e1a);
  \draw[conv] (e1a) -- (e1b);
  \draw[pool] (1.875,-1.5) -- (1.875,-2.6);

  \node[block, minimum height=2.0cm] (e2a) at (2.25,-4.0) {};
  \node[block, minimum height=2.0cm] (e2b) at (3.0,-4.0) {};
  \node[lab, anchor=south] at (2.625,-2.78) {16};
  \draw[conv] (e2a) -- (e2b);
  \node[dimlab, anchor=east] at (1.55,-4.0) {$80\times20$};
  \draw[pool] (2.625,-5.1) -- (2.625,-6.2);

  \node[block, minimum height=1.6cm] (e3a) at (3.0,-7.4) {};
  \node[block, minimum height=1.6cm] (e3b) at (3.75,-7.4) {};
  \node[lab, anchor=south] at (3.375,-6.38) {32};
  \draw[conv] (e3a) -- (e3b);
  \node[dimlab, anchor=east] at (2.30,-7.4) {$40\times10$};
  \draw[pool] (3.375,-8.3) -- (3.375,-9.4);

  \node[dblock, minimum height=1.2cm] (b1) at (5.275,-10.3) {};
  \node[dblock, minimum height=1.2cm] (b2) at (6.275,-10.3) {};
  \node[lab, anchor=south] at (5.775,-9.48) {64};
  \draw[conv] (b1) -- (b2);
  \node[dimlab] at (5.775,-11.2) {$20\times5$};

  \node[block, minimum height=1.6cm] (d3a) at (7.8,-7.4) {};
  \node[sblock, minimum height=1.6cm] (d3b) at (8.55,-7.4) {};
  \node[lab, anchor=south] at (8.175,-6.38) {32};
  \draw[conv] (d3a) -- (d3b);
  \node[dimlab, anchor=west] at (8.85,-7.4) {$40\times10$};
  \draw[upconv] (8.175,-9.4) -- (8.175,-8.3);

  \node[block, minimum height=2.0cm] (d2a) at (8.55,-4.0) {};
  \node[sblock, minimum height=2.0cm] (d2b) at (9.3,-4.0) {};
  \node[lab, anchor=south] at (8.925,-2.78) {16};
  \draw[conv] (d2a) -- (d2b);
  \node[dimlab, anchor=west] at (9.60,-4.0) {$80\times20$};
  \draw[upconv] (8.925,-6.2) -- (8.925,-5.1);

  \node[block, minimum height=2.6cm] (d1a) at (9.3,0) {};
  \node[sblock, minimum height=2.6cm] (d1b) at (10.05,0) {};
  \node[lab, anchor=south] at (9.675,1.52) {8};
  \draw[conv] (d1a) -- (d1b);
  \draw[upconv] (9.675,-2.6) -- (9.675,-1.5);

  \node[block, minimum width=0.22cm, fill=green!12, draw=green!50!black, minimum height=2.6cm] (out) at (11.4,0) {};
  \node[lab, above=0.22cm of out] {1};
  \draw[outconv] (d1b) -- (out);
  \node[biglab, right=0.15cm of out, align=center] {output\\$\tilde{S}(q,\omega)$};
  \node[dimlab, below=0.12cm of out] {$160\times40$};

  \draw[skip] (e1b.east) -- (d1a.west);
  \draw[skip] (e2b.east) -- (d2a.west);
  \draw[skip] (e3b.east) -- (d3a.west);

  \node[anchor=north west, font=\Large\sffamily] at (8.4,-9.0) {
    \begin{tabular}{@{}cl@{}}
      \tikz\draw[conv]    (0,0) -- (0.55,0);   & conv $3\times3$, ReLU \\[2pt]
      \tikz\draw[skip]    (0,0) -- (0.55,0);   & skip connection \\[2pt]
      \tikz\draw[pool]    (0,0) -- (0,0.38);   & max pool $2\times2$ \\[2pt]
      \tikz\draw[upconv]  (0,0) -- (0,0.38);   & up-conv $2\times2$ \\[2pt]
      \tikz\draw[outconv] (0,0) -- (0.55,0);   & conv $1\times1$ \\
    \end{tabular}
  };
\end{tikzpicture}}
    \caption{Architecture of the U-Net used for denoising dynamical spin structure factors. The encoder (left, descending) progressively reduces the spatial resolution through convolutional blocks and max-pooling operations, while the decoder (right, ascending) reconstructs the original resolution via up-convolution. Skip connections (dashed gray arrows) concatenate encoder feature maps with the corresponding decoder level, preserving fine-grained spectral structure. The input and output dimensions are $160 \times 40$ (energy $\times$ momentum). Channel counts are indicated above each block. The full architecture and training settings are listed in Appendix~\ref{app:unet}.}
    \label{fig:unet}
\end{figure}
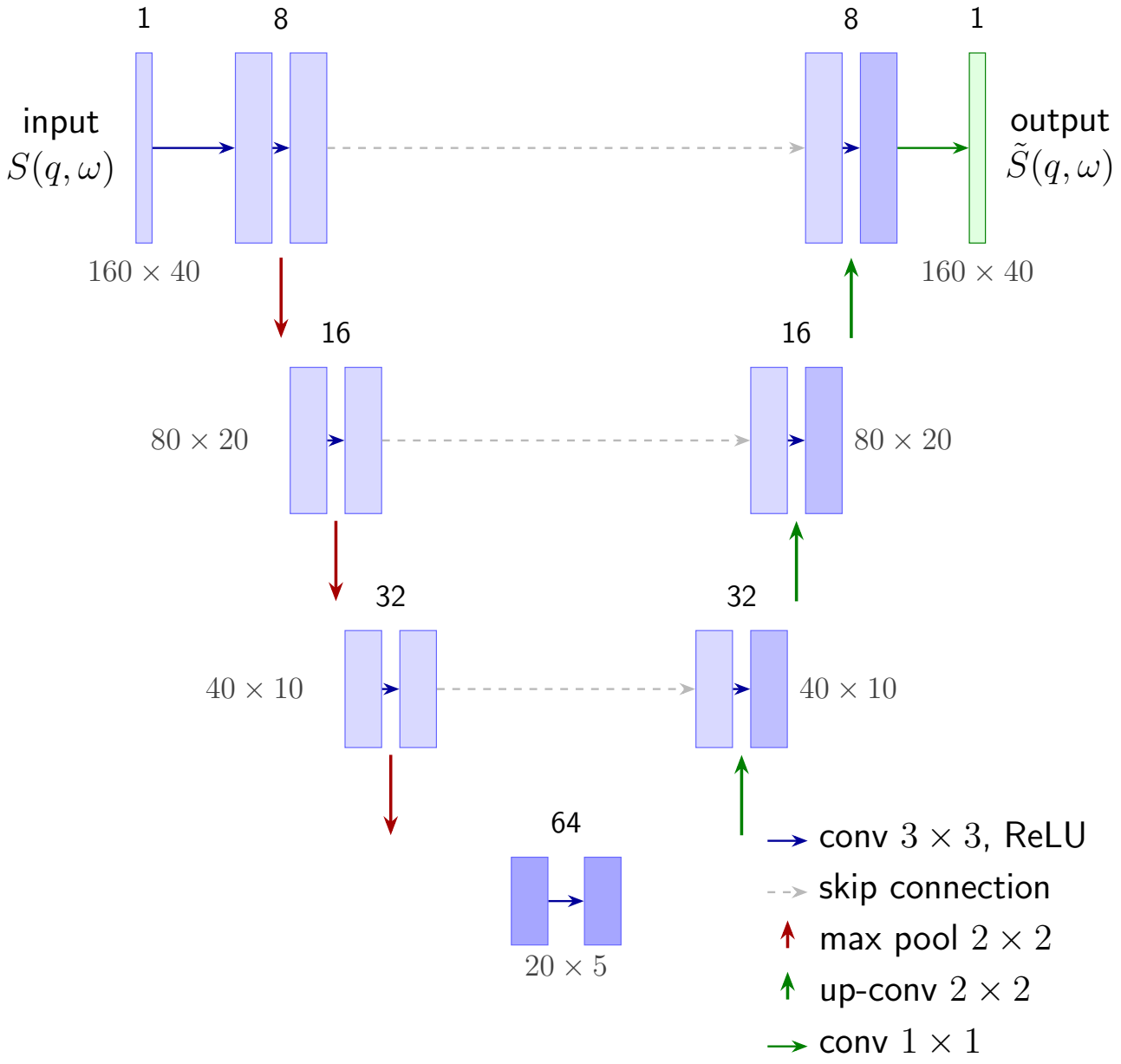

Besides drawing information from only the two spectra under comparison, it is possible to augment that information by utilizing deep learning techniques. Samarakoon \emph{et al.}~\cite{Samarakoon2020}, for example, used information from a fully connected autoencoder's latent space, while at the same time used the autoencoder to denoise experimental data. In our case, however, we found that such a map tends to produce nearly identical latent representations for different underlying parameters. Details are provided in Appendix~\ref{app:autoencoder}. An architecture that avoids this issue while retaining the denoising properties of Autoencoders is the U-Net~(Fig.~\ref{fig:unet}). 

U-Nets \cite{Ronneberger2015} are convolutional neural networks consisting of two complementary paths, an encoder that progressively downsamples the input through successive convolutional blocks and pooling operations, and a decoder that reconstructs the original resolution through corresponding upsampling steps. The two paths are connected by skip connections, which pass feature maps from each encoder level directly to the corresponding decoder level. Unlike the Autoencoders that create their latent representations by compressing information to a bottleneck, this architecture enables the network to capture both fine-grained spectral details at early encoder stages and coarse, global structure at deeper stages, while preserving spatial information throughout. Furthermore with their skip connections that transfer information from encoder to decoder layers U-Nets avoid the collapse of the latent space representations that characterizes Autoencoders. The configuration used in this work is detailed in Appendix~\ref{app:unet}.

\begin{figure}[h!]
    \centering
    \includegraphics[width=0.49\linewidth]{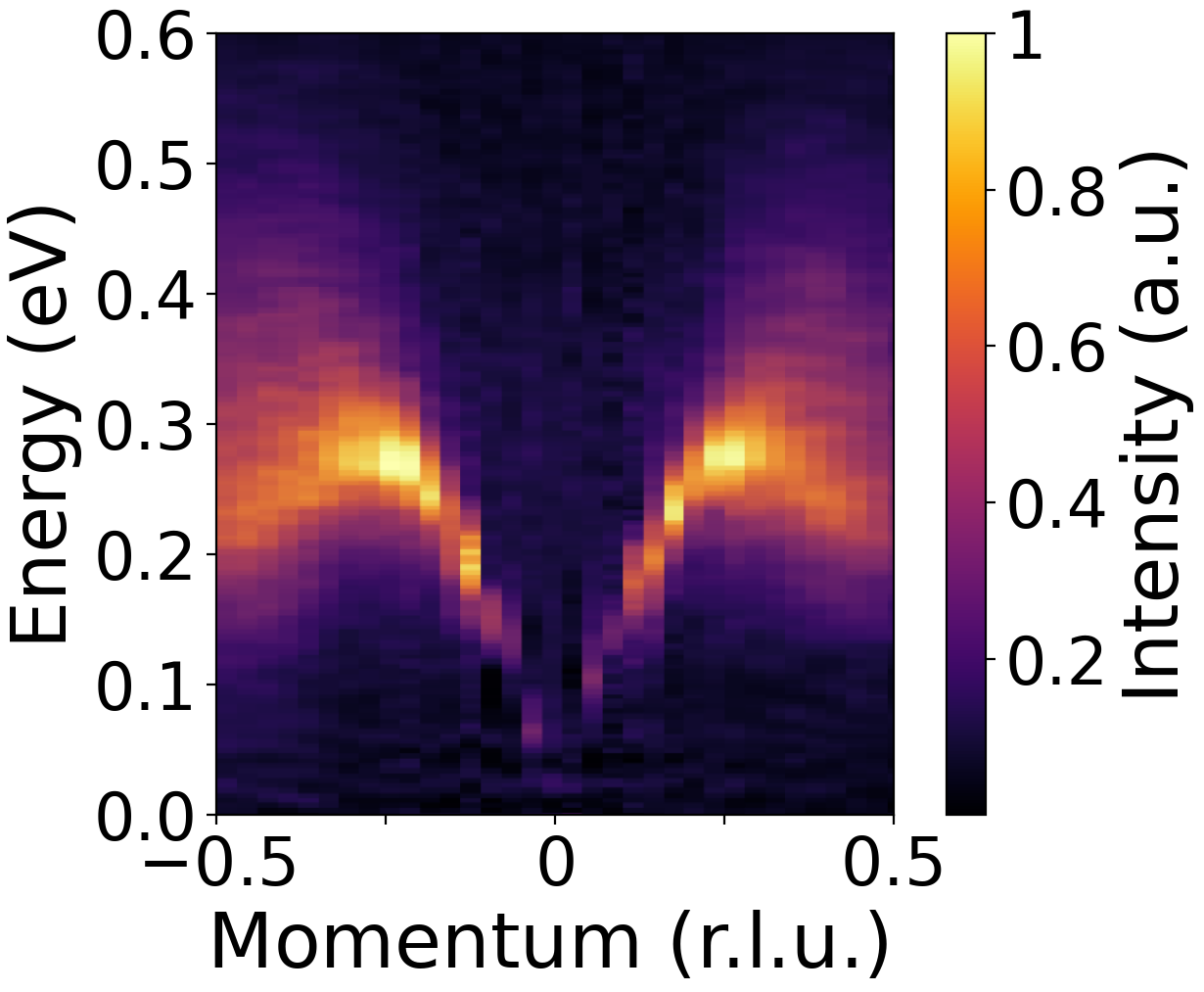}
    \includegraphics[width=0.49\linewidth]{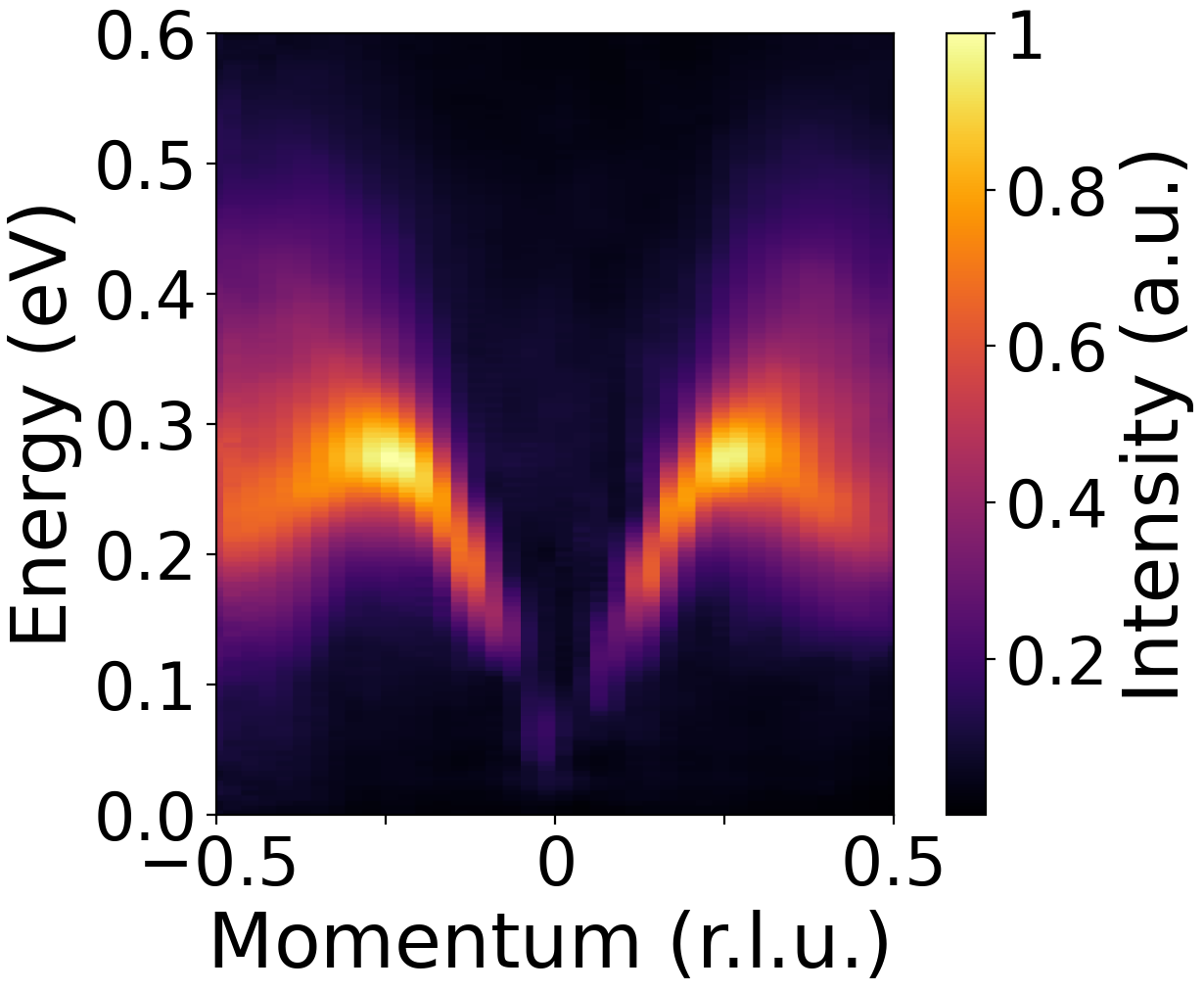}
    \caption{Comparison between the experimentally measured dynamical spin structure factor (left) and the corresponding denoised spectrum produced by the U-Net (right).}
    \label{fig:Unet_denoising}
\end{figure}

We train the U-Net as a denoiser on our dataset of simulated dynamical spin structure factors. Similarly to Ref.~\cite{Forte2024}, training pairs $(x', x)$ are constructed by corrupting each clean simulated spectrum $x$ with additive Gaussian noise (with standard deviation equal to 10\% of its maximum intensity) to produce $x'$, and the network is trained to reconstruct $x$ from $x'$. We use the mean squared error (MSE) rather than a correlation-based loss as the training objective. A correlation-based loss is invariant under rescaling and constant offsets of the output, so many distinct pixel-level reconstructions achieve the same loss value. The MSE breaks this degeneracy by penalizing absolute deviations, forcing the network to predict well-defined intensity values at each pixel. Fig.~\ref{fig:Unet_denoising} shows the denoising applied to the experimental spectrum. Further architecture and training details are provided in Appendix~\ref{app:unet}.

A key element of the training data design is that, as described in Sec.~\ref{sec:forward}, each spectrum is computed at a ladder length $L$ drawn from a uniform distribution over the integers $\{26, \dots, 35\}$, and then interpolated onto a common grid. Spectra computed at smaller $L$ finite-size effects with different signatures than those at larger $L$. By exposing the U-Net to the same underlying Hamiltonian parameters at multiple system sizes, the network learns to distinguish these $L$-dependent artifacts from genuine spectral features, identify them as noise, and denoise them.

The U-Net is trained on the full database $\mathcal{D}$ of Sec.~\ref{sec:olhd}, i.e. the union of the strength-3 and strength-4 designs ($\approx 9200$ simulated DSFs).

The trained U-Net serves three purposes in our pipeline. First, it is used to denoise the experimentally measured spectrum, suppressing measurement noise while preserving the physically relevant spectral features~(Fig.~\ref{fig:Unet_denoising}). Second, its encoder provides multi-scale feature representations of any input spectrum. Feature maps at early encoder levels capture fine spectral structure such as sharp band edges and narrow peaks, while feature maps at deeper levels encode the coarse overall shape of the spectrum. Third, these multi-scale representations define an augmented, feature-level version of the cost function introduced in Sec.~\ref{sec:gp}. Both the simulated and the denoised target spectra are passed through the trained encoder, and at each encoder level $\ell$ we compute the Pearson correlation between corresponding feature maps, averaged over the channels produced by the convolutional layers. Summing over levels yields the augmented cost
\begin{equation} \label{eq:augmented_cost}
    \mathcal{L}_{\mathrm{tot}}(\boldsymbol{\theta}) = \sum_\ell \langle 1 - r(F^{(\ell)}_{\mathrm{sim}}, F^{(\ell)}_{\mathrm{targ}}) \rangle_{\mathrm{channels}},
\end{equation}
which refines the raw Pearson cost of Eq.~\eqref{eq:pearson_loss} with feature-level comparisons across a range of length scales. It is this feature-level cost on which the Gaussian process of Sec.~\ref{sec:gp} is conditioned.

\subsection{SIREN}
\label{sec:siren}
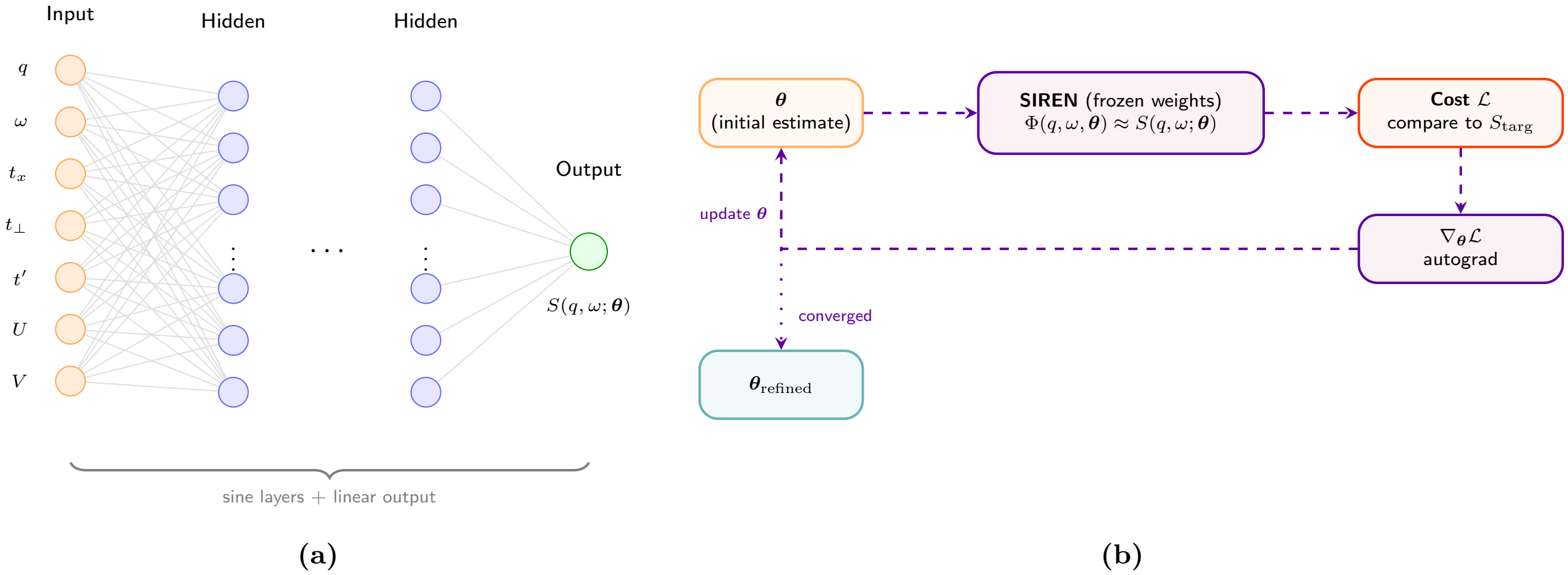
\begin{figure*}[!htbp]
    \centering
    \begin{minipage}[t]{0.42\textwidth}
    \centering
    \begin{tikzpicture}[
        scale=0.85, transform shape,
        node distance=1.8cm,
        neuron/.style={circle, draw=blue!60, fill=blue!10, minimum size=0.4cm, inner sep=0pt},
        input neuron/.style={circle, draw=orange!70, fill=orange!15, minimum size=0.4cm, inner sep=0pt},
        output neuron/.style={circle, draw=green!60!black, fill=green!10, minimum size=0.4cm, inner sep=0pt},
        layer label/.style={font=\footnotesize\sffamily, align=center},
        brace/.style={decorate, decoration={brace, amplitude=5pt, mirror}},
        >=stealth,
    ]

    \foreach \i/\name in {1/$q$, 2/$\omega$, 3/$t_x$, 4/$t_{\perp}$, 5/$t^\prime$, 6/$U$, 7/$V$} {
        \node[input neuron] (I\i) at (0, -\i*0.7 + 0.7) {};
        \node[font=\scriptsize, left=0.25cm of I\i] {\name};
    }
    \node[layer label, above=0.3cm of I1] {Input};

    \foreach \i in {1,2,3} {
        \node[neuron] (H1\i) at (2.2, -\i*0.7 + 0.35) {};
    }
    \node at (2.2, -2.45) {$\vdots$};
    \foreach \i in {4,5,6} {
        \node[neuron] (H1\i) at (2.2, -\i*0.7 + 0.35 - 0.5) {};
    }
    \node[layer label, above=0.6cm of H11] {Hidden};

    \node[font=\large] at (3.5, -2.45) {$\cdots$};

    \foreach \i in {1,2,3} {
        \node[neuron] (H2\i) at (4.8, -\i*0.7 + 0.35) {};
    }
    \node at (4.8, -2.45) {$\vdots$};
    \foreach \i in {4,5,6} {
        \node[neuron] (H2\i) at (4.8, -\i*0.7 + 0.35 - 0.5) {};
    }
    \node[layer label, above=0.6cm of H21] {Hidden};

    \node[output neuron, minimum size=0.5cm] (O1) at (7.0, -2.45) {};
    \node[font=\scriptsize, below=0.25cm of O1] {$S(q,\omega;\boldsymbol{\theta})$};
    \node[layer label, above=0.6cm of O1] {Output};

    \foreach \i in {1,...,7} {
        \foreach \j in {1,2,3,4,5,6} {
            \draw[gray!25, thin] (I\i) -- (H1\j);
        }
    }
    \foreach \i in {1,2,3,4,5,6} {
        \draw[gray!25, thin] (H2\i) -- (O1);
    }

    \draw[brace, thick, gray] (0, -5.3) -- (7.0, -5.3);
    \node[font=\scriptsize\sffamily, gray, below=0.25cm] at (3.5, -5.3) {sine layers $+$ linear output};

    \end{tikzpicture}

    \vspace{0.2cm}
    \textbf{(a)}
    \end{minipage}
    \hfill
    \begin{minipage}[t]{0.55\textwidth}
    \centering
    \begin{tikzpicture}[
        scale=0.78, transform shape,
        node distance=1.5cm,
        box/.style={draw, rounded corners=6pt, minimum height=1.0cm, align=center, font=\footnotesize\sffamily, thick},
        graybox/.style={box, draw=black!40, fill=black!5},
        purplebox/.style={box, draw=blue!50!purple, fill=blue!5!purple!5},
        tealbox/.style={box, draw=teal!60, fill=teal!5},
        amberbox/.style={box, draw=orange!60, fill=orange!5},
        coralbox/.style={box, draw=red!50!orange, fill=red!5!orange!5},
        arrowstyle/.style={->, >=stealth, thick},
        dashedstyle/.style={->, >=stealth, dashed, blue!50!purple, thick},
        labelfont/.style={font=\scriptsize\sffamily, text=black!50},
        >=stealth,
    ]

    \useasboundingbox (-1.3,-0.9) rectangle (11.6,-7.9);

    \node[amberbox, minimum width=2.4cm] (theta) at (0, -2.0) {\textbf{$\boldsymbol{\theta}$}\\(initial estimate)};

    \node[purplebox, minimum width=4.2cm, minimum height=1.2cm] (siren) at (5, -2.0) {\textbf{SIREN} (frozen weights)\\$\Phi(q, \omega, \boldsymbol{\theta}) \approx S(q, \omega; \boldsymbol{\theta})$};

    \draw[dashedstyle] (theta) -- (siren);

    \node[coralbox, minimum width=3.0cm] (cost) at (10, -2.0) {\textbf{Cost $\mathcal{L}$}\\compare to $S_{\mathrm{targ}}$};

    \draw[dashedstyle] (siren) -- (cost);

    \node[purplebox, minimum width=3.0cm] (grad) at (10, -4.0) {\textbf{$\nabla_{\boldsymbol{\theta}} \mathcal{L}$}\\autograd};

    \draw[dashedstyle] (cost) -- (grad);

    \draw[dashedstyle] (grad.west) -- (0, -4.0) -- (theta.south);

    \node[font=\scriptsize\sffamily, text=blue!50!purple] at (-0.7, -3.5) {update $\boldsymbol{\theta}$};

    \node[tealbox, minimum width=2.4cm] (refined) at (0, -6.0) {\textbf{$\boldsymbol{\theta}_{\mathrm{refined}}$}};

    \draw[dashedstyle, loosely dotted] (0, -4.0) -- (refined.north);
    \node[font=\scriptsize\sffamily, text=blue!50!purple] at (0.8, -5.0) {converged};

    \end{tikzpicture}

    \vspace{0.2cm}
    \textbf{(b)}
    \end{minipage}

    \caption{\textbf{a)} Architecture of the SIREN model. The network takes as input the spectral coordinates $(q, \omega)$ and the Hamiltonian parameters $\boldsymbol{\theta} = (t, t_{\perp}, t^\prime, U, V)$, and outputs the scalar value $S(q, \omega; \boldsymbol{\theta})$. All hidden layers use sinusoidal activation functions. The final layer is linear. \textbf{b)} The SIREN surrogate in the inference pipeline. The trained SIREN, with frozen network weights, replaces the DMRG\,+\,TDVP forward model of Fig.~\ref{fig:pipeline}. Starting from the estimate $\boldsymbol{\theta}_{\mathrm{opt}}$ delivered by the U-Net augmented GP, the parameters are iteratively refined via gradient descent using automatic differentiation until convergence. Architecture and training settings of the SIREN are listed in Appendix~\ref{app:siren}.}
    \label{fig:siren_combined}
\end{figure*}

The U-Net augmented GP provides a coarse global estimate of the optimal parameters, namely $\boldsymbol{\theta}_{\mathrm{opt}}$ of Eq.~\eqref{eq:theta_opt} obtained from one-dimensional scans of the regressed cost landscape, but it offers no route to sharpening that estimate locally. The true forward model is not differentiable in closed form, and finite-difference gradients would require additional expensive DMRG/TDVP evaluations. Local refinement therefore calls for a cheap, differentiable substitute for the forward model. The parameter estimate obtained from the U-Net augmented GP can accordingly be further refined using a differentiable neural-network surrogate~(Fig.~\ref{fig:siren_combined}). Following the approach introduced by Chitturi et al.~\cite{Chitturi2023}, we train a Sinusoidal Representation Network (SIREN)~\cite{Sitzmann2020} to approximate the forward model, i.e., the mapping from Hamiltonian parameters to the dynamical spin structure factor. A SIREN is a fully connected neural network with sinusoidal activation functions that takes as input the coordinate vector $(q, \omega, \boldsymbol{\theta})$ and outputs the corresponding value of $S(q, \omega; \boldsymbol{\theta})$, as sketched in Fig.~\ref{fig:siren_combined}(a). The sinusoidal activations enable the network to capture the high-frequency features present in spectral data, while the resulting model provides a continuous and differentiable approximation of the forward model across the entire parameter space. Architecture and training details are given in Appendix~\ref{app:siren}.

Once trained, the SIREN surrogate replaces the expensive DMRG + TDVP forward model (Fig.~\ref{fig:pipeline}) with a cheap, differentiable function evaluation. This allows us to compute gradients of the cost function with respect to the Hamiltonian parameters via automatic differentiation and perform gradient descent on the Hamiltonian parameters, as illustrated in Fig.~\ref{fig:siren_combined}(b), where the trained SIREN is used with frozen weights. The descent is not started from an arbitrary point. It is initialized at $\boldsymbol{\theta}_{\mathrm{opt}}$, the estimate delivered by the preceding U-Net augmented GP stage (Secs.~\ref{sec:gp} and~\ref{sec:unet}), so that the two stages act in sequence, with the GP locating the basin of the minimum and the SIREN refining its position within that basin. The refinement proceeds by minimizing the same augmented Pearson loss function of Eq.~(\ref{eq:augmented_cost}) on which the GP was conditioned, now evaluated through the SIREN surrogate rather than from precomputed simulations. This hybrid strategy essentially combines the global exploration capability of the U-Net augmented GP with the local precision of gradient-based optimization. Initialized at $\boldsymbol{\theta}_{\mathrm{opt}}$, the procedure converges within $10{,}000$ iterations to the refined parameter estimate $\boldsymbol{\theta}_{\mathrm{ref}}$.

\begin{figure}
    \centering
    \includegraphics[width=0.94\linewidth]{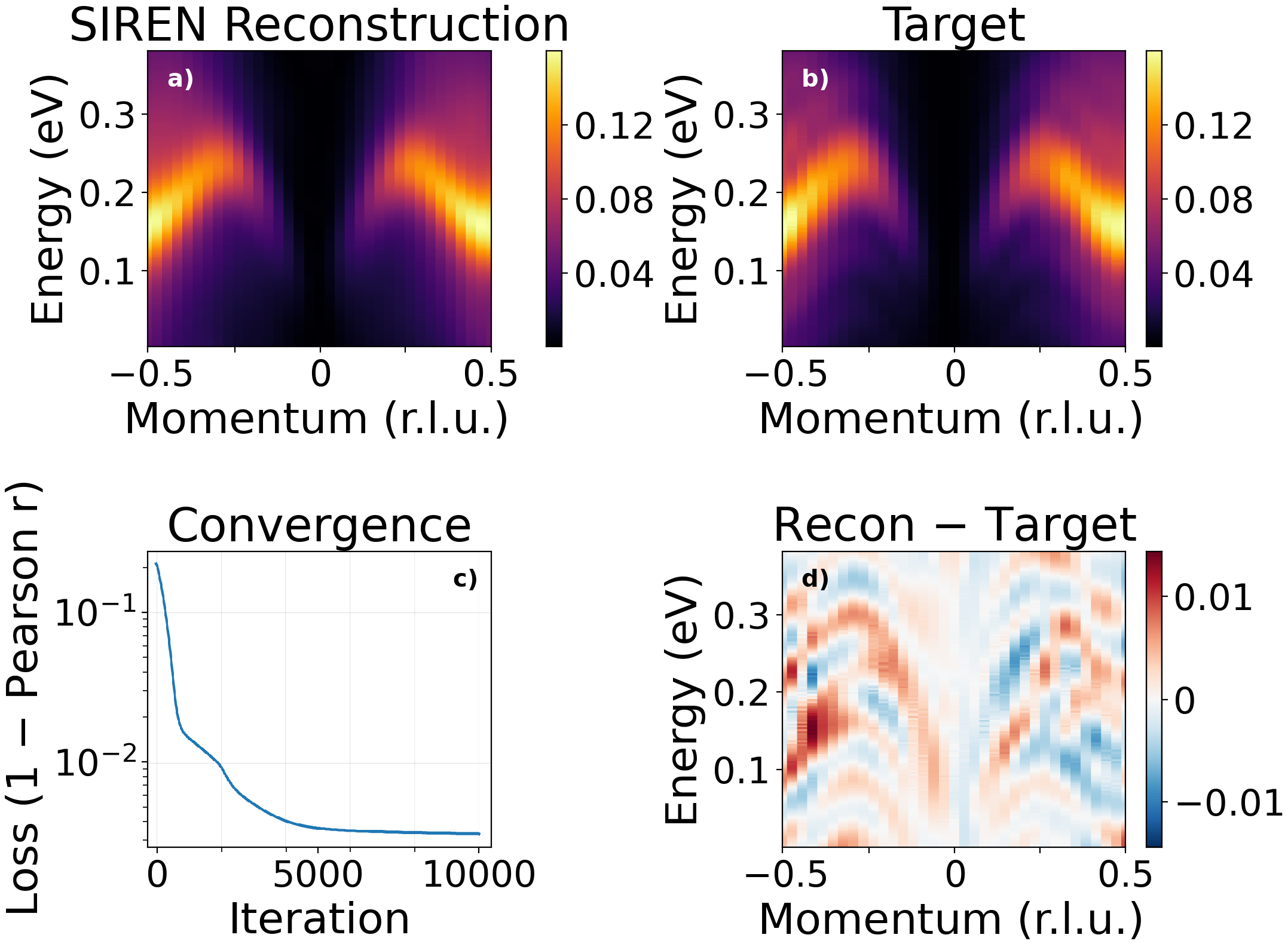}
    \caption{SIREN-based parameter refinement on a synthetic test spectrum. \textbf{a)} Dynamical spin structure factor reconstructed by the SIREN surrogate at the inferred parameters $\boldsymbol{\theta}_{\mathrm{ref}}$.  \textbf{b)} Ground-truth simulated spectrum at the true parameters $\boldsymbol{\theta}_{\mathrm{true}}$.  \textbf{c)} Convergence of the Pearson loss $1 - r$ during gradient descent, showing rapid initial decrease followed by saturation after approximately $4000$ iterations.  \textbf{d)} Pixel-wise residual between the SIREN reconstruction and the target spectrum. This example is drawn from the test set and was not seen during SIREN training. The true parameters are $\boldsymbol{\theta}_{\mathrm{true}} = (t_\perp/t,\, t'/t,\, U/t,\, V/t) = (0.88,\, 0.12,\, 6.19,\, -1.34)$ and the refined estimate is $\boldsymbol{\theta}_{\mathrm{ref}} = (0.88,\, 0.08,\, 6.33,\, -1.22)$.}
    \label{fig:siren_inference}
\end{figure}

Because the trained SIREN evaluates $S(q,\omega;\boldsymbol{\theta})$ at arbitrary coordinates and parameters, it also serves as a fast surrogate for the forward model itself, reconstructing a full spectrum at any $\boldsymbol{\theta}$ without a new DMRG/TDVP simulation. Fig.~\ref{fig:siren_inference} shows such a reconstruction for a test-set spectrum that was not seen during SIREN training, together with the convergence of the refinement.

\subsection{Pipeline validation and ablation studies on synthetic data}
\label{sec:benchmark}

Before applying the inference pipeline to experimental data, we validate it with two distinct test sets composed of simulated DSFs where the ground-truth parameters $\theta^{(true)}_{i, n}$ are known. Besides the full pipeline of Fig.~\ref{fig:pipeline} (U-Net feature extraction, GP regression, and SIREN refinement), we process each test spectrum with ablated variants in which individual stages are omitted, in order to quantify the contribution of each component to the recovery accuracy. In every case the inferred parameters $\theta_{i,n}^{(pred)}$ are compared with the true values.

We quantify the recovery accuracy using two complementary metrics. The first is the mean absolute error (MAE), normalized by the allowed range $\delta \theta_i$ of each parameter,
\begin{equation}
  \mathrm{MAE}_i
  = \frac{1}{N_{\mathrm{test}}}
    \sum_{n=1}^{N_{\mathrm{test}}}
    \frac{\bigl|\theta_{i,n}^{(\mathrm{pred})}
          - \theta_{i,n}^{(\mathrm{true})}\bigr|}
         {\delta\theta_i}\,,
  \label{eq:MAE}
\end{equation}
expressed as a percentage. The second metric is the accuracy (Acc), defined as the fraction of test samples for which the absolute error falls within 10\% of the parameter range,
\begin{equation}
  \mathrm{Acc}_i
  = \frac{1}{N_{\mathrm{test}}}
    \sum_{n=1}^{N_{\mathrm{test}}}
    \mathbf{1}\!\Biggl[
      \frac{\bigl|\theta_{i,n}^{(\mathrm{pred})}
            - \theta_{i,n}^{(\mathrm{true})}\bigr|}
           {\delta\theta_i}
      < 0.1
    \Biggr]\,,
  \label{eq:Acc}
\end{equation}
where $\mathbf{1}[\cdot]$ is the indicator function returning 0 when the condition in the brackets is false and 1 when it is true.

\subsubsection{Extended Fermi-Hubbard}

For the Fermi--Hubbard model, each successive stage of the pipeline contributes measurable improvement, and the full GP\,$+$\,U-Net\,$+$\,SIREN configuration attains the best MAE on all four parameters and the best accuracy on all but $t_\perp/t$ (Table~\ref{tab:FH_results}). Replacing the raw Pearson cost with the multi-scale U-Net features mostly improves $t_\perp/t$ and $t^\prime/t$, while the SIREN refinement yields the largest additional gains on $t^\prime/t$ and $U/t$. The standalone SIREN, initialized from random parameter vectors rather than the GP optimum, performs no better than the GP alone, indicating that the gradient-based refinement derives its effectiveness from the quality of the initial estimate. The inferred versus true scatter for the full pipeline (Fig.~\ref{fig:pipeline}) is shown in Fig.~\ref{fig:benchmark_FH}, while the error-distribution histograms are collected in Appendix~\ref{app:benchmark_ext}.

\begin{figure*}
    \centering
    \includegraphics[width=0.24\textwidth]{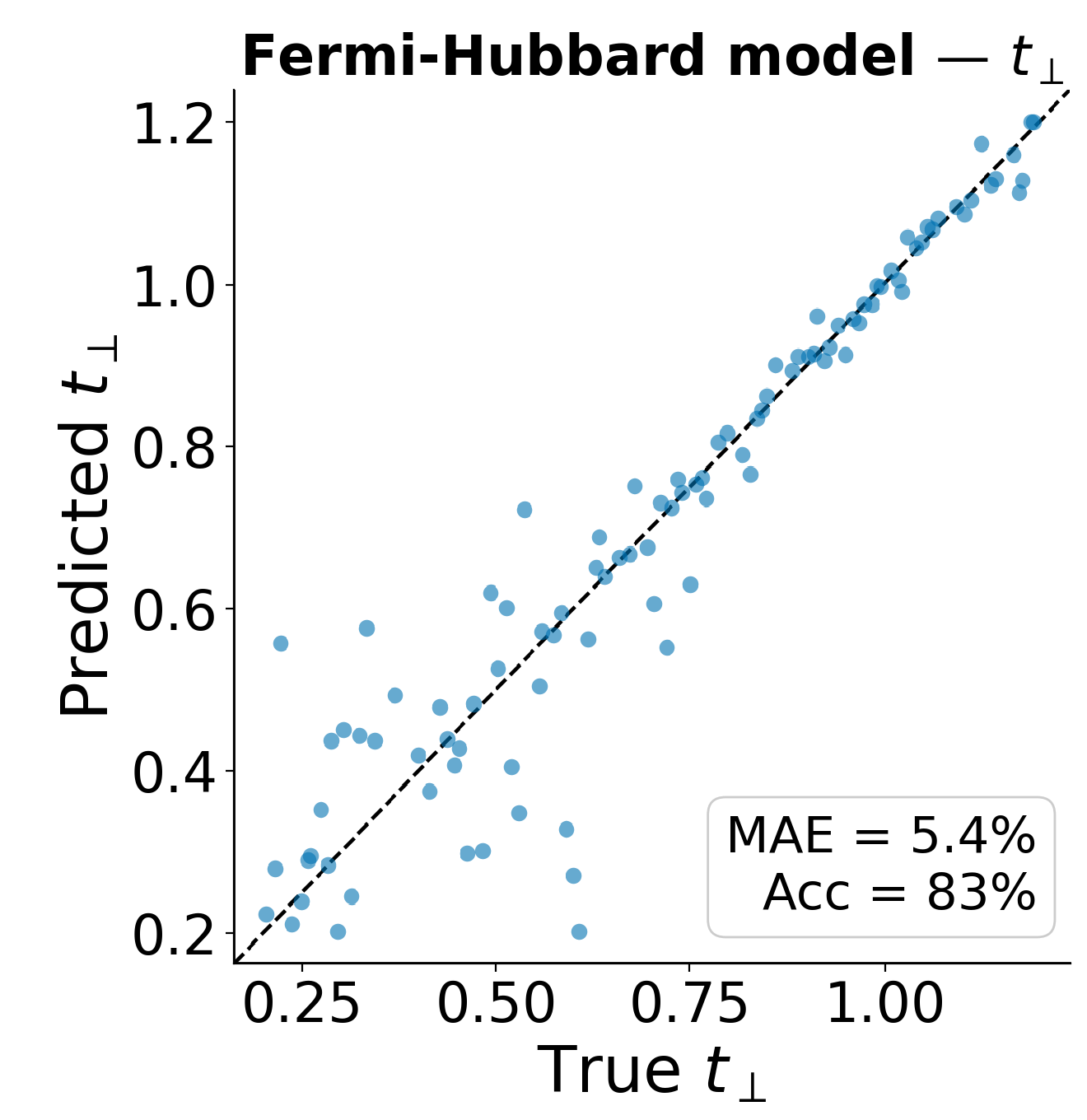}%
    \includegraphics[width=0.24\textwidth]{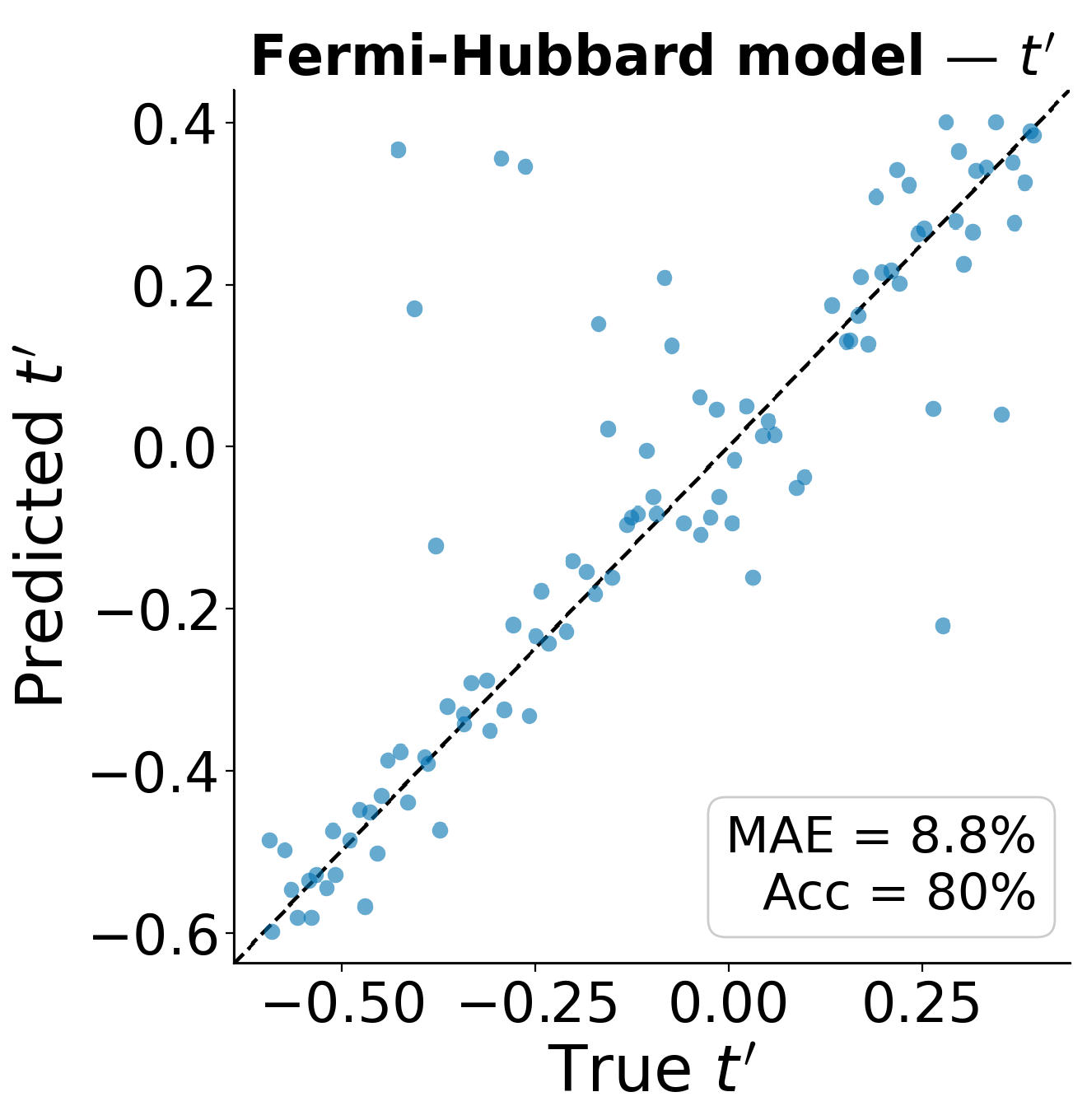}%
    \includegraphics[width=0.24\textwidth]{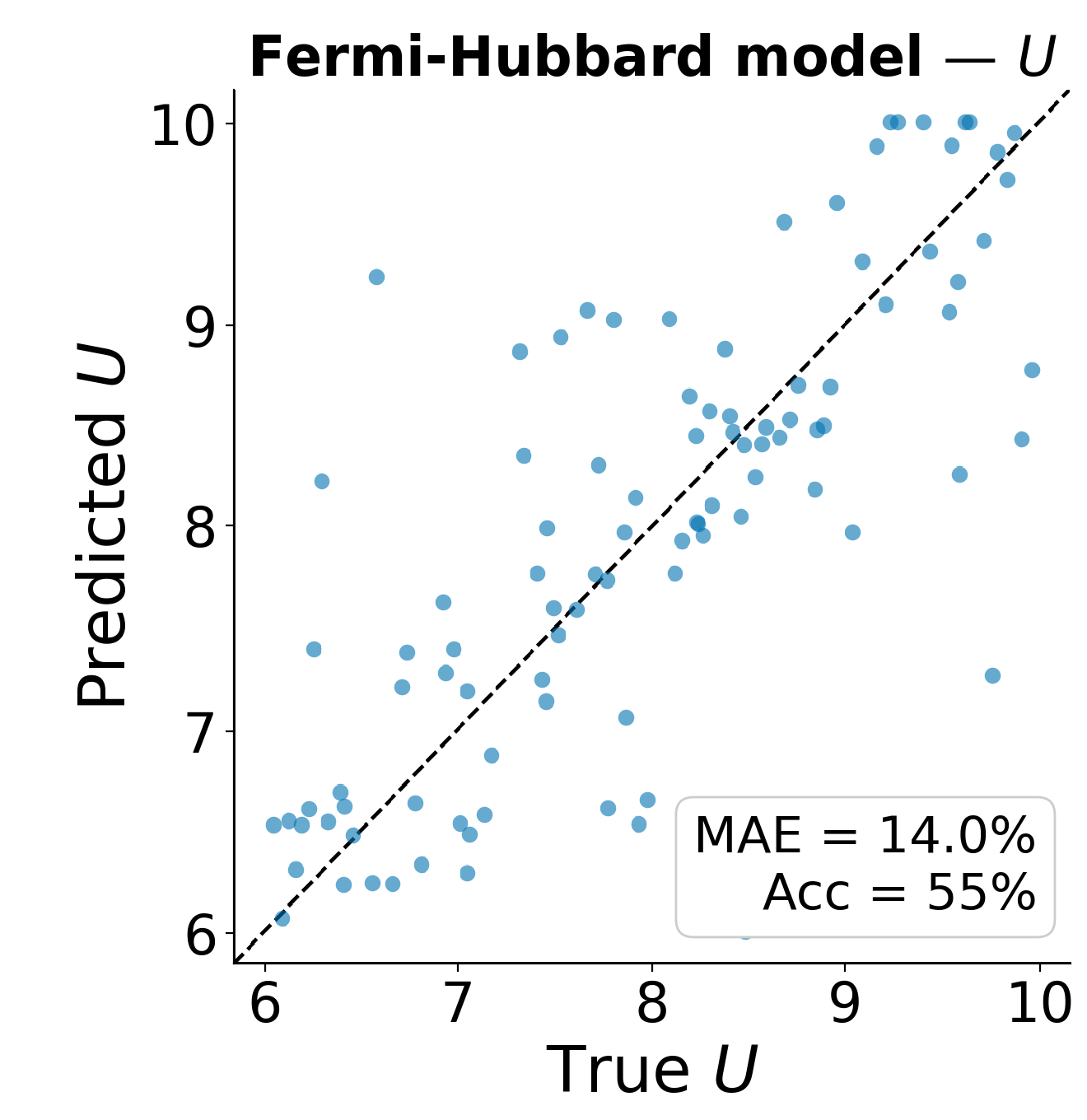}%
    \includegraphics[width=0.24\textwidth]{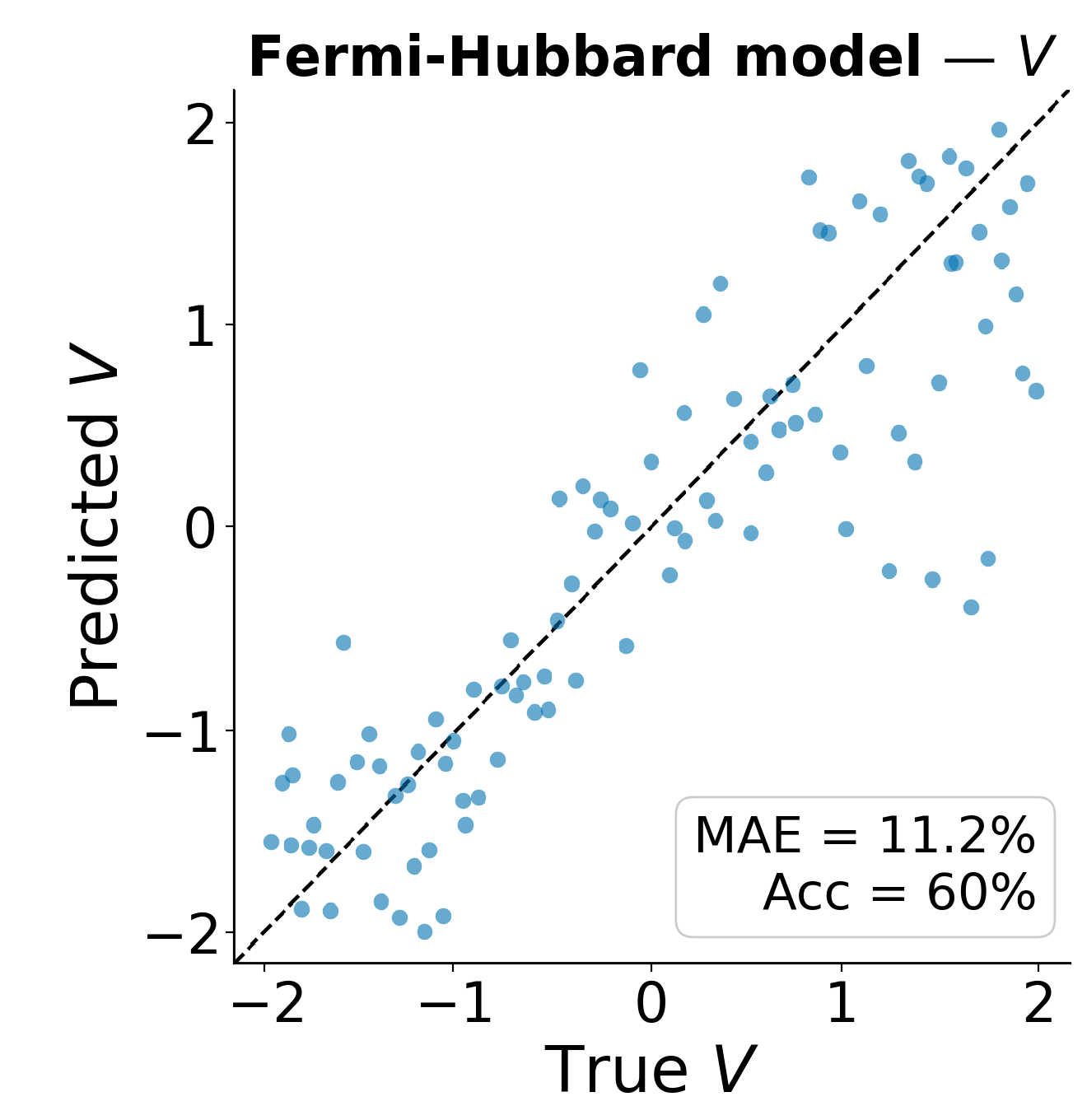}
    \caption{Synthetic benchmark for the extended Fermi--Hubbard model on 100 simulated DSFs: inferred versus true parameter values for $t_{\perp}/t$, $t^\prime/t$, $U/t$, and~$V/t$ using the full GP\,$+$\,U-Net\,$+$\,SIREN pipeline of Fig.~\ref{fig:pipeline}. Dashed lines indicate perfect recovery. The corresponding error-distribution histograms are shown in Appendix~\ref{app:benchmark_ext} (Fig.~\ref{fig:benchmark_FH_hist}).}
    \label{fig:benchmark_FH}
\end{figure*}

\begin{table}[t]
\centering
\caption{Extended Fermi--Hubbard parameter recovery across 100 test spectra.
MAE is normalised by parameter range.
Acc is the fraction of samples within 10\% of range.
Best values for each parameter are shown in \textbf{bold}.}
\label{tab:FH_results}
\resizebox{\columnwidth}{!}{%
\begin{tabular}{l @{\hspace{6pt}} cc @{\hspace{6pt}} cc @{\hspace{6pt}} cc @{\hspace{6pt}} cc}
\hline
\multirow{2}{*}{Method}
  & \multicolumn{2}{c @{\hspace{6pt}}}{$t_\perp$}
  & \multicolumn{2}{c @{\hspace{6pt}}}{$t^\prime$}
  & \multicolumn{2}{c @{\hspace{6pt}}}{$U$}
  & \multicolumn{2}{c}{$V$} \\
  & MAE & Acc & MAE & Acc & MAE & Acc & MAE & Acc \\
\hline
GP                 & 5.5 & 84 & 11.0 & 69 & 17.8 & 39 & 12.7 & 54 \\
SIREN              & 5.8 & 80 & 12.2 & 70 & 15.8 & 49 & 13.0 & 57 \\
GP + U-Net         & 5.5 & \textbf{86} & 10.0 & 71 & 16.7 & 44 & 12.5 & 58 \\
GP + U-Net + SIREN & \textbf{5.4} & 83 & \textbf{8.8} & \textbf{80} & \textbf{14.0} & \textbf{55} & \textbf{11.2} & \textbf{60} \\
\hline
\end{tabular}%
}
\end{table}

\subsubsection{$t$--$J$--$V$}

\begin{figure*}
    \centering
    \includegraphics[width=0.24\textwidth]{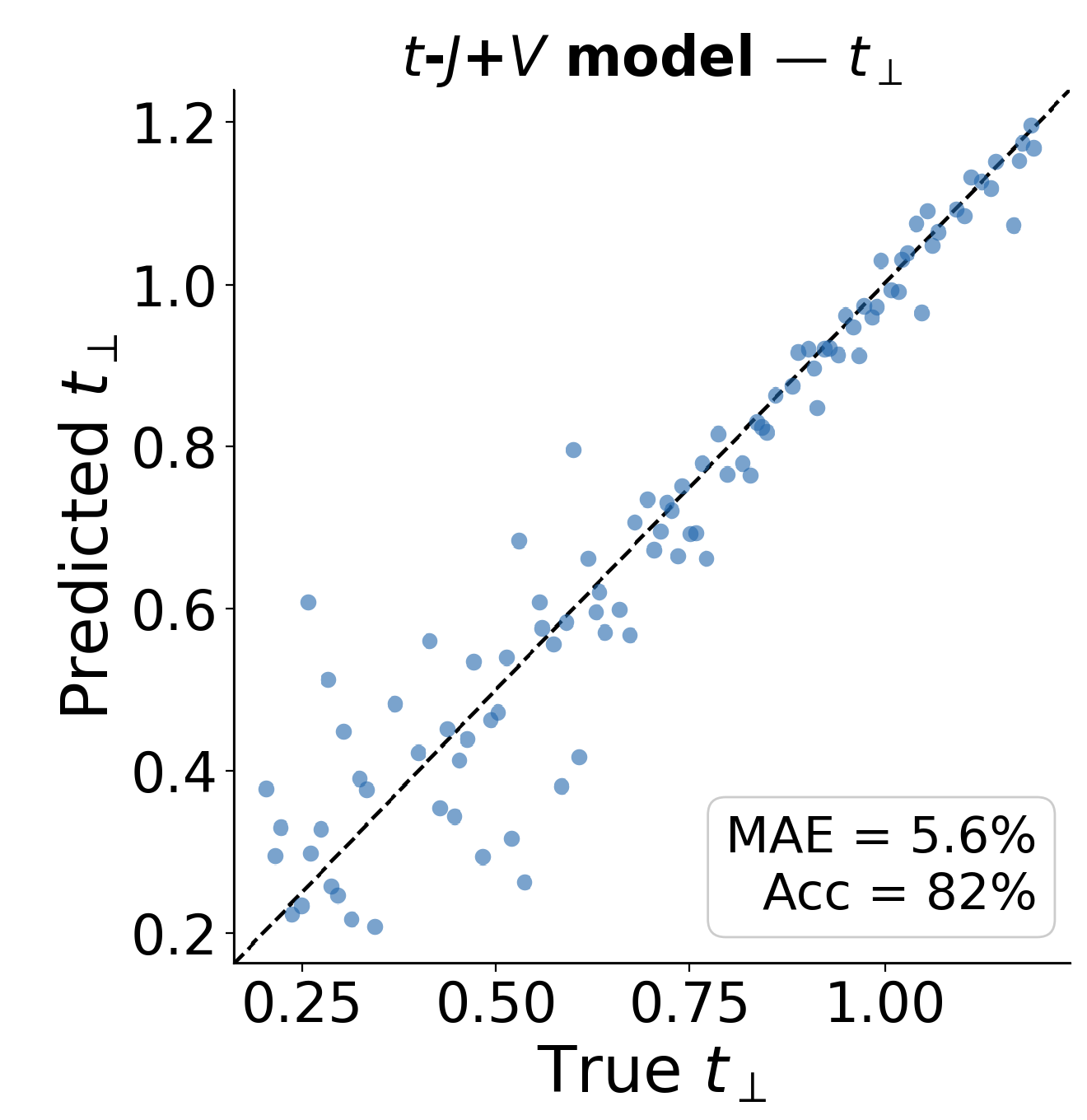}%
    \includegraphics[width=0.24\textwidth]{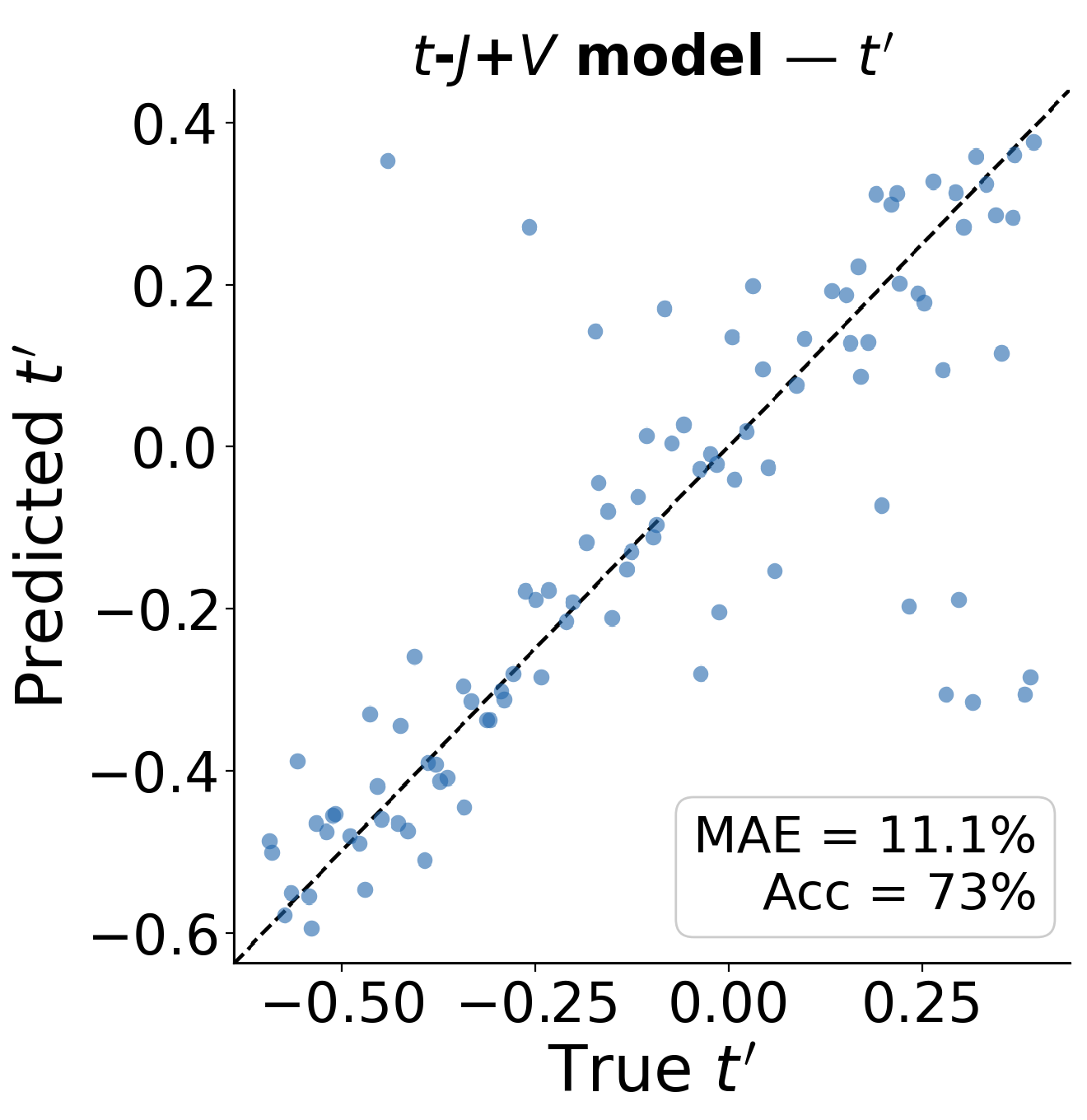}%
    \includegraphics[width=0.24\textwidth]{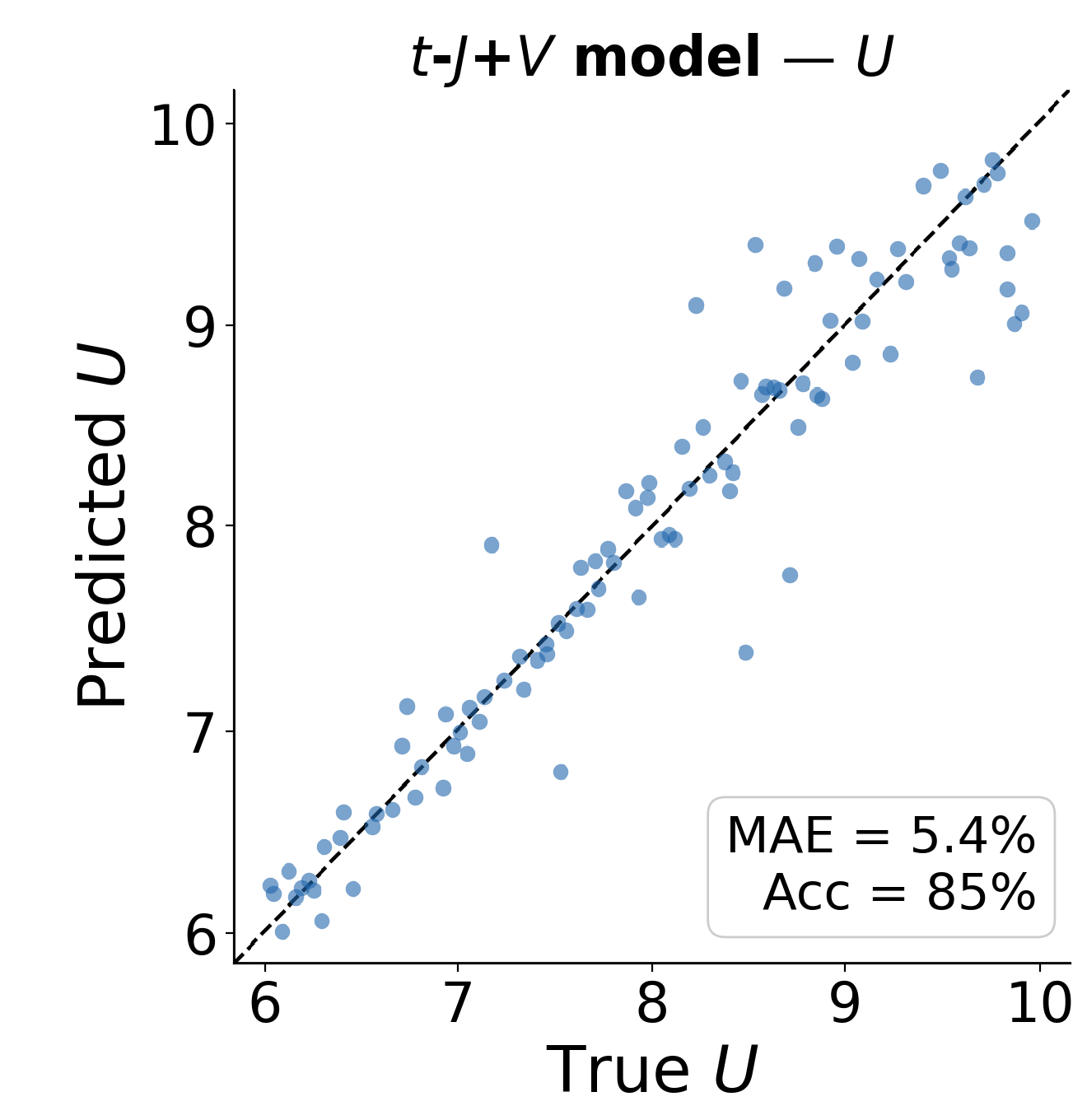}%
    \includegraphics[width=0.24\textwidth]{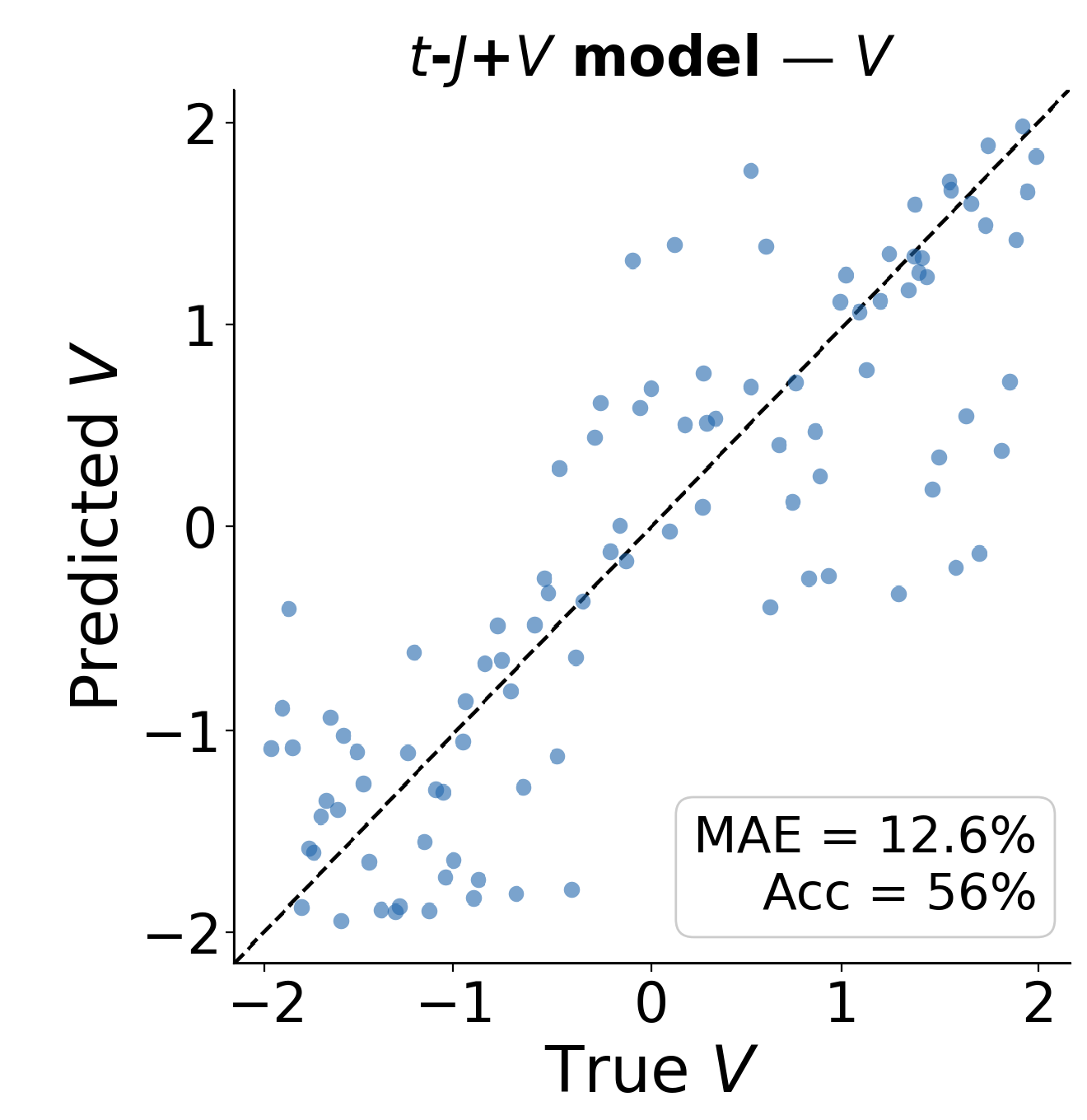}
    \caption{Synthetic benchmark for the $t$--$J$--$V$ model on 100 simulated test DSFs: inferred versus true parameter values for $t_{\perp}/t$, $t^\prime/t$, $U/t$, and~$V/t$ using the full GP\,$+$\,U-Net\,$+$\,SIREN pipeline of Fig.~\ref{fig:pipeline}. Dashed lines indicate perfect recovery. The recovery hierarchy ($t_{\perp}$ and $U$ most accurate, $t^\prime$ and $V$ least) mirrors the Fermi--Hubbard benchmark (Fig.~\ref{fig:benchmark_FH}), indicating that the difficulty is governed by correlating the spectral-weight distribution with each Hamiltonian parameter rather than by the choice of forward model. The corresponding error-distribution histograms are shown in Appendix~\ref{app:benchmark_ext} (Fig.~\ref{fig:benchmark_tJV_hist}).}
    \label{fig:benchmark_tJV}
\end{figure*}

The $t$--$J$--$V$ benchmark (Table~\ref{tab:tJV_results}) follows the same hierarchy as the Fermi--Hubbard case, with the full GP\,$+$\,U-Net\,$+$\,SIREN pipeline of Fig.~\ref{fig:pipeline} being best on all parameters except $t_\perp/t$ accuracy, where the GP\,$+$\,U-Net stage marginally leads ($84\%$ versus $82\%$). The most noteworthy difference is the recovery of $U/t$. The GP alone already achieves MAE\,$=7.0\%$ and Acc\,$=77\%$, against MAE\,$=17.8\%$ and Acc\,$=39\%$ for the Fermi--Hubbard model, and the full pipeline (Fig.~\ref{fig:pipeline}) sharpens this further to MAE\,$=5.4\%$, Acc\,$=85\%$. A likely origin lies in the lower end of the sampled range of $U/t$. At $U/t = 6$ the strong-coupling expansion that maps the Hubbard model onto the $t$--$J$ model~\cite{Schrieffer1966,Chao1978} is no longer well controlled, since terms beyond second order in $t/U$ are not negligible. In the $t$--$J$--$V$ model these terms are absent by construction, and $U$ enters only through the exchange couplings $J_\alpha = 4t_\alpha^2/(U-V)$. For small $U/t$ the ratio $t/J$ is correspondingly small and the exchange strongly shapes the spectrum, so that $J$, and with it $U$, is comparatively easy to recover. In the Fermi--Hubbard model the same low-$U$ spectra also carry the effect of the higher-order terms in $t/U$, which makes $U$ harder to isolate. Consistent with this picture, the $U/t$ errors of the $t$--$J$--$V$ benchmark are smallest at the low end of the sampled range, whereas the Fermi--Hubbard errors show no such dependence. As in the Fermi--Hubbard model, the U-Net feature augmentation improves $t_\perp/t$ and $t^\prime/t$, the SIREN refinement tightens all four estimates, and $V/t$ remains the hardest parameter to constrain (MAE\,$=12.6\%$, Acc\,$=56\%$). Fig.~\ref{fig:benchmark_tJV} shows the inferred versus true scatter for the full pipeline, while the corresponding error-distribution histograms are collected in Appendix~\ref{app:benchmark_ext}.

\begin{table}[t]
\centering
\caption{$t$--$J$--$V$ parameter recovery across 100 test spectra.
MAE is normalised by parameter range.
Acc is the fraction of samples within 10\% of range.
Best values for each parameter are shown in \textbf{bold}.}
\label{tab:tJV_results}
\resizebox{\columnwidth}{!}{%
\begin{tabular}{l @{\hspace{6pt}} cc @{\hspace{6pt}} cc @{\hspace{6pt}} cc @{\hspace{6pt}} cc}
\hline
\multirow{2}{*}{Method}
  & \multicolumn{2}{c @{\hspace{6pt}}}{$t_\perp$}
  & \multicolumn{2}{c @{\hspace{6pt}}}{$t^\prime$}
  & \multicolumn{2}{c @{\hspace{6pt}}}{$U$}
  & \multicolumn{2}{c}{$V$} \\
  & MAE & Acc & MAE & Acc & MAE & Acc & MAE & Acc \\
\hline
GP                 & 6.2 & 83 & 12.7 & 68 & 7.0 & 77 & 13.3 & 55 \\
SIREN              & 10.0 & 61 & 16.5 & 52 & 12.5 & 59 & 22.3 & 26 \\
GP + U-Net         & 5.9 & \textbf{84} & 11.4 & 72 & 6.9 & 78 & 13.2 & 54 \\
GP + U-Net + SIREN & \textbf{5.6} & 82 & \textbf{11.1} & \textbf{73} & \textbf{5.4} & \textbf{85} & \textbf{12.6} & \textbf{56} \\
\hline
\end{tabular}%
}
\end{table}

\section{Results}
\label{sec:results}

Having established on synthetic spectra that the full
GP\,$+$\,U-Net\,$+$\,SIREN pipeline is the most accurate configuration for
both forward models (Tabs.~\ref{tab:FH_results},~\ref{tab:tJV_results}), we
now apply it to the experimental RIXS spectrum of Sr$_{14}$Cu$_{24}$O$_{41}$
reported by Padma \textit{et al.}~\cite{Padma2025}. The inference procedure there followed a different route. They first fix $t = 0.38 \text{ }eV$ and $U = 8t$, and use Bayesian optimization to tune only $t_\perp$ and $t'$, comparing DMRG spectra computed for an undoped ladder against the $40 K$ RIXS data, where the quasiparticle spin-flip branch is suppressed. The nearest-neighbor interaction $V$ is introduced later for the doped calculations that use the $260 K$ spectrum. On the contrary, our work uses only the $260 K$ RIXS spectrum and fits all four parameters ($t_\perp, t', U, V$) simultaneously.

We first pass the measured spectrum through the trained U-Net denoiser. The denoised spectrum is then used as the target $S_{\mathrm{targ}}$ in the cost function, and the full pipeline of Fig.~\ref{fig:pipeline} is run independently for each forward model over the parameter ranges of Eq.~(\ref{eq:param_ranges}). To isolate the role of the nearest-neighbor attraction we set $V=0$ in the inferred model and keep the remaining parameters $(t_\perp/t,\, t'/t,\, U/t)$ at their inferred values. Any change in the simulated spectrum can then be attributed to the attraction alone rather than to a readjustment of the other parameters.

For the $t$--$J$ family it has been predicted that the $t$--$J$ ladder binds doped holes into rung singlet pairs even in the absence of any explicit attractive interaction~\cite{Dagotto1992}. For rung exchange comparable to or exceeding the leg exchange, the doped holes minimize the number of broken rung singlets by pairing on a single rung, so the binding is generated by the exchange couplings and the underlying spin correlations rather than by an attractive term, and it persists down to the isotropic point $J_\perp = J$~\cite{Dagotto1992, Troyer1996}. DMRG studies subsequently confirmed tightly bound rung pairs across the range of exchange ratios relevant here~\cite{White1997}. If the exchange interactions alone already pair the holes, an additional attraction $V$ may be largely redundant in this family. To test this expectation directly, we also consider the original $t$--$J$ model without $V$ and follow the same inference pipeline to fit its remaining parameters $(t_\perp/t,\, t'/t,\, U/t)$ over the ranges of Eq.~(\ref{eq:param_ranges}). The fit uses the $V$-free $t$--$J$ database described in Sec.~\ref{sec:olhd} and Appendix~\ref{app:olhd}. The results are presented in Sec.~\ref{sec:results_tJV}.

The inferred parameters are collected in Table~\ref{tab:exp_inference}. The two model families are analyzed in turn below and compared against each other in Sec.~\ref{sec:pearson_comparison}.

\subsection{Inference from experimental data}
\label{sec:experimental_results}

Since only a single experimental spectrum is available, the uncertainty of the inferred parameters cannot be estimated from repeated measurements. We therefore calibrate it against the synthetic benchmarks of Sec.~\ref{sec:benchmark}, where the ground truth is known. For each parameter~$\theta_i$ we take the standard deviation~$\sigma_i$ of the inference errors $\theta_i^{(\mathrm{pred})} - \theta_i^{(\mathrm{true})}$ over the 100 synthetic test spectra as an empirical estimate of the pipeline's resolving power, and report these~$\sigma_i$ as the uncertainties in Table~\ref{tab:exp_inference}. It assumes that the experimental spectrum is statistically like the synthetic ones and, in particular, that the forward model is correct. It therefore does not account for systematic errors between the simulated quantity and the experimentally extracted one. We return to this point in Sec.~\ref{sec:discussion}.

\begin{table*}[t]
\centering
\caption{Hamiltonian parameters inferred from the experimental RIXS spectrum
of Sr$_{14}$Cu$_{24}$O$_{41}$ using the full
GP\,$+$\,U-Net\,$+$\,SIREN pipeline.  The first two rows are the
four-parameter fits of the extended Fermi--Hubbard and $t$--$J$--$V$ models.
The third row is the plain $t$--$J$ model without $V$, obtained as a refit
over the remaining three parameters on the $V$-free $t$--$J$ database
(Sec.~\ref{sec:olhd}).
Uncertainties~$\sigma$ are the standard deviations of the
benchmark error distributions over 100 synthetic test spectra.  Those of the
plain $t$--$J$ refit are adopted from the four-parameter $t$--$J$--$V$
benchmarks.  All quantities
are given in units of the leg hopping~$t$.  The super-exchange couplings
$J_\alpha = 4t_\alpha^{2}/(U{-}V)$ derived from these parameters are reported
in Table~\ref{tab:exchange_couplings}.  The last row lists the previously
reported values of Padma \textit{et al.}~\cite{Padma2025} for comparison.}
\label{tab:exp_inference}
\begin{tabular*}{\textwidth}{l @{\extracolsep{\fill}} cccc}
\hline
 & $t_{\perp}/t$ & $t'/t$ & $U/t$ & $V/t$ \\
\hline
Ext.\ Fermi--Hubbard      & $0.86 \pm 0.09$ & $0.03 \pm 0.16$ & $7.70 \pm 0.80$ & $-1.23 \pm 0.58$ \\
$t$--$J$--$V$              & $0.80 \pm 0.09$ & $0.04 \pm 0.20$ & $9.79 \pm 0.33$ & $-2.00 \pm 0.67$ \\
$t$--$J$ (refit with $V=0$)          & $0.90 \pm 0.09$ & $0.36 \pm 0.20$ & $10.00 \pm 0.33$ & $0$ \\
Padma \textit{et al.}~\cite{Padma2025} & $0.84$ & $-0.30$ & $6.75$ & $-1.25$ \\
\hline
\end{tabular*}
\end{table*}

\subsubsection{Extended Fermi--Hubbard model}
\label{sec:results_FH}

The extended Fermi--Hubbard inference can be compared directly against the reference values of Padma \textit{et al.}~\cite{Padma2025}, which were reported for the same Hamiltonian. The rung hopping essentially reproduces the reference, with $t_\perp/t = 0.86 \pm 0.09$ lying $0.2\,\sigma$ above the reported $t_{\perp}^{\text{Padma}}=0.84$. The on-site repulsion is inferred slightly higher than the reference $U^{\text{Padma}} = 6.75\,t$, at $U = 7.70 \pm 0.80\,t$, a deviation of $1.2\,\sigma$ that is not statistically significant. The attractive nearest-neighbor interaction is confirmed, with $V = -1.23 \pm 0.58\,t$ departing from the reference $V^{\text{Padma}} = -1.25\,t$ by a mere $0.03\,\sigma$.

The clearest departure from the reference concerns the diagonal hopping. The inferred $t'/t = 0.03 \pm 0.16$ is compatible with zero, whereas Padma \textit{et al.} report $t' = -0.30\,t$. The offset $\Delta t' = 0.33\,t$ amounts to $2.1\,\sigma$, but the inferred value itself lies only $0.2\,\sigma$ from zero. This offset can be understood as a consequence of the different fitting strategies followed in each case. Ref.~\cite{Padma2025} fixes $t'$ by fitting the two-triplon dispersion of the undoped ladder, whereas here $t'$ is inferred from the doped dynamical spin structure factor simultaneously with $t_\perp$, $U$, and $V$. 

\begin{figure}
    \centering
    \includegraphics[width=\linewidth]{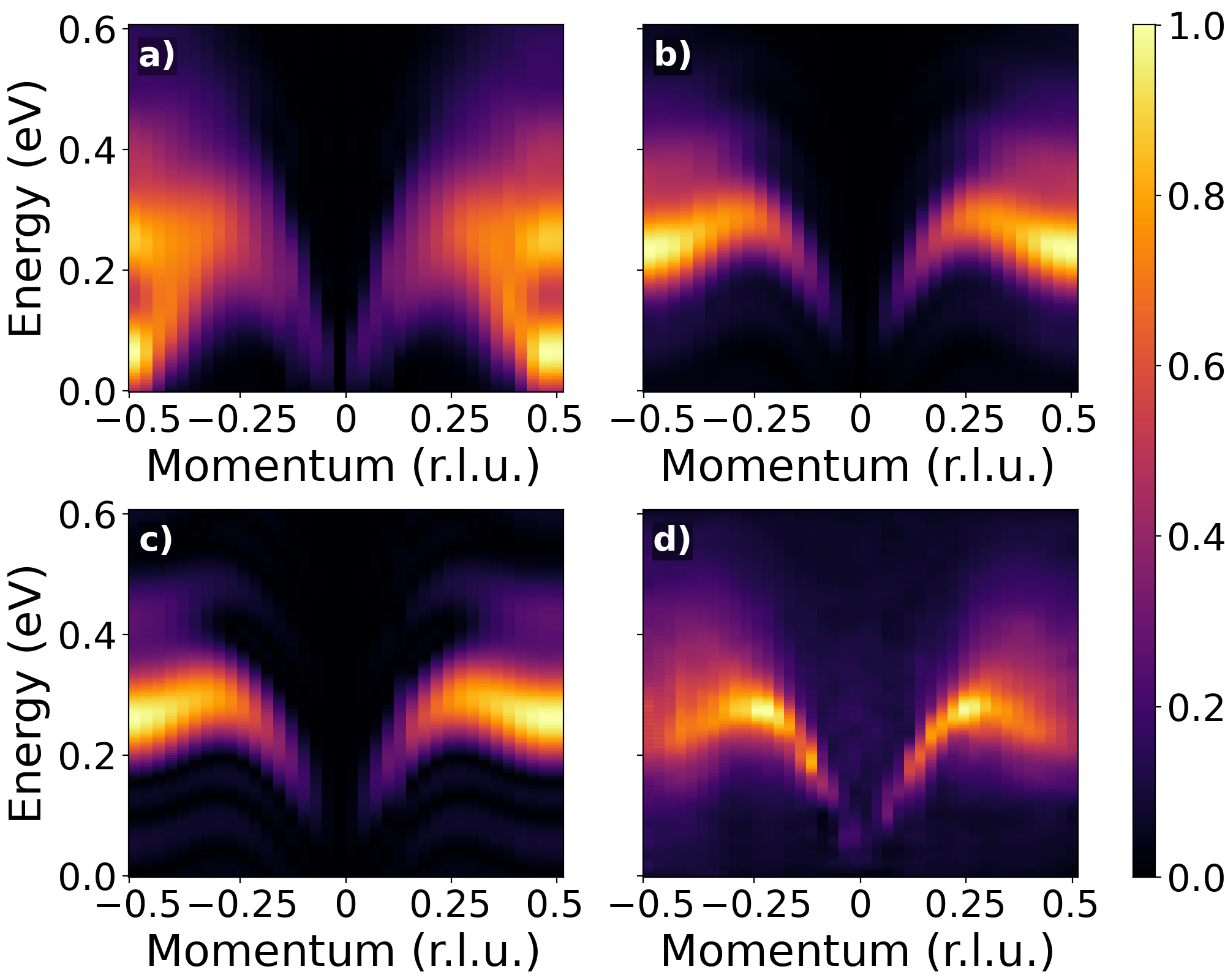}
    \caption{Dynamical spin structure factor of Sr$_{14}$Cu$_{24}$O$_{41}$ in the Fermi--Hubbard family. \textbf{a)}~Extended Fermi--Hubbard model at the inferred parameters with $V$ set to zero (no refit), exposing the quasiparticle spin-flip branch. \textbf{b)}~Extended Fermi--Hubbard model at the reference parameters of Padma \textit{et al.}~\cite{Padma2025} (last row of Table~\ref{tab:exp_inference}). \textbf{c)}~Extended Fermi--Hubbard model at the parameters inferred in this work (first row of Table~\ref{tab:exp_inference}). \textbf{d)}~Experimentally measured RIXS spectrum~\cite{Padma2025}. Intensities are normalized to unity. Comparing (a) with (b)--(d) shows that the attractive $V$ suppresses the quasiparticle spin-flip branch, leaving only the two-triplon continuum. The spectra of (b) and (c) are nearly identical although the parameter sets that generate them differ, most notably in $U$ and $t'$, illustrating the ill-conditioning of the inverse problem.}
    \label{fig:FH_comparison}
\end{figure}

Fig.~\ref{fig:FH_comparison} compares the dynamical spin structure factors of the Fermi--Hubbard family with the measured spectrum. The role of the nearest-neighbor attraction is apparent from the $V=0$ panel. At $\delta = 6.25\%$ hole doping, the bare Fermi-Hubbard model predicts quasiparticle spin-flip excitations appearing below the two-triplon continuum~\cite{Padma2025}, a feature that is absent from the experimental RIXS data, which instead shows a clean two-triplon continuum. Without the attraction this quasiparticle spin-flip branch is clearly visible and overlaps the two-triplon continuum above it, whereas with the attractive $V$ switched on the branch is suppressed and the simulated DSF agrees far more closely with experiment. We quantify this ``closeness'' in Sec.~\ref{sec:pearson_comparison}. A second observation concerns the spectra evaluated at the reference and at the inferred parameters. The two parameter sets differ appreciably in the on-site repulsion ($U = 6.75\,t$ against $7.70\,t$) and the diagonal hopping ($t' = -0.30\,t$ against $0.03\,t$), yet they produce nearly indistinguishable spectra. This is the spectral signature of the ill-conditioning of the inverse problem. Distinct points in the parameter space of a single forward model map to almost identical observables.

\subsubsection{$t$--$J$--$V$ model}
\label{sec:results_tJV}

We now turn to the $t$--$J$--$V$ model (second row of Table~\ref{tab:exp_inference}). The inferred attraction $V/t = -2.0$ lies exactly at the lower boundary of the sampled parameter range of Eq.~(\ref{eq:param_ranges}). This value originates from the SIREN refinement stage (Sec.~\ref{sec:siren}) and is clipped at the boundary, since estimates lying outside the training ranges are not trusted.

The energy scales that shape the magnetic spectrum directly are the exchange couplings $J_\alpha = 4t_\alpha^2/(U-V)$, and we therefore also express the fit in terms of these. Here and in what follows the couplings are labeled as the hopping amplitudes, $J \equiv J_{\mathrm{leg}}$, $J_\perp \equiv J_{\mathrm{rung}}$, and $J' \equiv J_{\mathrm{diag}}$, matching the bond directions $\alpha \in \{\mathrm{leg}, \mathrm{rung}, \mathrm{diag}\}$ of Eq.~(\ref{eq:kinetic}).

These couplings are collected in Table~\ref{tab:exchange_couplings}. For the $t$--$J$--$V$ model the leg and rung couplings are well determined, $J/t = 0.339 \pm 0.062$ and $J_\perp/t = 0.217 \pm 0.057$, giving a ratio $J_\perp/J = t_\perp^2/t^2 = 0.64$. This ratio lies below the isotropic point ($J_\perp = J$), on the weak-rung rather than the strong-rung ($J_\perp \gg J$) side. Pairing generated by the exchange alone has been established from strong rung coupling down to the isotropic point~\cite{Dagotto1992, Troyer1996}, so the inferred ratio lies just outside this regime. In the $t$--$J$--$V$ model, however, the binding does not rely on the exchange alone. The inferred attraction $V/t = -2.0$ lowers the energy of holes on neighboring sites and thereby favors their pairing~\cite{Padma2025}.

Their uncertainties are obtained directly from the synthetic benchmark set. For each of the 100 benchmark spectra we evaluate $J_\alpha$ twice, once from the predicted parameter set $\boldsymbol{\theta}^{(\mathrm{pred})}$ and once from the true one $\boldsymbol{\theta}^{(\mathrm{true})}$. The standard deviation of the 100 resulting differences then defines $\sigma(J_\alpha)$. By comparing this result for $\sigma(J)$ with an analytical error propagation, we found that  the latter underestimates $\sigma(J)$ by nearly $80\%$.

\begin{figure}[h!]
    \centering
    \includegraphics[width=\linewidth]{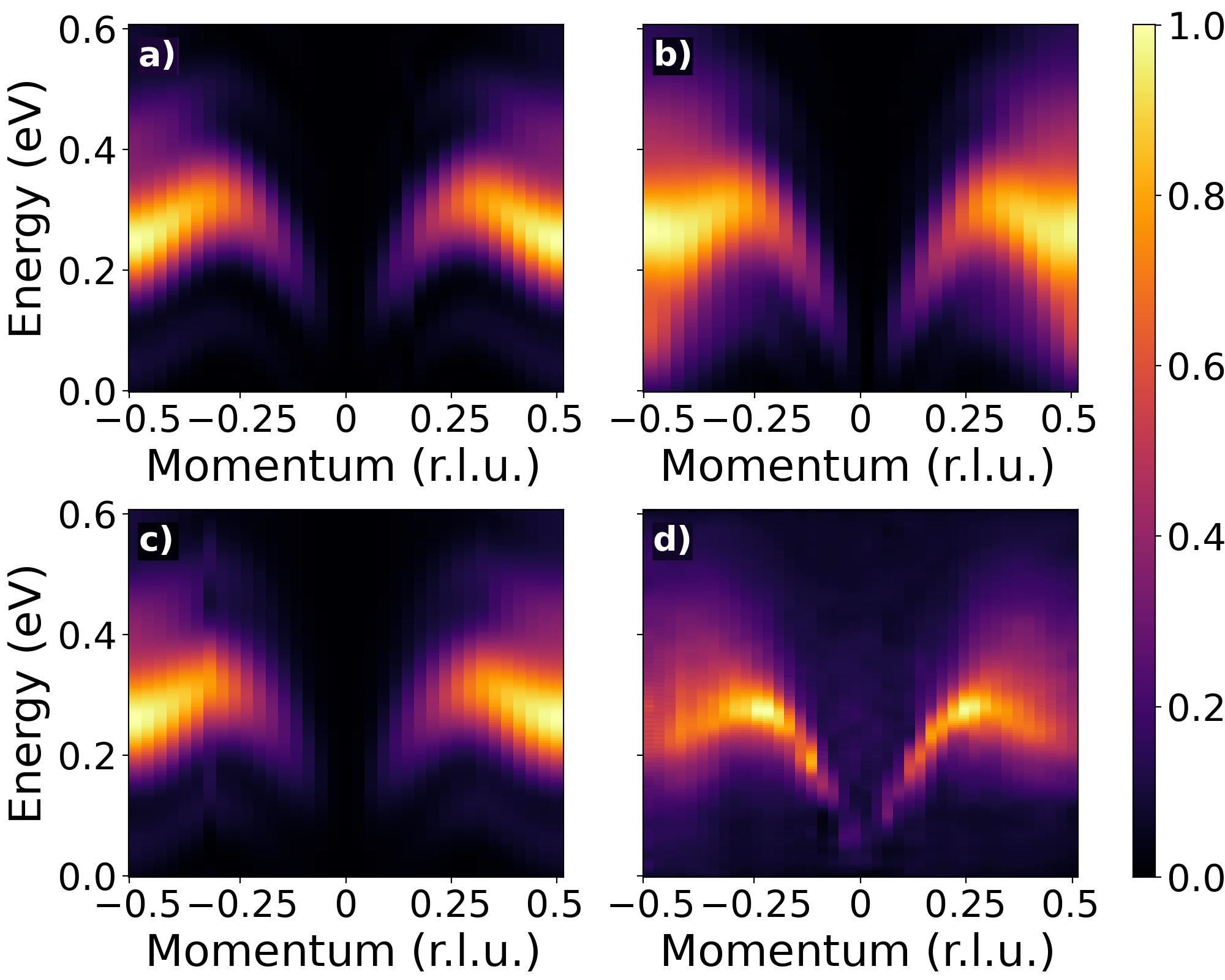}
    \caption{Dynamical spin structure factor of Sr$_{14}$Cu$_{24}$O$_{41}$ in the $t$--$J$ family. \textbf{a)}~Best fit of the $t$--$J$--$V$ model (second row of Table~\ref{tab:exp_inference}). \textbf{b)}~$t$--$J$--$V$ model at the inferred parameters with $V$ forced to zero (no refit). \textbf{c)}~Refit of the plain $t$--$J$ model without $V$ (third row of Table~\ref{tab:exp_inference}). \textbf{d)}~Experimentally measured RIXS spectrum~\cite{Padma2025}. Intensities are normalized to unity. In contrast to the Fermi--Hubbard case of Fig.~\ref{fig:FH_comparison}, none of the simulated panels exhibits a distinct quasiparticle spin-flip branch.}
    \label{fig:tJ_comparison}
\end{figure}

Fig.~\ref{fig:tJ_comparison} compares the $t$--$J$--$V$ fit with the same model at $V=0$. In contrast to the Fermi--Hubbard case of Fig.~\ref{fig:FH_comparison}, neither simulated spectrum exhibits a distinct quasiparticle spin-flip branch. Removing the attraction nonetheless changes the spectrum. Without $V$ the lobes near $q = \pm\pi$ become noticeably thicker and extend to lower energies, indicating that a weak contribution of the quasiparticle spin-flip channel may arise once the attraction no longer binds the holes.

The diagonal exchange is again not meaningfully resolved in the $t$--$J$--$V$ fit. $J'/t = 0.0005 \pm 0.025$ is consistent with zero, a direct consequence of $J' \propto t'^{\,2}$ together with the diagonal hopping not being resolved ($t'/t = 0.04 \pm 0.20$).

\begin{table}[t]
\centering
\caption{Exchange couplings of the inferred $t$--$J$--$V$ model and of the
plain $t$--$J$ refit without $V$, obtained from
$J_\alpha = 4t_\alpha^{2}/(U{-}V)$ with the parameters of
Table~\ref{tab:exp_inference}.  Uncertainties are obtained from the synthetic
benchmark set by the sample-by-sample procedure described in the main text.
The $t$--$J$ (refit with $V=0$) uncertainty column reuses the four-parameter benchmark
calibration and is approximate.  Values are given in units of~$t$.}
\label{tab:exchange_couplings}
\begin{tabular*}{\columnwidth}{l @{\extracolsep{\fill}} cc}
\hline
 & $t$--$J$--$V$ & $t$--$J$ (refit with $V=0$) \\
Bond & $J_\alpha/t$ & $J_\alpha/t$ \\
\hline
Leg ($J$)          & $0.339 \pm 0.062$  & $0.400 \pm 0.062$ \\
Rung ($J_\perp$)   & $0.217 \pm 0.057$  & $0.324 \pm 0.057$ \\
Diagonal ($J'$)    & $0.0005 \pm 0.025$ & $0.052 \pm 0.025$ \\
\hline
$J_\perp/J$        & $0.64$ & $0.81$ \\
\hline
\end{tabular*}
\end{table}

Setting $V=0$ at otherwise fixed parameters does not show what the plain $t$--$J$ model itself can describe. As anticipated in Sec.~\ref{sec:results}, we therefore also refit the plain $t$--$J$ model without $V$ (third row of Table~\ref{tab:exp_inference}). The refit returns $U/t = 10.0$, the upper end of the sampled range. Here too the gradient-based SIREN refinement (Sec.~\ref{sec:siren}) pushes the estimate against the limit of the training range, where it is held. The remaining parameters are shifted appreciably with respect to the $t$--$J$--$V$ fit, most notably the diagonal hopping, $t'/t = 0.36 \pm 0.20$ against $0.04 \pm 0.20$. This is expected, since removing the attraction changes the parameter space and the refitted values absorb that change. A more meaningful comparison of the two fits is therefore provided by the exchange couplings of Table~\ref{tab:exchange_couplings}.

The refit yields larger couplings than the $t$--$J$--$V$ fit, $J/t = 0.400$ and $J_\perp/t = 0.324$ against $0.339$ and $0.217$, and a correspondingly larger ratio $J_\perp/J = 0.81$ against $0.64$. Both ratios lie slightly below the isotropic point ($J_\perp = J$), on the weak-rung side, just outside the regime in which pairing by the exchange alone has been established~\cite{Dagotto1992, Troyer1996}. In the $t$--$J$--$V$ fit the attraction $V$ can supply the binding there, whereas the refit has no such term. The diagonal exchange of the refit, $J'/t = 0.052 \pm 0.025$, is two orders of magnitude larger than in the $t$--$J$--$V$ fit, reflecting its larger $t'/t$.

Fig.~\ref{fig:tJ_comparison}(c) shows the spectrum of the refit. It has the same overall shape as that of the $t$--$J$--$V$ fit in panel~(a). Unlike the $t$--$J$--$V$ model with $V$ forced to zero in panel~(b), the refit shows no thickening of the lobes near $q = \pm\pi$, so the quasiparticle spin-flip channel is suppressed even without the attraction. Two differences in the refitted parameters may account for this. Its ratio $J_\perp/J = 0.81$ lies closer to the isotropic point, down to which pairing by the exchange alone has been established~\cite{Dagotto1992, Troyer1996}. Moreover, its diagonal hopping, $t'/t = 0.36 \pm 0.20$, is no longer compatible with zero within one standard deviation. The ladders studied in Refs.~\cite{Dagotto1992, Troyer1996} contain no diagonal coupling, so the diagonal terms may contribute to the suppression of the quasiparticle spin-flip channel even at $J_\perp/J < 1$. Once its parameters are free to readjust.

\subsection{Quantifying the comparison}
\label{sec:pearson_comparison}

To quantify how well each inferred model reproduces the experimental spectrum, we compute the Pearson correlation~$r$ between the simulated and measured dynamical spin structure factors (Eq.~(\ref{eq:pearson_loss})). Table~\ref{tab:pearson} collects these values for the two four-parameter model fits and for the same two models with $V$ set to zero at their inferred parameters (Sec.~\ref{sec:results}), together with the plain $t$--$J$ refit of Sec.~\ref{sec:results_tJV}. The single closest agreement is achieved by the extended Fermi--Hubbard model with attractive $V$ ($r = 0.899$). More informative than the ranking itself, however, is how $r$ responds to $V$ within each forward-model family, because the two families respond in vastly different ways.

\begin{table}[t]
\centering
\caption{Pearson correlation~$r$ between each simulated dynamical spin structure factor and the experimental RIXS spectrum, evaluated via Eq.~(\ref{eq:pearson_loss}) on $\log(1+S)$ of the peak-normalized spectra. The two $V=0$ rows are the corresponding four-parameter models evaluated at their inferred parameters with $V$ set to zero (no refit). The plain $t$--$J$ row is the refit without $V$ (third row of Table~\ref{tab:exp_inference}). The $V$ values quoted match the corresponding rows of Table~\ref{tab:exp_inference}.}
\label{tab:pearson}
\begin{tabular*}{\columnwidth}{l @{\extracolsep{\fill}} c}
\hline
Model & $r$ \\
\hline
Ext.\ Fermi--Hubbard ($V = -1.23\,t$) & $0.899$ \\
$t$--$J$--$V$ ($V = -2.0\,t$)         & $0.861$ \\
$t$--$J$ (refit with $V = 0$)        & $0.854$ \\
$t$--$J$--$V$ ($V = 0$ forced)               & $0.840$ \\
Ext.\ Fermi--Hubbard ($V = 0$ forced)       & $0.678$ \\
\hline
\end{tabular*}
\end{table}

In the Fermi--Hubbard family the attraction is decisive. The correlation rises from $r = 0.678$ at $V = 0$ to $r = 0.899$ with the inferred attraction, an increase of $\Delta r = +0.221$. In the $t$--$J$ family the response is much weaker. Setting $V = 0$ at the inferred parameters lowers the correlation only from $r = 0.861$ to $r = 0.840$, a change of $\Delta r = 0.021$ in favor of the attraction. The attraction is not without effect, as it concentrates the spectral weight near $q = \pm\pi$ (Fig.~\ref{fig:tJ_comparison}), but this reshaping of the two-triplon continuum barely changes the overall agreement with experiment. That switching off $V$ hardly alters the agreement illustrates the difficulty of the inverse problem. In the $t$--$J$--$V$ model the spectrum constrains $V$ only weakly, so that distinct values of $V$ yield nearly equally good fits. This is consistent with the synthetic benchmarks, in which $V/t$ is the hardest parameter to recover in the $t$--$J$--$V$ model (MAE\,$=12.6\%$, Acc\,$=56\%$, Table~\ref{tab:tJV_results}), and with the inferred value $V/t = -2.0$ lying at the boundary of the sampled range.

The plain $t$--$J$ refit supports the same conclusion. Its correlation, $r = 0.854$, is nearly that of the $t$--$J$--$V$ fit, $r = 0.861$, so the refitted model reproduces the measured spectrum nearly as well without an attractive interaction. This test differs from the $V = 0$ rows of Table~\ref{tab:pearson}, in which $V$ is set to zero while the remaining parameters are held at their inferred values.

\section{Discussion and Outlook}
\label{sec:discussion}

Comparing the simulated dynamical spin structure factors produced at the inferred Hamiltonian parameters with the experimentally measured spectrum (Figs.~\ref{fig:FH_comparison} and~\ref{fig:tJ_comparison}) reveals that although the overall dispersion of the two-triplon continuum is well reproduced, the location of where spectral weight is focused differs. In the simulated $S(q,\omega)$, the spectral weight is concentrated near the zone boundary $q \approx \pm\pi$. In the experimental spectrum, by contrast, spectral weight is focused on $q \approx \pm\pi/2$. This discrepancy cannot be eliminated by adjusting the Hamiltonian parameters within the ranges explored in our inference pipeline, and we therefore consider whether it reflects a systematic difference between the quantity we simulate and the quantity extracted from experiment.

The target spectrum used in our inference pipeline~\cite{Padma2025} is extracted by subtracting the non-magnetic contributions (elastic line, phonons) from the raw spectra, normalizing the remaining intensity to the orbital excitation cross-section, and dividing by the single-ion spin-flip scattering amplitude $R_{\mathrm{spin}}$.  This procedure relies on the factorization $I_{\mathrm{spin}} \propto R_{\mathrm{spin}} \times S(q,\omega)$, which holds at leading order in the ultrashort core-hole lifetime (UCL) expansion of the RIXS cross-section in the non-spin-conserving (NSC) channel~\cite{RevModPhys.83.705, PhysRevX.6.021020, PhysRevB.99.205130}.  

Two approximations enter at this stage.  First, the measurements of Padma $\text{et al}$.~\cite{Padma2025} were performed without outgoing photon polarization analysis, so the recorded intensity is the incoherent sum of the NSC and spin-conserving (SC) channels. The SC channel probes $\Delta S = 0$. Although this channel is typically weaker by roughly an order of magnitude at the Cu $L_3$ edge~\cite{PhysRevB.99.205130,PhysRevX.6.021020}, its contribution is absorbed into the extracted spectrum rather than separated out. Second, even within the NSC channel, the factorization $I_{\mathrm{spin}} \propto R_{\mathrm{spin}} \times S(q,\omega)$ is only the first term of the UCL expansion. Jia $\text{et al.}$.~\cite{PhysRevX.6.021020} showed that higher-order corrections mix spin and charge degrees of freedom and can redistribute spectral weight to momenta where $S(q,\omega)$ alone predicts little intensity, with the discrepancy growing upon doping.

Both effects could contribute to the spectral weight redistribution observed in our comparison. The experimental spectrum contains beyond-$S(q,\omega)$ contributions that might shift weight toward intermediate momenta, while our simulated forward model produces only $S(q,\omega)$ and therefore cannot reproduce this shift regardless of the Hamiltonian parameters chosen.

\begin{figure*}[t]
    \centering
    \begin{minipage}[t]{0.32\textwidth}\centering \textbf{a)}\\[-2pt]\includegraphics[width=\linewidth]{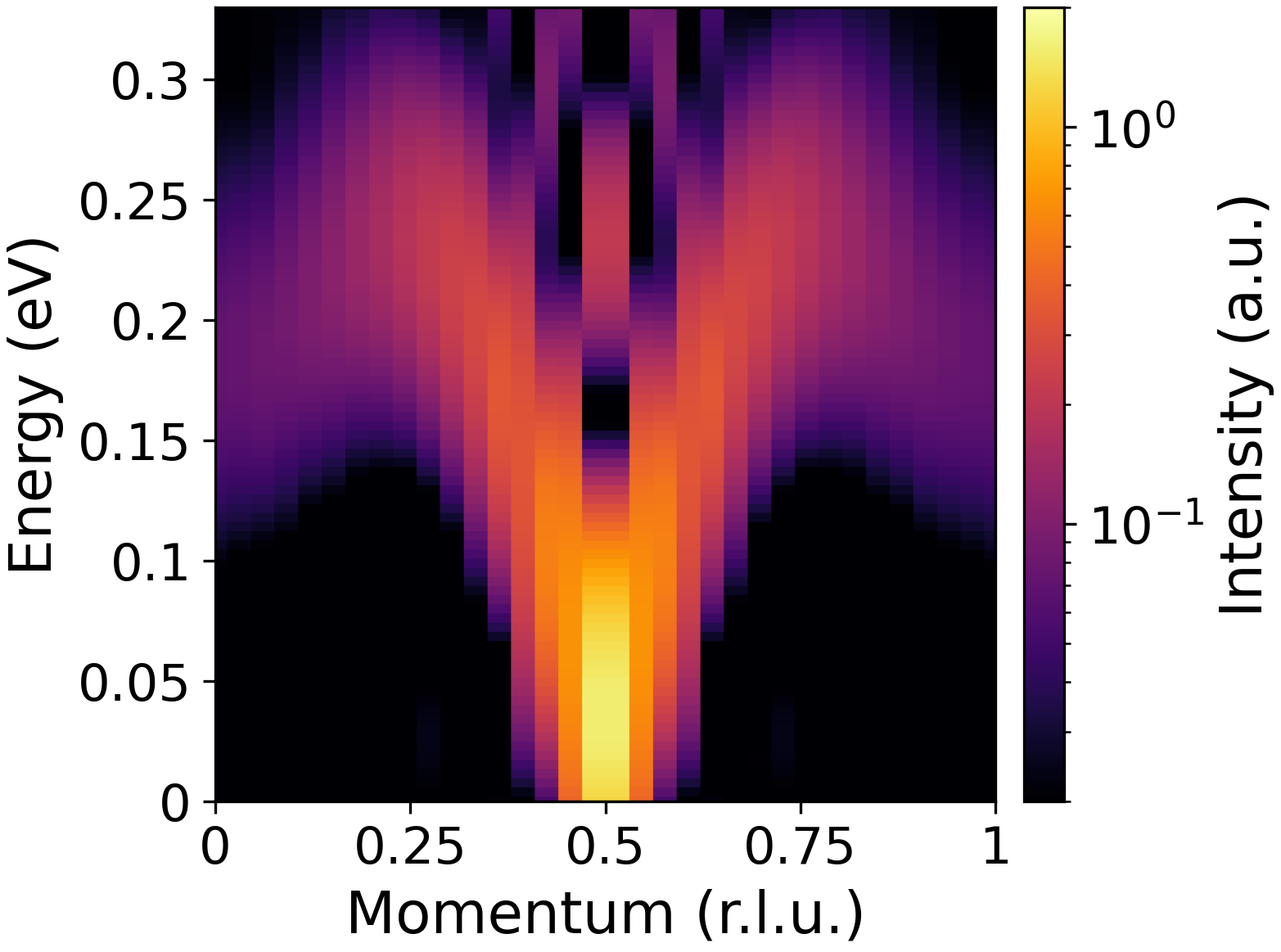}\end{minipage}\hfill
    \begin{minipage}[t]{0.32\textwidth}\centering \textbf{b)}\\[-2pt]\includegraphics[width=\linewidth]{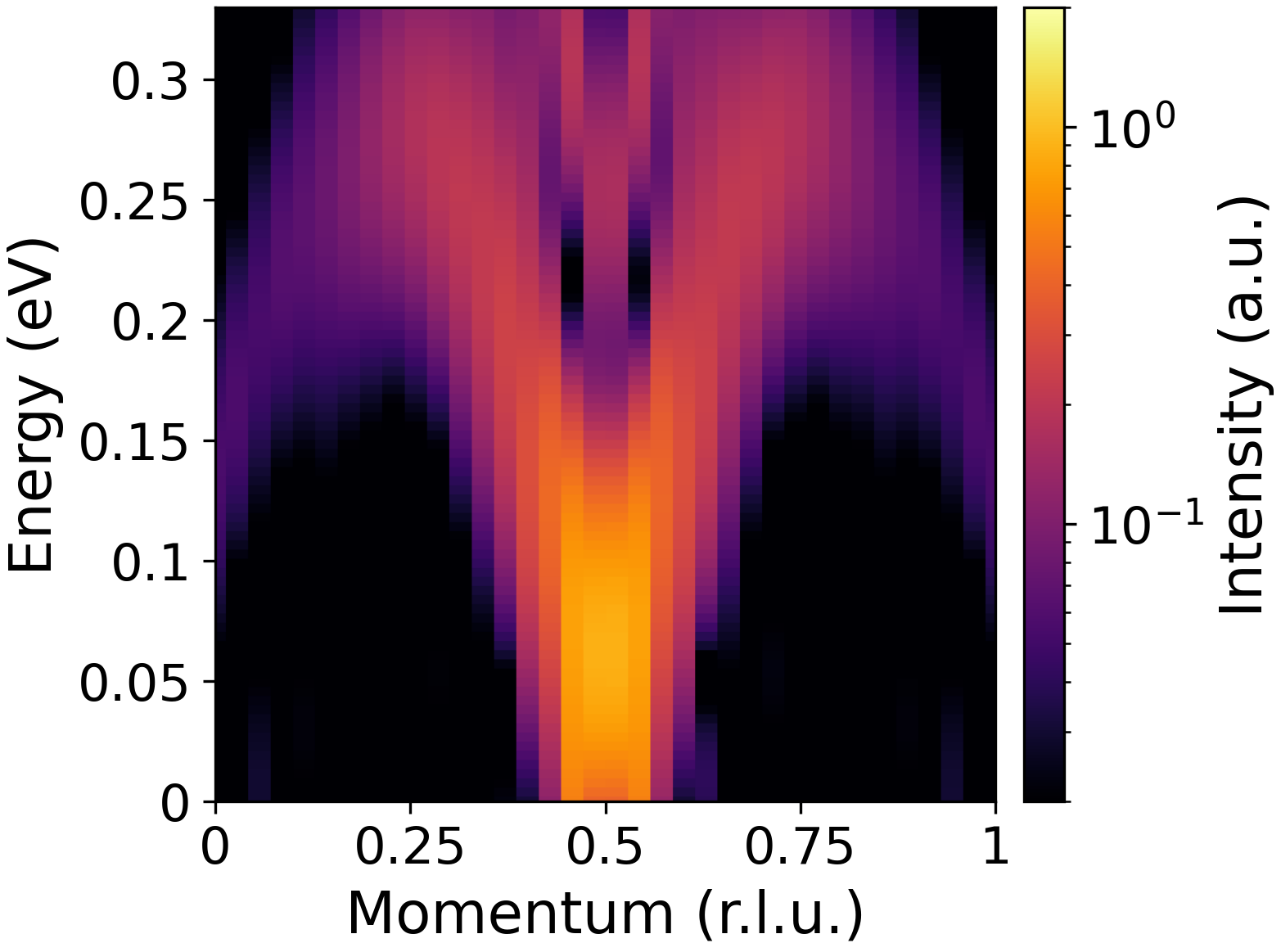}\end{minipage}\hfill
    \begin{minipage}[t]{0.32\textwidth}\centering \textbf{c)}\\[-2pt]\includegraphics[width=\linewidth]{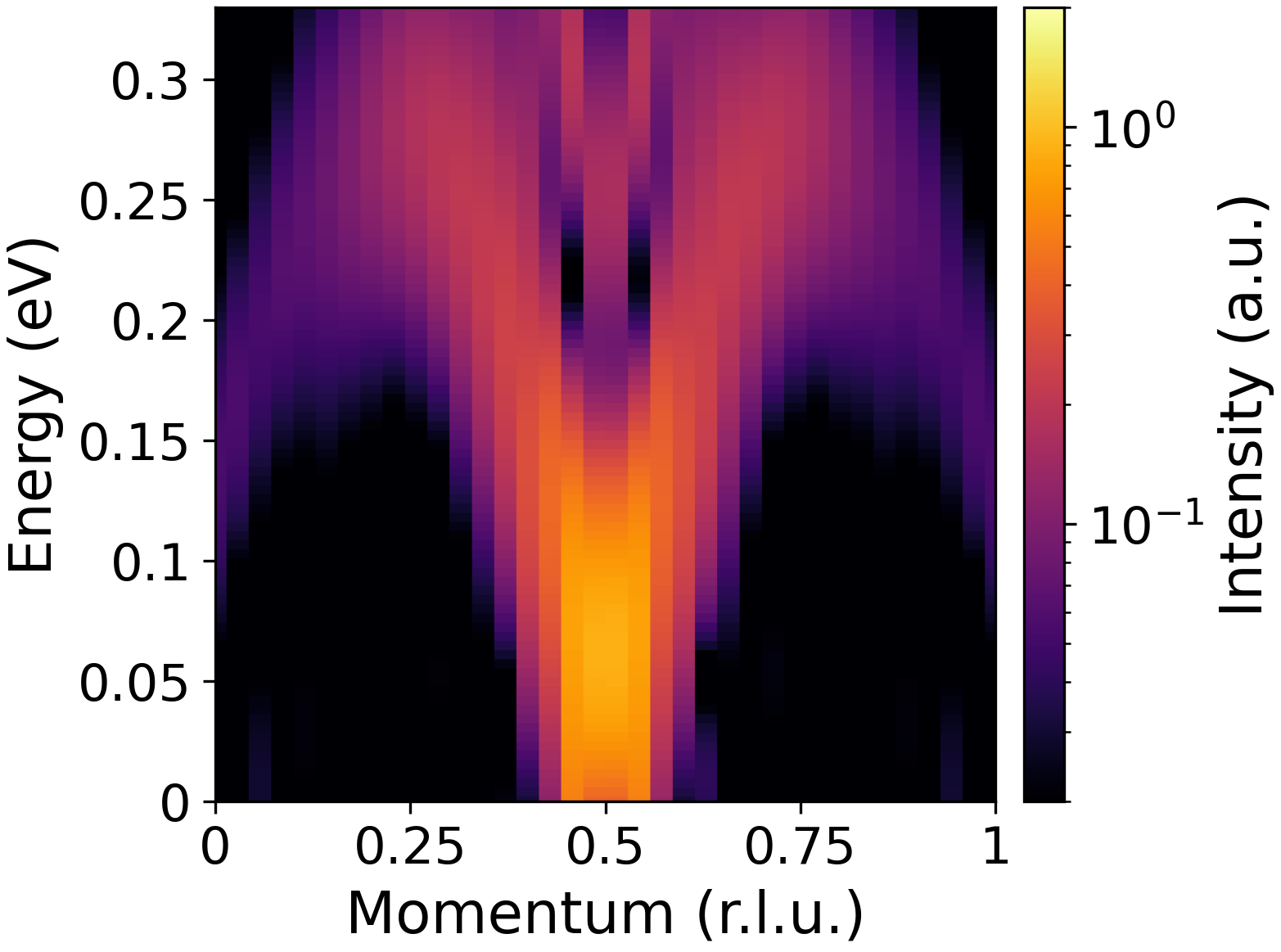}\end{minipage}
    \caption{Dynamical spin structure factor in the one-triplon sector $q_\perp = \pi$ computed at the parameters inferred from the RIXS data (Table~\ref{tab:exp_inference}) for \textbf{a)}~the extended Fermi--Hubbard model, \textbf{b)}~the $t$--$J$--$V$ model, and \textbf{c)}~the plain $t$--$J$ refit without $V$ (third row of Table~\ref{tab:exp_inference}). Intensities are shown on a logarithmic color scale and energies are converted to eV using $t = 0.38$\,eV~\cite{Padma2025}, matching the presentation of the INS data of \cite{scheie2025}. This sector did not enter the inference pipeline at any point. The spectra can be compared qualitatively with the INS measurement on Sr$_{2.5}$Ca$_{11.5}$Cu$_{24}$O$_{41}$ reported in Ref.~\cite{scheie2025}.}
    \label{fig:q1_spectra}
\end{figure*}

To test whether the discrepancy is indeed RIXS-specific rather than a failure of the inferred Hamiltonian, we compare our simulations with inelastic neutron scattering (INS) data, which provide a more direct probe of the dynamical spin structure factor without the additional complications of the RIXS cross-section.
Ref.~\cite{scheie2025} reports such a measurement on the ladder compound Sr$_{2.5}$Ca$_{11.5}$Cu$_{24}$O$_{41}$ in the one-triplon sector $q_\perp = \pi$, accompanied by DMRG calculations to interpret the observed magnetic excitations. Since these measurements were performed on a Ca-substituted compound, whereas our parameters were inferred from RIXS measurements on Sr$_{14}$Cu$_{24}$O$_{41}$, differences in ladder doping and microscopic couplings may affect the comparison. We therefore focus on qualitative spectral features.
Fig.~\ref{fig:q1_spectra} shows the dynamical spin structure factor in the same sector computed at the parameters inferred from the RIXS data for the extended Fermi--Hubbard and $t$--$J$--$V$ models and for the plain $t$--$J$ refit of Sec.~\ref{sec:results_tJV}. The inferred parameters were at no point conditioned on neutron data, and the $q_\perp = \pi$ sector entered the inference nowhere, since the RIXS spectra of Ref.~\cite{Padma2025} were recorded in the two-triplon sector $q_\perp = 0$.

The simulated spectra qualitatively reproduce several characteristic features of the measured spectrum. The low-energy weight is concentrated at $q_\parallel = \pi$, a gapped branch disperses upwards and outwards from it, and the weight approaches $\sim\!300$~meV towards the zone center, in agreement with the INS spectrum of Ref.~\cite{scheie2025}. The plain $t$--$J$ refit gives a spectrum that is qualitatively the same as that of the $t$--$J$--$V$ fit. The comparison is qualitative, as the numerical INS data are not available to us. What the figure supports is accordingly a qualitative statement. Where the probe measures $S(q,\omega)$ itself, the spectra computed at the inferred parameters show no structured disagreement with experiment of the kind exhibited by the RIXS comparison of Figs.~\ref{fig:FH_comparison} and~\ref{fig:tJ_comparison}. This is the behavior expected if the residual belongs to the probe rather than to the model. A quantitative confrontation with the neutron data themselves, or a polarization-resolved RIXS measurement separating the NSC and SC channels, would turn this into a direct test.

\section{Conclusion}
\label{sec:conclusion}
We have presented a machine-learning-augmented framework for inferring microscopic Hamiltonian parameters from experimentally measured dynamical spin structure factors and applied it to resonant inelastic x-ray scattering data on the cuprate ladder compound Sr$_{14}$Cu$_{24}$O$_{41}$. The pipeline combines Gaussian process regression with feature representations extracted from a U-Net convolutional neural network, trained on datasets generated via DMRG and TDVP simulations sampled using orthogonal Latin hypercube designs.

On synthetic benchmarks, the U-Net feature augmentation of the cost function provides the dominant improvement over the bare Gaussian process, sharpening the recovery of all four Hamiltonian parameters for both the extended Fermi--Hubbard and $t$--$J$--$V$ forward models.

The SIREN differentiable surrogate, applied on top of the GP\,$+$\,U-Net stage, provides consistent additional improvement for both forward models, with the most pronounced gains on the parameters least constrained by the Pearson cost alone ($t^\prime/t$ and $U/t$ in the Fermi--Hubbard model; $U/t$ in the $t$--$J$--$V$ model).  However, the standalone SIREN, initialized from random parameter vectors rather than the GP optimum, performs comparably to or substantially worse than the GP, confirming that the gradient-based refinement derives its effectiveness from the quality of the starting point provided by the preceding stages rather than from independent resolving power.

The nearest-neighbor interaction $V$ is the coupling that the pipeline determines least reliably. In the $t$--$J$--$V$ model it is the hardest of the four parameters to recover on the synthetic benchmarks (MAE\,$=12.6\%$, Acc\,$=56\%$, Table~\ref{tab:tJV_results}), and the value inferred from the measured spectrum, $V/t = -2.00 \pm 0.67$, lies at the boundary of the sampled range. This is consistent with the weak influence of $V$ on the $t$--$J$ spectrum found in Sec.~\ref{sec:pearson_comparison}, where the doped holes are already bound into rung pairs without the attraction. In the extended Fermi--Hubbard model $V$ is better constrained, as it controls the suppression of the quasiparticle spin-flip branch, but the uncertainty of its inferred value, $V/t = -1.23 \pm 0.58$, remains large.

Applied to experimental data, the pipeline yields parameter estimates that agree between the two forward models on the sign and approximate magnitude of all four parameters. For the extended Fermi--Hubbard model the estimates are compatible with previously reported values, with the nearest-neighbor attraction reproduced closely. The diagonal hopping is compatible with zero ($t'/t = 0.03 \pm 0.16$, Table~\ref{tab:exp_inference}), its uncertainty exceeding the inferred value itself, which reflects the weak sensitivity of the doped spectrum to this coupling rather than a contradiction of the reported value. These uncertainties, calibrated against the benchmark error distributions, quantify the intrinsic resolving power of the pipeline but do not capture the systematic correction arising from the difference between the RIXS cross-section and the dynamical spin structure factor, which we have identified as the dominant source of model uncertainty.

\textit{Acknowledgments.--} 
We thank Hari Padma, and Matteo Mitrano for providing the experimental RIXS data. Also we thank Laurence Gong for insightful discussion regarding the Latin Hypercube Designs. This research was supported by the Deutsche
Forschungsgemeinschaft (DFG, German Research Foundation)
under Germany's Excellence Strategy EXC-2111 Grant
No. 390814868 and the European Research Council (ERC) under the European Union’s Horizon 2020 research and innovation program ERC Starting Grant QuaQuaMA (Grant No. 101217531). This work was also funded by the Deutsche Forschungsgemeinschaft (DFG, German Research Foundation) through QNNECT -- Grant No. 572787055. Numerical simulations were performed on the Arnold Sommerfeld Cluster and on the high-performance computer Noctua 2 at the NHR Center Paderborn Center for Parallel Computing (PC2)~\cite{noctua2}. DMRG calculations have been done using the \textsc{SyTen} toolkit, developed and maintained by C. Hubig, F. Lachenmaier, N.-O. Linden, T. Reinhard, L. Stenzel, A. Swoboda, M. Grunder, S. Mardazad, F. Pauw and S. Paeckel. Information is available at \href{https://syten.eu/}{www.syten.eu}.

\bibliography{references.bib}

\newpage
\pagebreak
\appendix
\widetext
\newpage
\begin{center}
\textbf{\large Supplementary Materials}
\end{center}

\setcounter{equation}{0}
\setcounter{figure}{0}
\setcounter{table}{0}
\setcounter{page}{1}
\makeatletter
\renewcommand{\theequation}{S\arabic{equation}}
\renewcommand{\thefigure}{S\arabic{figure}}
\renewcommand{\thetable}{S\arabic{table}}

\FloatBarrier

\section{DMRG and TDVP calculations}
\label{app:numerics}

All simulations are performed with the \textsc{SyTen} toolkit~\cite{syten1, syten2} on $L \times 2$ ladders with open boundary conditions, $L \in \{26, \ldots, 35\}$, at a hole doping of $\delta \approx 6.25\%$. The ladder length is varied across the database with the intention that the U-Net of Sec.~\ref{sec:unet}, trained on spectra of different $L$, learns to identify finite-size features and to remove them together with the noise. The ground state is obtained with DMRG~\cite{White1992, Schollwoeck2011} in four stages of increasing maximum bond dimension $\chi$, the first three with single-site DMRG with subspace expansion~\cite{Hubig2015} and the last with two-site DMRG, each stage initialized from the converged state of the previous one and terminated once the energy change between sweeps falls below $\Delta E_{\mathrm{min}}$. The Schmidt spectrum is truncated at every bond by the most restrictive of the discarded-weight tolerance $\epsilon_{\mathrm{max}}$, the absolute singular-value cutoff $s_{\mathrm{min}}$, and the cap $\chi$. The real-time correlator of Eq.~\eqref{eq:Crt} is then evaluated with two-site TDVP~\cite{PhysRevB.91.155115, PhysRevLett.107.070601}, with the spin operator applied near the center of the ladder and the bond dimension capped at $\chi_{\mathrm{max}}$, and the signal is extended by linear prediction~\cite{Barthel2009} and damped with an exponential envelope before the Fourier transform,
\begin{equation}\label{eq:DSF}
  S(\vec{q},\omega)
  = \sum_{t}\sum_{\vec{r}}\,
    C(\vec{r},t)\;
    e^{i(\vec{q}\cdot\vec{r}\,-\,\omega t)}\;
    e^{-\sigma t} \,,
\end{equation}
with $\sigma = 0.1t$, which smoothly attenuates the correlation function before the temporal cutoff is reached. Here $\vec{q} = (q, q_\perp)$ collects the momenta along the legs and across the rungs. Throughout the paper, $S(q,\omega)$ denotes this quantity as a function of the leg momentum $q$ in a fixed $q_\perp$ sector. Summing the contributions of the two legs projects onto the $q_\perp = 0$ channel, which carries the two-triplon continuum compared with the RIXS data, while the $q_\perp = \pi$ sector enters only in the comparison with neutron data in Sec.~\ref{sec:discussion}. The DMRG and TDVP settings are collected in Tables~\ref{tab:dmrg} and~\ref{tab:tdvp}, respectively.

\begin{table}[!htbp]
\centering
\caption{Settings of the DMRG ground-state search, per stage. $\chi$ is the maximum bond dimension, $N_{\mathrm{sw}}$ the maximum number of sweeps, $\epsilon_{\mathrm{max}}$ the discarded-weight tolerance, $s_{\mathrm{min}}$ the absolute singular-value cutoff, and $\Delta E_{\mathrm{min}}$ the energy-convergence threshold between consecutive sweeps, in units of the leg hopping $t$. DMRG3S denotes single-site DMRG with subspace expansion and 2DMRG two-site DMRG.}
\label{tab:dmrg}
\normalsize
\renewcommand{\arraystretch}{1.25}
\begin{tabular*}{0.62\textwidth}{@{\extracolsep{\fill}} c l c c c c c @{}}
\hline
Stage & Algorithm & $\chi$ & $N_{\mathrm{sw}}$ & $\epsilon_{\mathrm{max}}$ & $s_{\mathrm{min}}$ & $\Delta E_{\mathrm{min}}$ \\
\hline
1 & DMRG3S & 128  & 50 & $10^{-14}$ & $10^{-12}$ & $10^{-12}$ \\
2 & DMRG3S & 256  & 50 & $10^{-14}$ & $10^{-12}$ & $10^{-12}$ \\
3 & DMRG3S & 512  & 50 & $10^{-14}$ & $10^{-12}$ & $10^{-9}$  \\
4 & 2DMRG  & 1024 & 50 & $10^{-12}$ & $10^{-12}$ & $10^{-9}$  \\
\hline
\end{tabular*}
\end{table}

\begin{table}[!htbp]
\centering
\caption{Settings of the two-site TDVP evolution. $\delta t$ is the time step, $T_{\mathrm{max}}$ the total evolution time, and $\chi_{\mathrm{max}}$ the bond-dimension cap, with times in units of $t^{-1}$.}
\label{tab:tdvp}
\normalsize
\renewcommand{\arraystretch}{1.25}
\begin{tabular*}{0.4\textwidth}{@{\extracolsep{\fill}} c c c @{}}
\hline
$\delta t$ & $T_{\mathrm{max}}$ & $\chi_{\mathrm{max}}$ \\
\hline
$0.05\,t^{-1}$ & $10\,t^{-1}$ & $1224$ \\
\hline
\end{tabular*}
\end{table}

\FloatBarrier

\section{Gaussian process regression details}
\label{app:gp}

We employ the Mat\'ern-5/2 kernel \cite{Stein1999},
\begin{equation}
    k_{\nu=5/2}(d) = \sigma_f^2 \left(1 + \sqrt{5} d + \frac{5\,d^2}{3}\right) \exp\!\left(-\sqrt{5}\,d\right),
\end{equation}
where $d = \sqrt{\sum_{i=1}^k \frac{(\theta_i - \theta_i^\prime)^2}{\ell_i^2}}$ is an anisotropic distance between two parameter vectors, $\sigma_f^2$ is the signal variance, and each $\ell_i$ is a per-dimension length scale that allows the GP to adapt to the different rates at which the cost landscape varies along each parameter direction. The length scales, together with the signal variance $\sigma_f^2$, are determined by maximizing the log marginal likelihood of the observed cost values under the GP prior,
\begin{equation}
\begin{split}
    \log p(\mathbf{y} \mid \{\ell_i\}, \sigma_f^2) ={}&
    -\frac{1}{2}\mathbf{y}^T \mathbf{K}^{-1} \mathbf{y} \\
    &-\frac{1}{2}\log \left( \det (\mathbf{K}) \right)
    -\frac{N}{2}\log(2\pi),
\end{split}
\end{equation}
where $\mathbf{K}$ is the $N \times N$ covariance matrix with entries $K_{ij} = k(\boldsymbol{\theta}_i, \boldsymbol{\theta}_j)$.

Conditioning the GP on the $N'$ evaluated cost values yields a posterior distribution with analytically computable mean and variance at any test point $\boldsymbol{\theta}_*$,
\begin{align}
    \bar{\mathcal{L}}(\boldsymbol{\theta}_*) &= \mathbf{k}_*^T \mathbf{K}^{-1} \mathbf{y}, \\
    \mathrm{Var}[\mathcal{L}(\boldsymbol{\theta}_*)] &= k(\boldsymbol{\theta}_*, \boldsymbol{\theta}_*) - \mathbf{k}_*^T \mathbf{K}^{-1} \mathbf{k}_*,
\end{align}
where $\mathbf{k}_*$ is the vector of covariances between the test point and the training points, and $\mathbf{y}$ is the vector of observed cost values.

\section{Extended benchmark results}
\label{app:benchmark_ext}

This appendix collects the detailed per-parameter ablation of the synthetic benchmarks summarized in Sec.~\ref{sec:benchmark}, together with the error-distribution histograms complementing the inferred-versus-true scatter plots of Figs.~\ref{fig:benchmark_FH} and~\ref{fig:benchmark_tJV} in the main text.

For the extended Fermi--Hubbard model (Table~\ref{tab:FH_results}), the GP alone recovers $t_\perp/t$ accurately (MAE\,$=5.5\%$, Acc\,$=84\%$) but is least reliable on $U/t$ (MAE\,$=17.8\%$, Acc\,$=39\%$). Replacing the raw cost [Eq.~(\ref{eq:pearson_loss})] with the multi-scale U-Net features [Eq.~(\ref{eq:augmented_cost})] improves $t^\prime/t$ (MAE\,$11.0\% \to 10.0\%$, Acc\,$69\% \to 71\%$) and yields the highest $t_\perp/t$ accuracy of any configuration ($86\%$), confirming that the encoder feature maps carry information about the shape of the spectral-weight distribution to which the single scalar correlation is blind. The SIREN refinement, applied on top of the GP\,$+$\,U-Net stage, sharpens the estimates further, with the most pronounced gains on $t^\prime/t$ (MAE\,$10.0\% \to 8.8\%$, Acc\,$71\% \to 80\%$) and $U/t$ (MAE\,$16.7\% \to 14.0\%$, Acc\,$44\% \to 55\%$), while $V/t$ also improves (MAE\,$12.5\% \to 11.2\%$, Acc\,$58\% \to 60\%$).

For the $t$--$J$--$V$ model (Table~\ref{tab:tJV_results}), the parameters follow the same pattern: the U-Net feature augmentation improves $t_\perp/t$ and $t^\prime/t$ relative to the GP, and the SIREN refinement tightens the estimates on all four parameters. The standalone SIREN performs slightly worse here than in the Fermi--Hubbard case (e.g.\ $V/t$: MAE\,$=22.3\%$, Acc\,$=26\%$); again the gradient-based refinement is effective only when seeded from a good initial estimate.

\begin{figure*}[!htbp]
    \centering
    \includegraphics[width=0.24\textwidth]{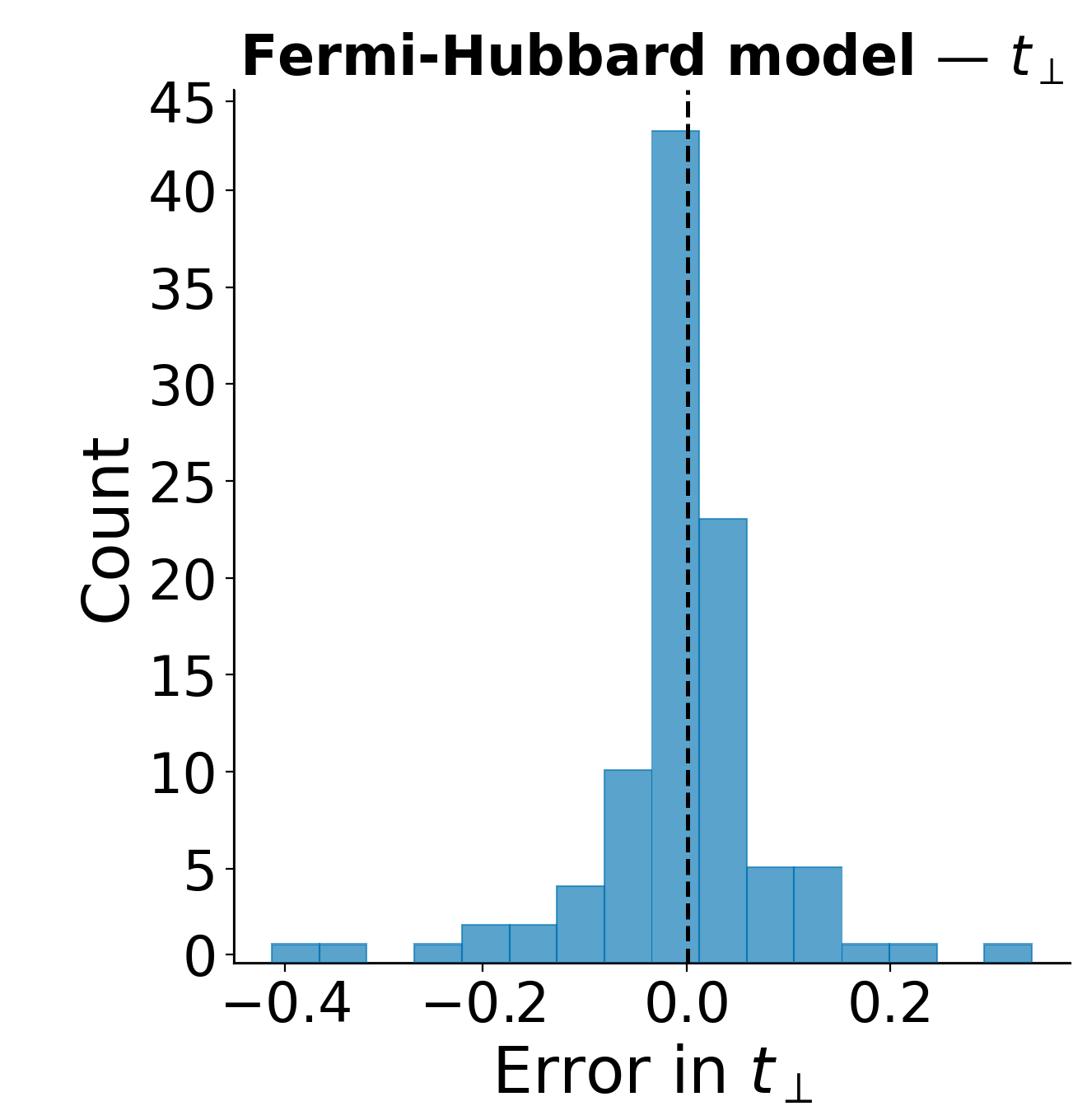}%
    \includegraphics[width=0.24\textwidth]{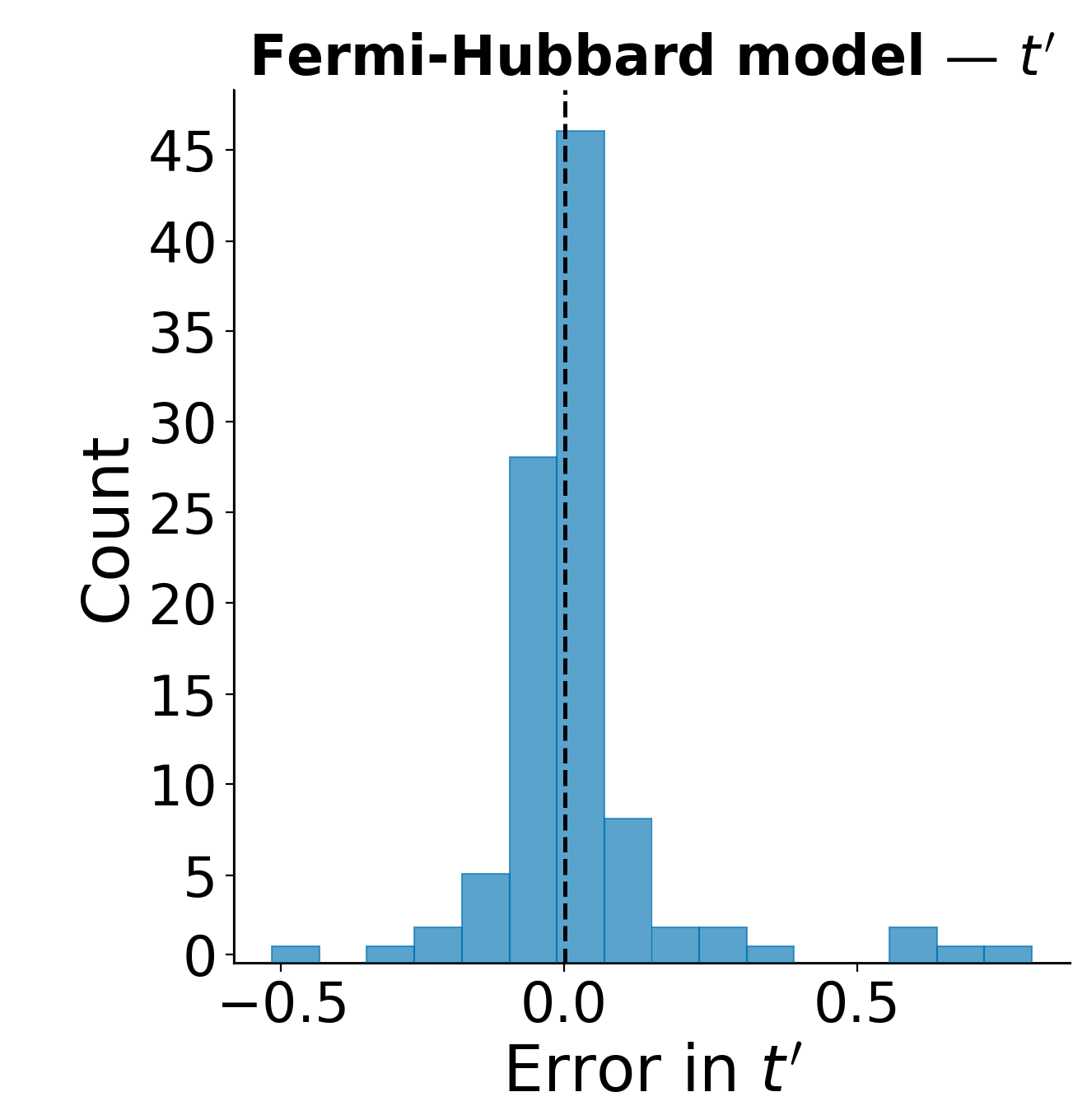}%
    \includegraphics[width=0.24\textwidth]{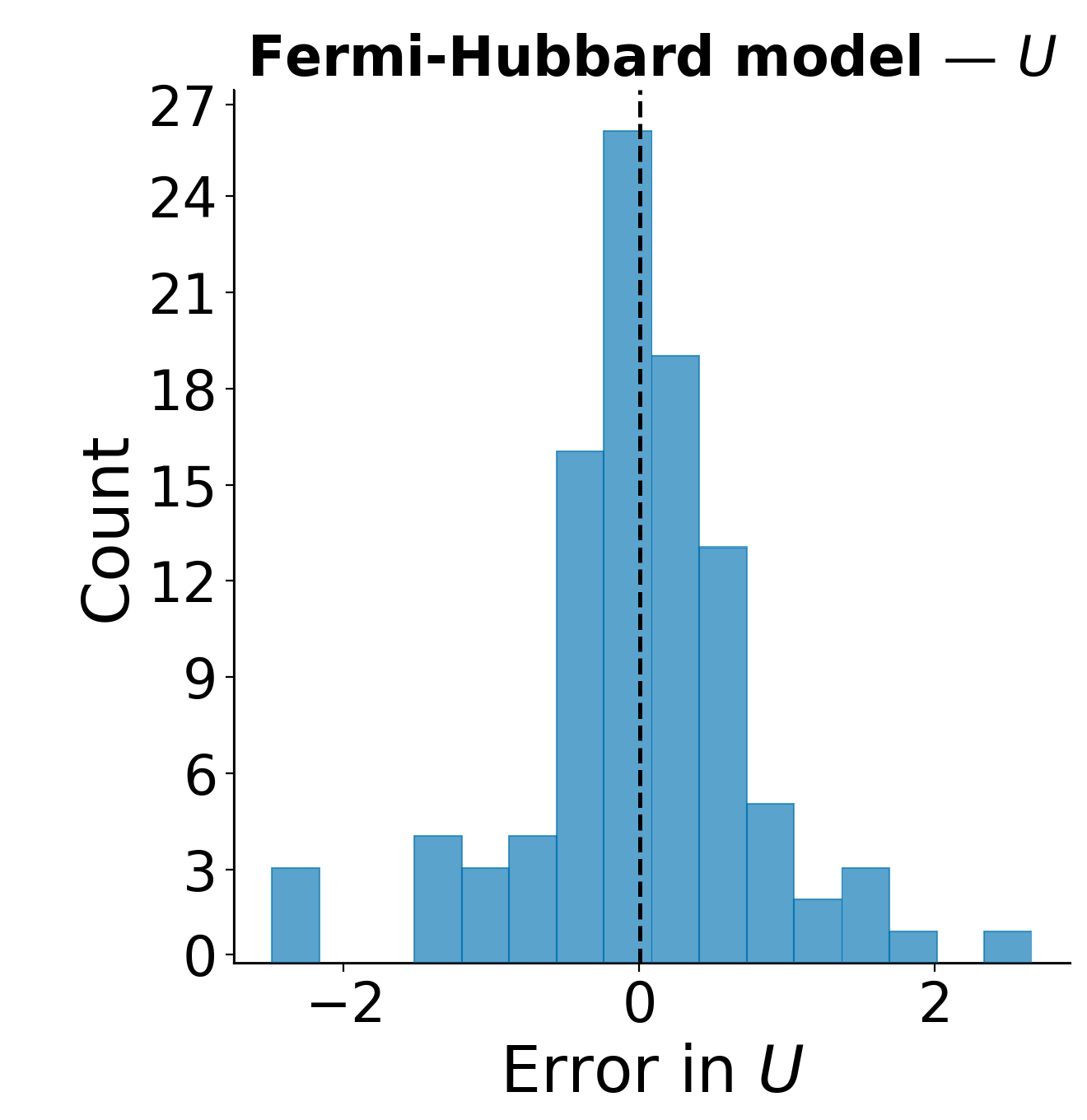}%
    \includegraphics[width=0.24\textwidth]{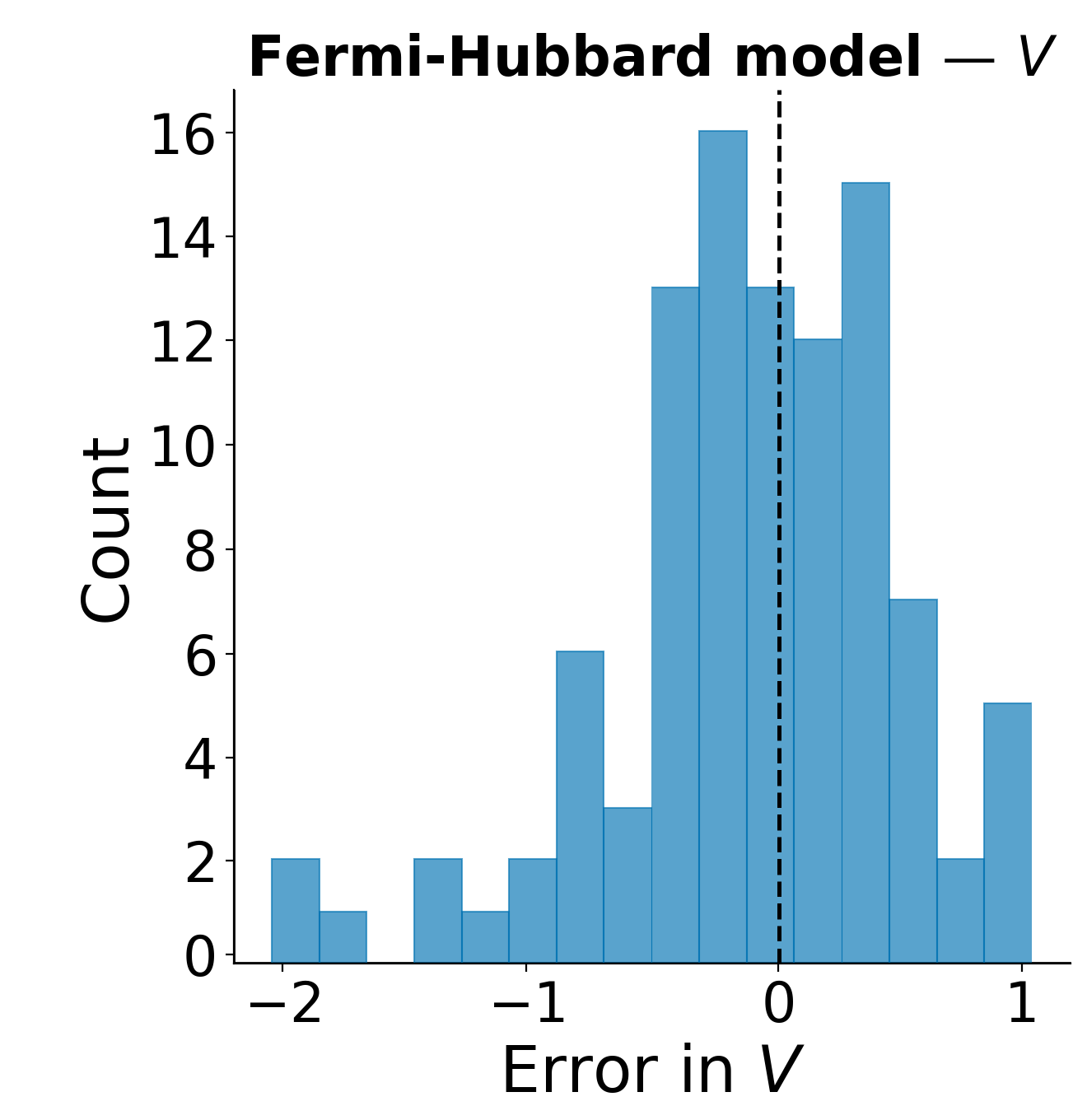}
    \caption{Error-distribution histograms $\theta_{\mathrm{pred}} - \theta_{\mathrm{true}}$ for the extended Fermi--Hubbard benchmark (full GP\,$+$\,U-Net\,$+$\,SIREN pipeline of Fig.~\ref{fig:pipeline}, 100 test spectra), complementing the scatter plots of Fig.~\ref{fig:benchmark_FH}.}
    \label{fig:benchmark_FH_hist}
\end{figure*}

\begin{figure*}[!htbp]
    \centering
    \includegraphics[width=0.24\textwidth]{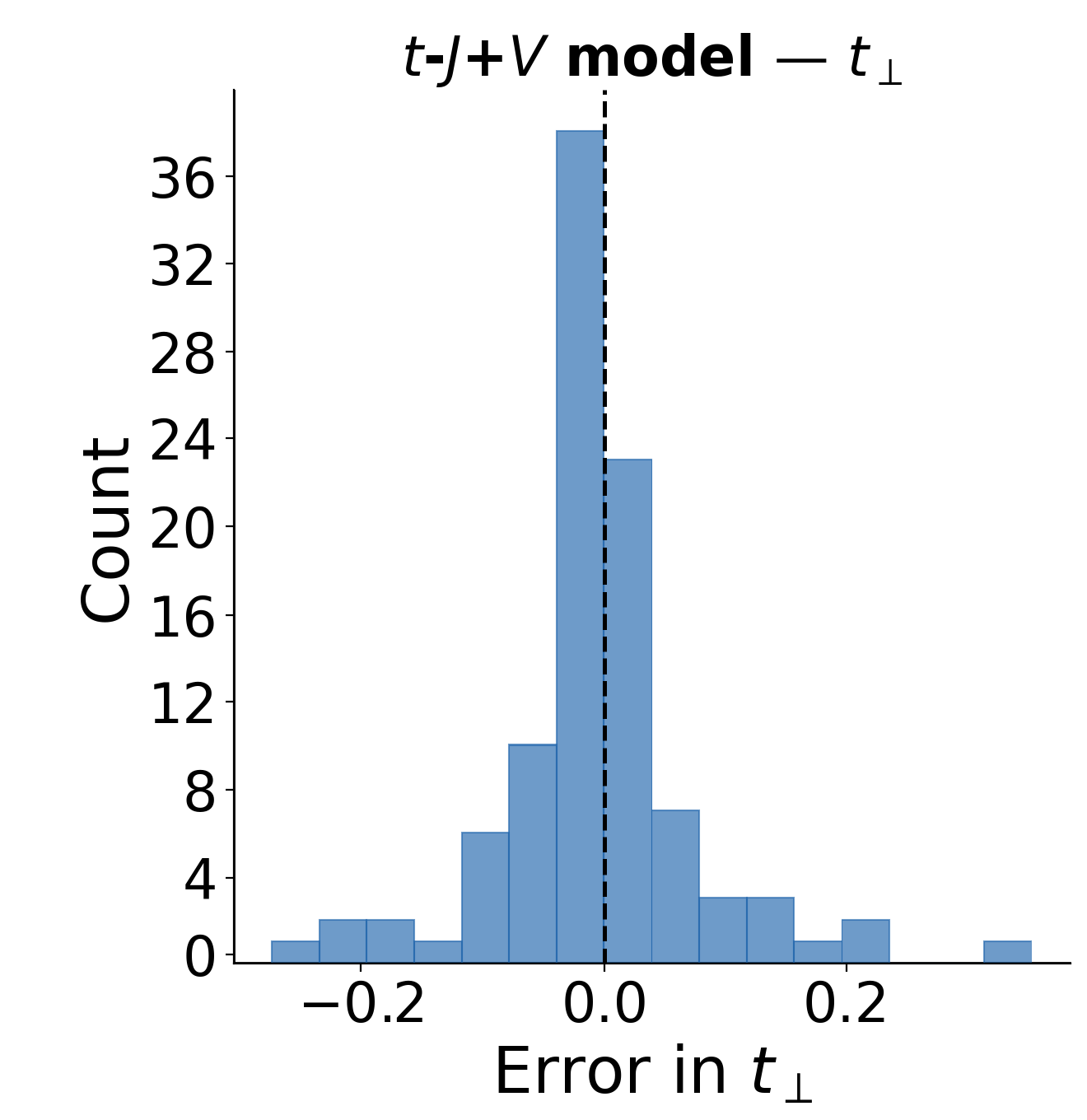}%
    \includegraphics[width=0.24\textwidth]{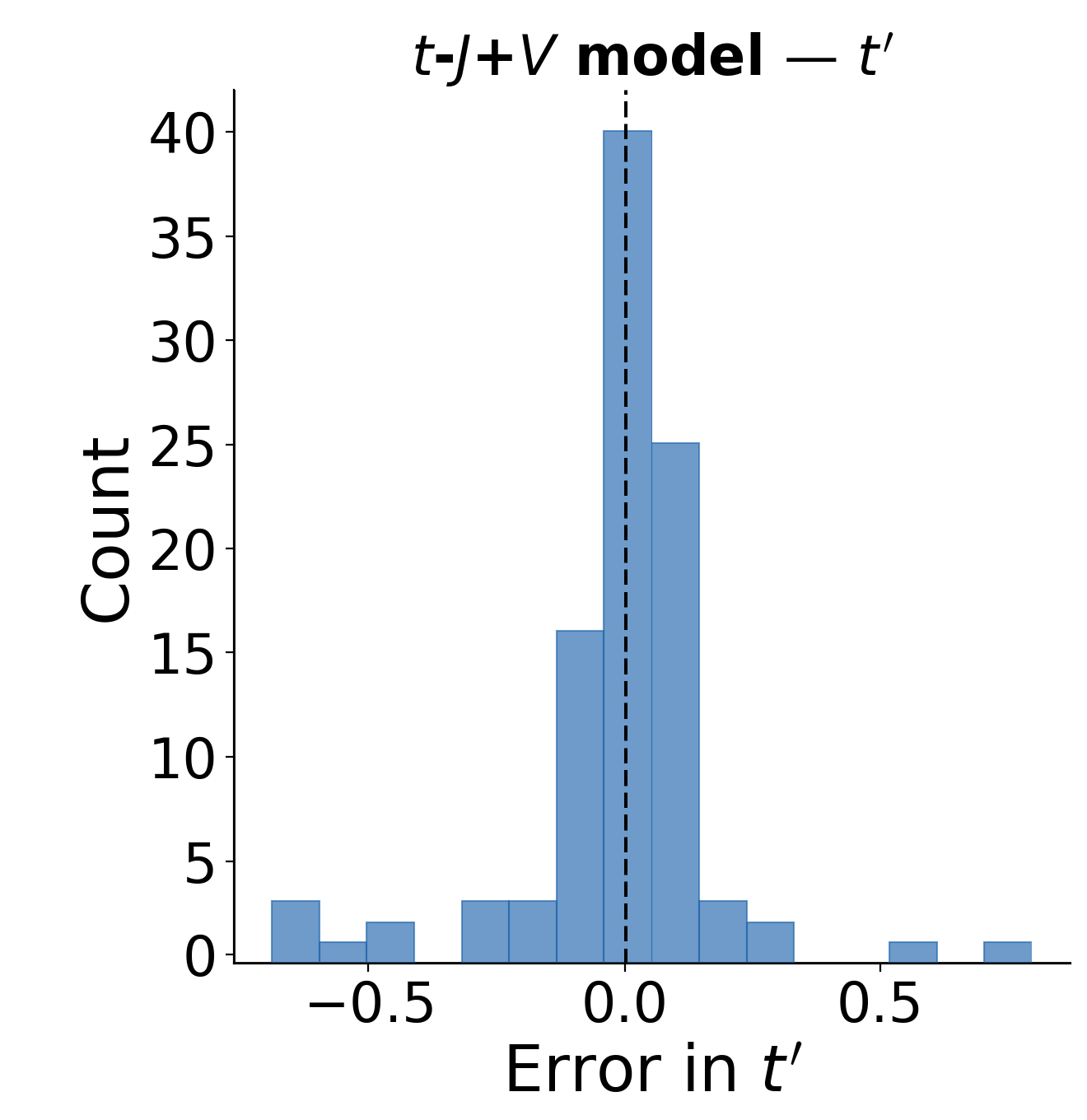}%
    \includegraphics[width=0.24\textwidth]{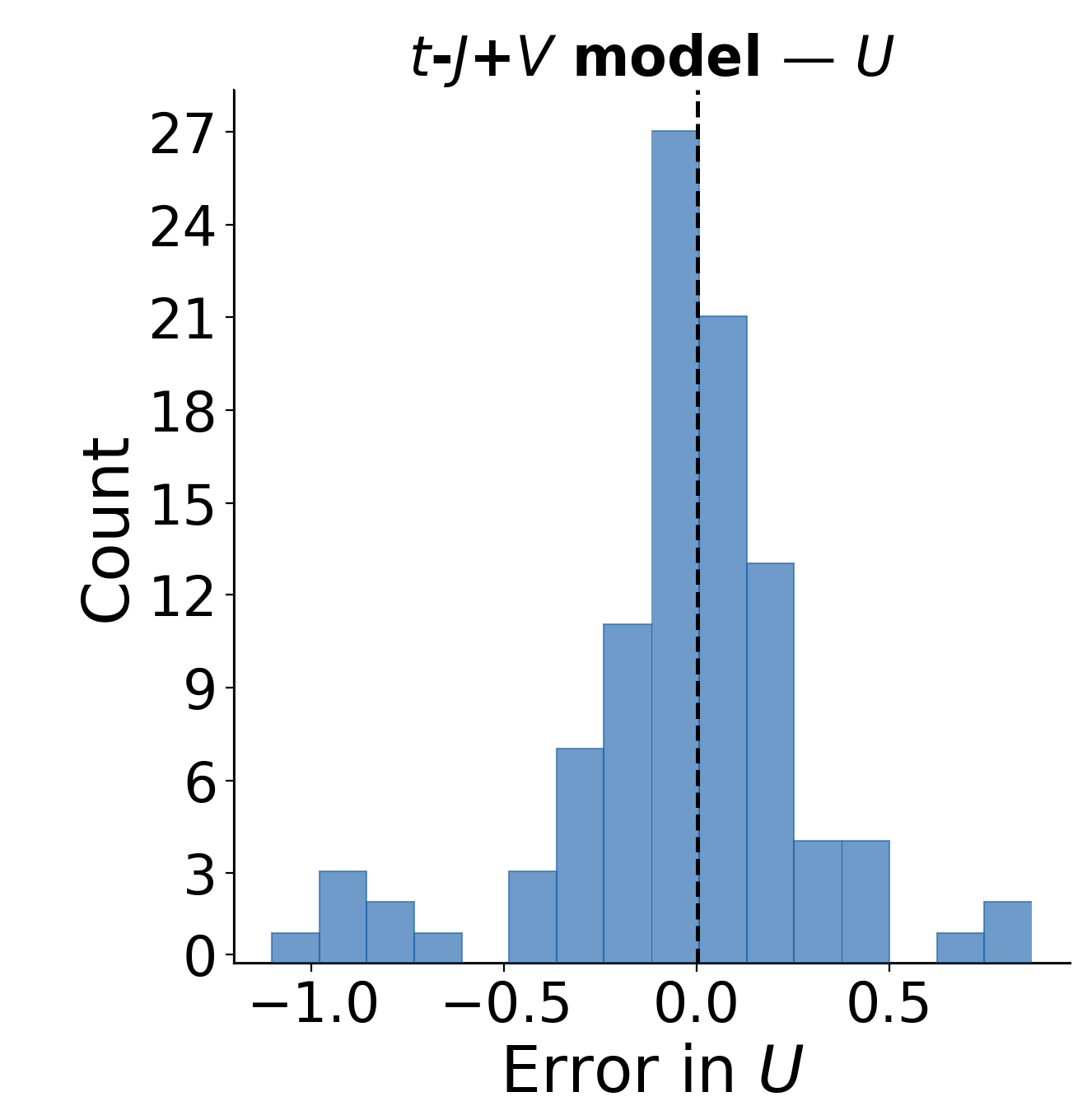}%
    \includegraphics[width=0.24\textwidth]{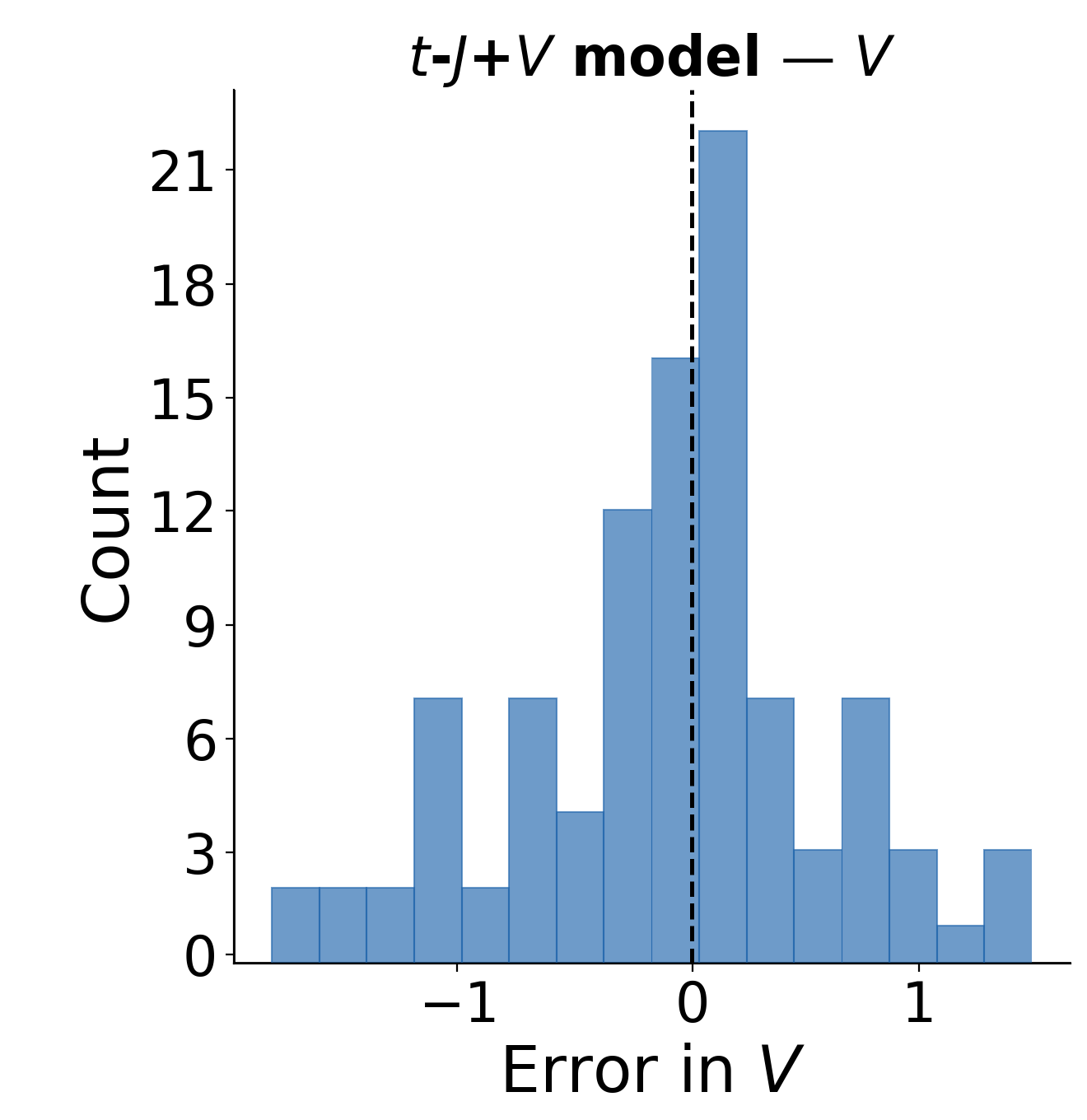}
    \caption{Error-distribution histograms $\theta_{\mathrm{pred}} - \theta_{\mathrm{true}}$ for the $t$--$J$--$V$ benchmark (full GP\,$+$\,U-Net\,$+$\,SIREN pipeline of Fig.~\ref{fig:pipeline}, 100 test spectra), complementing the scatter plots of Fig.~\ref{fig:benchmark_tJV}.}
    \label{fig:benchmark_tJV_hist}
\end{figure*}

\section{Orthogonal Latin hypercube construction details}
\label{app:olhd}

This appendix details the construction of the OLHDs used in Sec.~\ref{sec:olhd}, following Refs.~\cite{hedayat1999orthogonal, lin2022latinhypercubesspacefillingdesigns}. The construction proceeds in two stages. An orthogonal array is first built algebraically, and a replacement procedure then transforms it into an OLHD.

For an $\mathrm{OLHD}(N,k,s,f)$ to exist, three conditions must be satisfied. $s$ must be a prime number (or more generally a prime power), the total number of samples must equal $N=s^f$, and the number of factors must satisfy $k\leq s+1$. When these conditions are met, the design can always be constructed algorithmically~\cite{hedayat1999orthogonal}, as described below.

\subsection{Designs used in this work}

The two requirements of Sec.~\ref{sec:olhd}, a large training set for the neural networks and uniform coverage for the regression of the cost landscape, are met within the available computational budget by generating two designs rather than one. A first design, $\mathrm{OLHD}(N{=}6859,\, k{=}4,\, s{=}19,\, f{=}3)$, is large but guarantees uniformity only in every three-dimensional projection of the parameter space. A second design, $\mathrm{OLHD}(N{=}2401,\, k{=}4,\, s{=}7,\, f{=}4)$, has strength matching the full dimensionality and therefore covers all four-dimensional projections uniformly, at the price of fewer samples. For the $t$--$J$ family the two designs differ additionally in their parameter content. The strength-3 design was generated for the plain $t$--$J$ model before the attraction was introduced and therefore samples only the three parameters $(t_\perp/t,\, t'/t,\, U/t)$ at $V=0$, so that $k=3$ for this design, whereas the strength-4 design includes $V$ and is the one on which the $t$--$J$--$V$ regression is performed.

\subsection{Orthogonal arrays}

An $N \times k$ array $A$ with entries from a set of $s$ symbols is an orthogonal array of strength $f$ and index $\lambda$, denoted $\mathrm{OA}(N,k,s,f)$, if every $N \times f$ subarray contains each of the $s^f$ possible $f$-dimensional tuples of symbols exactly $\lambda$ times as a row~\cite{hedayat1999orthogonal}. In our setting each row is one sampled parameter set, each of the $k$ columns is one Hamiltonian parameter, and the $s$ symbols are the strata into which that parameter's range is divided. The strength $f$ guarantees that any projection of the design onto $f$ of the $k$ parameters contains every combination of strata equally often, eliminating clustering in all $f$-dimensional projections simultaneously. Counting rows fixes the size of the array. With $s^f$ distinct $f$-tuples each appearing $\lambda$ times,
\begin{equation}
    N = \lambda\, s^f.
    \label{eq:oa_size}
\end{equation}
We take $\lambda = 1$ throughout, so that each allowed combination of strata appears exactly once and no redundant parameter combinations are generated.

Two structural facts make such arrays usable in practice. First, the Bush construction described below produces an $\mathrm{OA}(s^f, s+1, s, f)$ whenever $s$ is a prime power, $s = p^m$ with $p$ prime and $m \geq 1$. Second, deleting columns preserves the orthogonal-array structure, as retaining any $k' \geq f$ columns of an $\mathrm{OA}(s^f, s+1, s, f)$ yields an $\mathrm{OA}(s^f, k', s, f)$. Together these let us construct one large array and then trim it to exactly the $k$ parameters of the model at hand.

The prime-power condition is not incidental. The Bush construction operates on a Galois field $\mathrm{GF}(s)$, a field with finitely many elements, and such a field exists if and only if its order $s$ is a prime power. For $s = p$ prime, $\mathrm{GF}(p)$ is simply the set $\{0, 1, \ldots, p-1\}$ with addition and multiplication modulo $p$. Both of our designs use prime numbers of levels, $s = 19$ and $s = 7$, so this realization suffices and the polynomial construction of $\mathrm{GF}(p^m)$ for $m > 1$ is never needed.

\subsection{Bush construction}

With $\mathrm{GF}(s)$ in hand the array is assembled as follows. Form an $s^f \times s$ table whose $s$ columns are labeled by the elements $a_1, \ldots, a_s$ of $\mathrm{GF}(s)$ and whose $s^f$ rows are labeled by the polynomials $\phi_1, \ldots, \phi_{s^f}$ over $\mathrm{GF}(s)$ of degree at most $f-1$. The entry in row $\phi_j$ and column $a_i$ is the field value $\phi_j(a_i)$. A final $(s+1)$-th column is appended whose entry in row $\phi_j$ is the coefficient of $x^{f-1}$ in $\phi_j$. The field arithmetic guarantees that the resulting $\mathrm{OA}(s^f, s+1, s, f)$ has every $f$-tuple of symbols appearing exactly once in every $f$-column projection~\cite{hedayat1999orthogonal}. Discarding columns down to the required $k$ then yields the orthogonal array on which the design is built.

To make the construction concrete we build a small array in full. Taking $s = 3$ and $f = 2$, the prescription above predicts $N = s^f = 9$ rows, $s + 1 = 4$ columns, and $s = 3$ symbols per column. Since $s = 3$ is prime, the field involved is $\mathrm{GF}(3) = \{0, 1, 2\}$ with arithmetic modulo 3. Every polynomial over $\mathrm{GF}(3)$ of degree at most $f - 1 = 1$ has the form
\begin{equation}
    \phi_j(x) = a_0 + a_1 x, \qquad a_0, a_1 \in \mathrm{GF}(3),
    \label{eq:bush_polys}
\end{equation}
and enumerating the ordered pairs $(a_0, a_1)$ yields the $3^2 = 9$ polynomials $\phi_1, \ldots, \phi_9$. The entries of the array are $a_{ij} = \phi_i(z_j)$ with $z_j \in \mathrm{GF}(3)$, and the appended fourth column holds the coefficient $a_1$ of each polynomial. The result is
\begin{equation}
\mathrm{OA}(9,4,3,2) =
\begin{pmatrix}
0 & 0 & 0 & 0 \\
1 & 1 & 1 & 0 \\
2 & 2 & 2 & 0 \\
0 & 1 & 2 & 1 \\
1 & 2 & 0 & 1 \\
2 & 0 & 1 & 1 \\
0 & 2 & 1 & 2 \\
1 & 0 & 2 & 2 \\
2 & 1 & 0 & 2
\end{pmatrix},
\label{eq:oa_example}
\end{equation}
where row $i$ corresponds to the polynomial $\phi_i$ and the first three columns to the field elements $z_j = 0, 1, 2$.

\subsection{From orthogonal array to OLHD}

An orthogonal array does not by itself satisfy the one-dimensional stratification property of Latin hypercube sampling, since each column uses only $s$ distinct levels rather than $N$ distinct bins. To incorporate this property the replacement procedure of Ref.~\cite{lin2022latinhypercubesspacefillingdesigns} is followed. In each column of an $\mathrm{OA}(N,k,s,f)$ every level $m \in \{0, 1, \ldots, s-1\}$ occurs exactly $N/s$ times, and the procedure refines these $s$ levels into $N$ unique bins. First, the set $\{1, 2, \ldots, N\}$ is partitioned into $s$ consecutive blocks of length $N/s$, with level $m$ associated with the block $\{m \tfrac{N}{s} + 1, \ldots, (m+1) \tfrac{N}{s}\}$. Second, for each column $j$ and level $m$, the rows containing level $m$ are randomly assigned distinct elements of the corresponding block, so that the $N$ entries in each column become a permutation of $\{1, 2, \ldots, N\}$. Finally, each integer $b \in \{1, 2, \ldots, N\}$ is scaled to the unit interval, either to the bin midpoint $(b - 0.5)/N$ or to a uniformly distributed point inside the bin,
\begin{equation}
    b \mapsto \frac{b - u}{N}, \qquad u \sim \mathcal{U}[0,1].
    \label{eq:jitter}
\end{equation}
We use the latter variant, which realizes the in-cell jitter discussed in Sec.~\ref{sec:olhd}.

Applied to the array of Eq.~\eqref{eq:oa_example}, each column contains exactly $s=3$ distinct levels, and these levels partition the row index set $\{1,\ldots,9\}$ into the three blocks of the first step above,
\begin{align}
    m=0 \to \{1,2,3\}, \nonumber \\
    m=1 \to \{4,5,6\}, \nonumber \\
    m=2 \to \{7,8,9\}. \nonumber
\end{align}
These lists then replace every occurrence of level $m$ in a given column of the orthogonal array by a unique integer drawn from the corresponding block. For instance, in the first column of Eq.~\eqref{eq:oa_example} there are three instances of level 0, and these are replaced by the integers $\{1,2,3\}$ of block 0, assigned randomly without repetition. Likewise, the three instances of level 1 are replaced by $\{4,5,6\}$, and the three instances of level 2 by $\{7,8,9\}$. The same substitution is applied independently to every column. One possible resulting integer array is
\begin{equation}
\begin{pmatrix}
1 & 1 & 1 & 1 \\
4 & 4 & 4 & 2 \\
7 & 7 & 7 & 3 \\
2 & 5 & 8 & 4 \\
5 & 8 & 2 & 5 \\
8 & 2 & 5 & 6 \\
3 & 9 & 6 & 7 \\
6 & 3 & 9 & 8 \\
9 & 6 & 3 & 9
\end{pmatrix}.
\label{eq:olhd_example}
\end{equation}
The design obtained after the scaling of Eq.~\eqref{eq:jitter} preserves the orthogonality of the original array while achieving the Latin hypercube property that each column uses every one of the $N$ bins exactly once. The unit interval of each column is finally rescaled to the physical parameter ranges of Eq.~\eqref{eq:param_ranges}.

After applying the jitter of Eq.~\eqref{eq:jitter} to row 4 of Eq.~\eqref{eq:olhd_example}, $(2,5,8,4)$, one possible outcome is the unit-interval point $(0.18,\,0.53,\,0.81,\,0.43)$. Identifying the four columns with $(t_\perp/t,\,t'/t,\,U/t,\,V/t)$ and rescaling to the ranges of Eq.~\eqref{eq:param_ranges} turns this row into one of the Hamiltonian parameter sets used in our simulations,
\begin{equation}
    (t_\perp/t,\,t'/t,\,U/t,\,V/t) = (0.38,\,-0.07,\,9.22,\,-0.27).
    \label{eq:olhd_physical_example}
\end{equation}

\section{Autoencoder comparison}
\label{app:autoencoder}

The multi-scale cost function of Sec.~\ref{sec:unet} is built from the feature maps of a convolutional U-Net. This was not the first architecture attempted for that role. An earlier version of the pipeline used a fully connected autoencoder as the intermediate representation through which spectra were compared, following the strategy of Samarakoon \emph{et al.}~\cite{Samarakoon2020}, who applied autoencoders to diffuse neutron-scattering data and found that the latent-space encoding both denoised the measurements and sharpened the determination of the model's coupling constants. The expectation was that comparing spectra through their latent vectors, rather than through raw pixels, would likewise sharpen the cost landscape here. Two shortcomings of the raw-spectrum comparison motivated this attempt. The inferred minima for $U/t$ and $V/t$ already fell in relatively flat, poorly localized regions of the cost landscape even without added noise, and a representation less sensitive to pixel-level noise seemed desirable for real, noisy experimental spectra. Instead, while the autoencoder denoised the spectra well, its latent representations proved unusable for parameter inference, because it mapped spectra of markedly different Hamiltonian parameters onto nearly the same point in latent space. This appendix records the architecture, the failure, and the diagnostic that identified its cause, both because it motivates the final U-Net design and because the collapse of a narrow bottleneck is a hazard for autoencoder-based representations more generally.

\subsection{Architecture and training}

The autoencoder used a fully connected architecture throughout. Each dynamical spin structure factor, computed at this earlier stage on a $35 \times 160$ grid in momentum and energy (before the grid was standardized to $40 \times 160$ for the convolutional pipeline of Sec.~\ref{sec:forward}), was flattened into a single input vector of $35 \times 160 = 5600$ components. The encoder compressed this vector through a sequence of fully connected layers with batch normalization and ReLU activations down to a latent space of dimension $12$, and the decoder mirrored this structure back up to the original $5600$-dimensional output through a final sigmoid activation, consistent with the non-negativity of $S(q,\omega)$. We also varied the latent dimension across $800$, $120$, $64$, and $12$, and observed the same collapse in every case, indicating that the bottleneck width itself was not the limiting factor. Training followed the same denoising scheme later adopted for the U-Net (Sec.~\ref{sec:unet})~\cite{Forte2024}, reconstruction of a clean spectrum from a copy corrupted by additive Gaussian noise with standard deviation equal to $10\%$ of the peak intensity, under an MSE loss and the Adam optimizer. Judged purely as a denoiser the autoencoder performed well, with small validation reconstruction error and visibly cleaner outputs than the noisy inputs. Its inadequacy lay entirely in the structure of the latent space, which became apparent only once that space was used for inference.

\begin{figure}[!htbp]
    \centering
    \scalebox{0.95}{\begin{tikzpicture}[
    scale=0.85, transform shape,
    node distance=1.8cm,
    io neuron/.style={circle, draw=orange!70, fill=orange!15, minimum size=0.4cm, inner sep=0pt},
    neuron/.style={circle, draw=blue!60, fill=blue!10, minimum size=0.4cm, inner sep=0pt},
    latent neuron/.style={circle, draw=teal!70!black, fill=teal!15, minimum size=0.4cm, inner sep=0pt},
    layer label/.style={font=\normalsize\sffamily\bfseries, align=center},
    act label/.style={font=\small\sffamily, text=black!55},
    >=stealth,
]

\foreach \i in {1,2,3} {
    \node[io neuron] (I\i) at (0, -\i*0.7 + 0.7) {};
}
\node at (0, -2.45) {$\vdots$};
\foreach \i in {4,5,6} {
    \node[io neuron] (I\i) at (0, -\i*0.7 + 0.7 - 0.5) {};
}
\node[font=\normalsize, left=0.25cm of I1] {$x_1$};
\node[font=\normalsize, left=0.25cm of I6] {$x_n$};
\node[layer label, above=0.4cm of I1] {Input};

\foreach \i in {1,2,3} {
    \node[neuron] (H1\i) at (2.2, -\i*0.7 + 0.35) {};
}
\node at (2.2, -2.45) {$\vdots$};
\foreach \i in {4,5,6} {
    \node[neuron] (H1\i) at (2.2, -\i*0.7 + 0.35 - 0.5) {};
}
\node[layer label, above=0.7cm of H11] {Encoder};

\node[latent neuron] (L1) at (4.4, -1.8) {};
\node[latent neuron] (L2) at (4.4, -2.6) {};
\node[layer label, above=1.2cm of L1] {Latent\\space};

\foreach \i in {1,2,3} {
    \node[neuron] (H2\i) at (6.6, -\i*0.7 + 0.35) {};
}
\node at (6.6, -2.45) {$\vdots$};
\foreach \i in {4,5,6} {
    \node[neuron] (H2\i) at (6.6, -\i*0.7 + 0.35 - 0.5) {};
}
\node[layer label, above=0.7cm of H21] {Decoder};

\foreach \i in {1,2,3} {
    \node[io neuron] (O\i) at (8.8, -\i*0.7 + 0.7) {};
}
\node at (8.8, -2.45) {$\vdots$};
\foreach \i in {4,5,6} {
    \node[io neuron] (O\i) at (8.8, -\i*0.7 + 0.7 - 0.5) {};
}
\node[font=\normalsize, right=0.25cm of O1] {$\hat{x}_1$};
\node[font=\normalsize, right=0.25cm of O6] {$\hat{x}_n$};
\node[layer label, above=0.4cm of O1] {Output};

\foreach \i in {1,...,6} {
    \foreach \j in {1,...,6} {
        \draw[gray!25, thin] (I\i) -- (H1\j);
    }
}
\foreach \i in {1,...,6} {
    \foreach \j in {1,2} {
        \draw[gray!25, thin] (H1\i) -- (L\j);
    }
}
\foreach \i in {1,2} {
    \foreach \j in {1,...,6} {
        \draw[gray!25, thin] (L\i) -- (H2\j);
    }
}
\foreach \i in {1,...,6} {
    \foreach \j in {1,...,6} {
        \draw[gray!25, thin] (H2\i) -- (O\j);
    }
}

\node[act label] at (1.1, 1.35) {ReLU};
\node[act label] at (7.7, 1.35) {Sigmoid};

\end{tikzpicture}}
    \caption{Schematic of the fully connected autoencoder architecture. The input layer (orange, left) is followed by the encoder, whose hidden layers (blue) progressively reduce the dimensionality until the latent space (teal, center) is reached. The decoder mirrors this structure, with hidden layers that successively increase the dimensionality back up to the output layer (orange, right), which has the same dimensionality as the input. The encoder uses ReLU activations and the decoder ends in a sigmoid activation, consistent with the non-negativity of $S(q,\omega)$. Layer widths are schematic and not drawn to the actual dimensions used in this work.}
    \label{fig:autoencoder_architecture}
\end{figure}
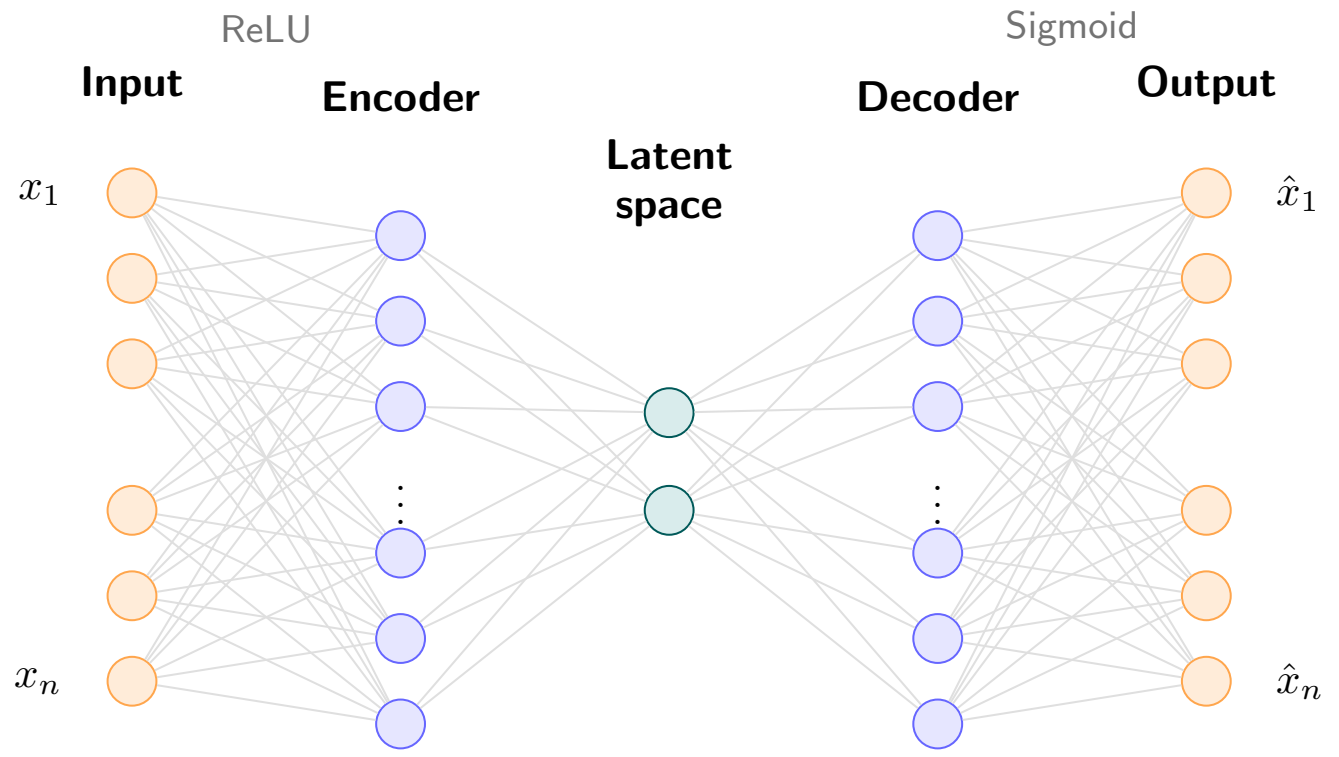

\subsection{Flat cost landscapes}

\begin{figure*}[!htbp]
    \centering
    \includegraphics[width=0.24\textwidth]{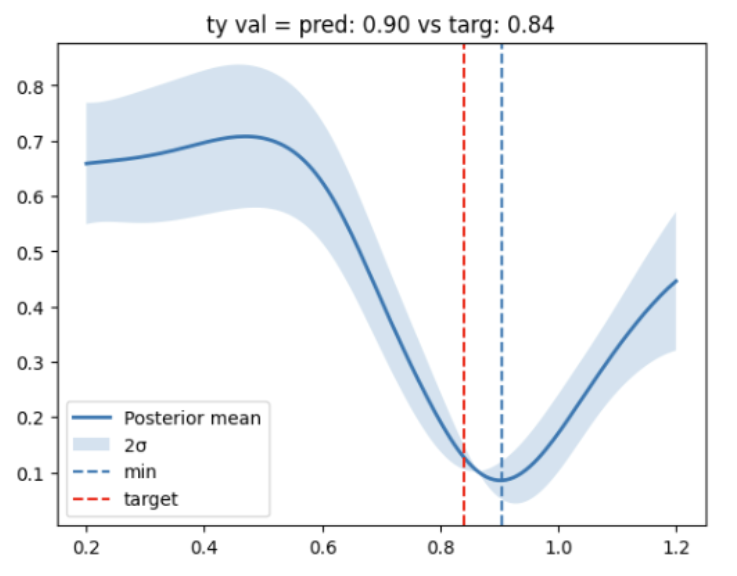}%
    \includegraphics[width=0.24\textwidth]{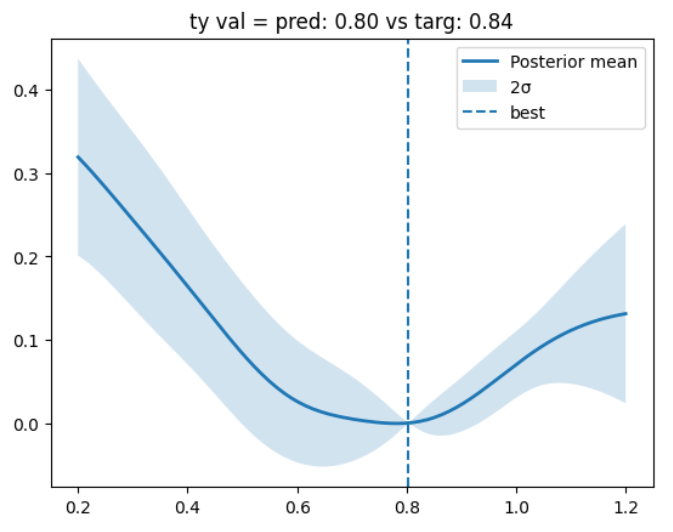}%
    \includegraphics[width=0.24\textwidth]{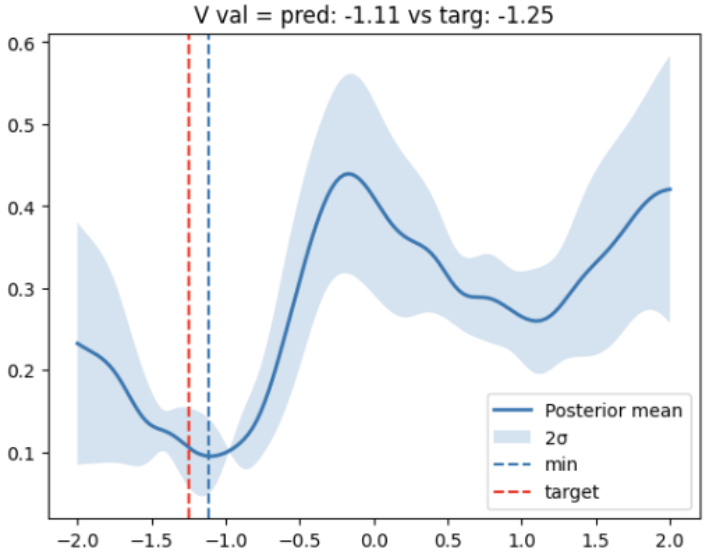}%
    \includegraphics[width=0.24\textwidth]{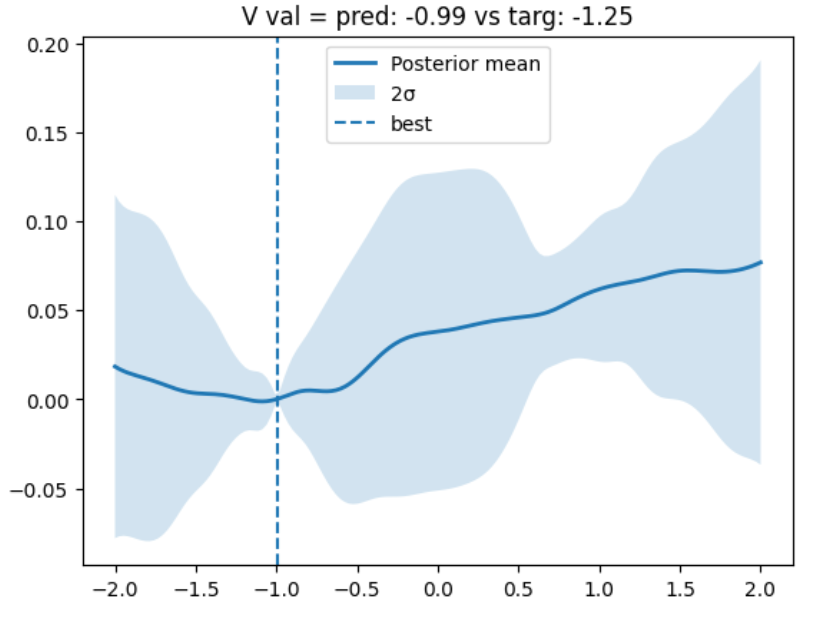}
    \caption{One-dimensional Gaussian-process cost-landscape scans (Sec.~\ref{sec:gp}) for the rung hopping $t_\perp$ (left pair) and the interaction $V$ (right pair), comparing the raw Pearson cost of Eq.~\eqref{eq:pearson_loss} evaluated on the dynamical spin structure factors themselves against the same cost evaluated on autoencoder latent vectors. In each panel the solid curve is the GP posterior mean with its $2\sigma$ uncertainty (shaded), and the dashed line marks the predicted minimum, with the target value additionally indicated in the raw-spectrum panels. The raw-spectrum scans (first and third panels) develop a well-localized minimum, while the latent-space scans (second and fourth panels) are markedly flatter, illustrating the loss of sensitivity that motivated the move to a multi-scale convolutional representation.}
    \label{fig:autoencoder_landscape}
\end{figure*}

Replacing the raw-spectrum cost with one defined on the autoencoder latent vectors degraded the one-dimensional posterior-mean scans of Sec.~\ref{sec:gp} rather than sharpening them. Figure~\ref{fig:autoencoder_landscape} compares the two cases for $t_\perp/t$ and $V/t$. The scans built from the raw dynamical spin structure factors develop a well-localized minimum close to the target value, while the corresponding scans built from the latent representations are dramatically flatter, with shallow, poorly localized minima and correspondingly broad uncertainty bands across the full parameter range, a pattern seen across all four parameters. A cost landscape this flat carries little information about where the optimum lies.

\subsection{Diagnosing the collapse}

\begin{figure}[!htbp]
    \centering
    \includegraphics[width=0.5\linewidth]{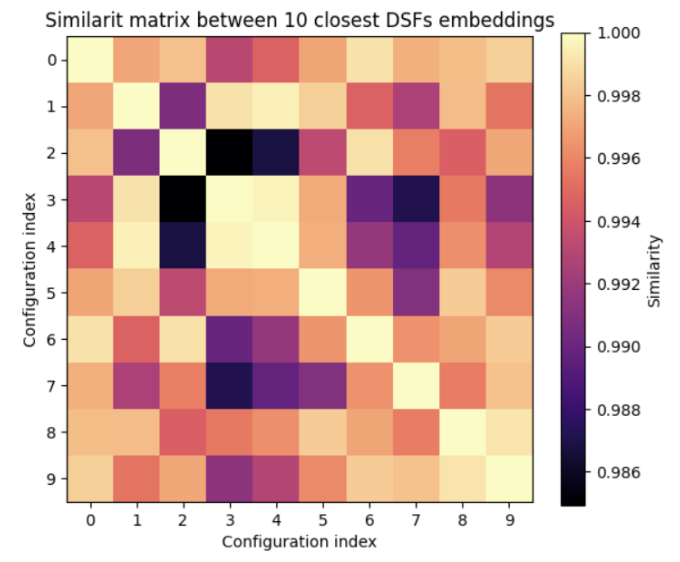}
    \caption{Similarity matrix between the latent-space embeddings of the ten dynamical spin structure factors of lowest cost encountered during one inference run. Entry $(i,j)$ is the inner product of the normalized latent vectors of configurations $i$ and $j$, with a value of unity indicating identical direction in latent space. The uniformly high similarity, including off-diagonal entries, shows that these physically distinct configurations collapse onto nearly the same latent direction, explaining the flat cost landscapes of Fig.~\ref{fig:autoencoder_landscape}.}
    \label{fig:autoencoder_similarity}
\end{figure}

The flatness of Fig.~\ref{fig:autoencoder_landscape} points to a specific failure mode. If the autoencoder mapped spectra of different Hamiltonian parameters onto nearly identical latent vectors, then varying $\boldsymbol{\theta}$ would barely move the latent representation, any cost built on it would barely change, and the resulting landscape would be flat, exactly as observed. To test this directly, the ten spectra of lowest cost encountered during one inference run, the configurations most similar to the target and therefore most in need of being told apart, were selected. Their latent vectors were normalized to unit length and assembled into a $10\times10$ similarity matrix, whose entry $(i,j)$ is the inner product of the $i$-th and $j$-th latent vectors. A value of unity indicates identical direction in latent space, and a faithfully encoding latent space should place most off-diagonal entries visibly below it. Figure~\ref{fig:autoencoder_similarity} shows the observed matrix instead, with every entry, including all off-diagonal pairs, close to unity. The ten physically distinct configurations were mapped onto nearly the same direction in latent space, confirming that the flat cost landscapes of Fig.~\ref{fig:autoencoder_landscape} reflect a genuine collapse of the encoding rather than an artifact of the Gaussian process or of the choice of cost.

\subsection{Why a fully connected architecture collapses}

The collapse is a property of the architecture rather than a failure of training, for two reasons that directly motivated the convolutional design of Sec.~\ref{sec:unet}. First, flattening the spectrum into a one-dimensional vector discards all knowledge of which pixels are neighbors in momentum and energy, so the fully connected layers treat the two-triplon dispersion, band edges, and other spatial features of $S(q,\omega)$ as an unordered list of numbers, with no architectural prior that neighboring pixels are related. Second, and more decisively, all information about a spectrum must pass through the single $12$-dimensional bottleneck, and the network is trained only to reconstruct its input under an MSE loss dominated by the bright continuum. The fine reweighting of spectral intensity that distinguishes spectra from nearby but distinct Hamiltonians contributes little to that loss, so the network is free to assign such spectra nearly the same latent vector and still reconstruct each acceptably, preserving what spectra have in common while discarding what distinguishes them, the opposite of what parameter inference requires.

The U-Net (Fig.~\ref{fig:unet}) avoids both failure modes. Its convolutional layers operate on the spectrum as a two-dimensional image, so spatial locality is built into the architecture rather than left for the network to rediscover, and its skip connections route spatially resolved feature maps from each encoder level directly to the decoder, so that information is never forced through a single bottleneck. Two spectra encoded near-identically at the deepest level can therefore remain distinguishable in the shallower feature maps, which is why the augmented cost of Eq.~\eqref{eq:augmented_cost} is assembled from a sum of comparisons across all encoder levels rather than from a single latent vector.

\section{U-Net architecture and training}
\label{app:unet}

The U-Net of Sec.~\ref{sec:unet} takes a single-channel $40 \times 160$ spectrum as input and returns a denoised spectrum of the same size. The encoder comprises three levels with $8$, $16$, and $32$ channels. Each level consists of a double convolutional block, two $3 \times 3$ convolutions of unit stride and one-pixel zero padding, each followed by batch normalization and a ReLU, and is followed by $2 \times 2$ max pooling, so that the grid contracts as $40 \times 160 \to 20 \times 80 \to 10 \times 40 \to 5 \times 20$ at the $64$-channel bottleneck. The decoder mirrors the encoder with three $2 \times 2$ transposed convolutions of stride $2$, each followed by concatenation with the encoder feature map of the same resolution through a skip connection and by a double convolutional block, and a final $1 \times 1$ convolution collapses the eight channels of the last decoder level to the single output channel. The network has $121{,}751$ trainable parameters and is deliberately kept small, since a larger denoiser could memorize the training set. The feature maps $F^{(\ell)}$ entering the multi-scale cost of Eq.~\eqref{eq:augmented_cost} are the activations of the three encoder levels taken before pooling, at resolutions $40 \times 160$, $20 \times 80$, and $10 \times 40$.

Training pairs are formed by corrupting each spectrum of the database $\mathcal{D}$ with additive Gaussian noise of standard deviation equal to $10\%$ of its maximum intensity, and the network is trained to recover the clean spectrum under the MSE loss, as described in Sec.~\ref{sec:unet}. The database is split into training and validation sets in a $90/10$ ratio, the training spectra are presented in shuffled mini-batches of $64$, and the weights are optimized with Adam at a learning rate of $10^{-5}$ for at most $50$ epochs, with early stopping once the validation loss has not improved for ten consecutive epochs and the best weights retained. The settings are collected in Table~\ref{tab:unet}.

\begin{table}[!htbp]
\centering
\caption{Architecture and training settings of the U-Net denoiser.}
\label{tab:unet}
\normalsize
\renewcommand{\arraystretch}{1.25}
\begin{tabular*}{0.55\textwidth}{@{\extracolsep{\fill}} l l @{}}
\hline
Input / output size & $40 \times 160 \times 1$ \\
Encoder levels & 3 \\
Encoder channels & 8, 16, 32 \\
Bottleneck channels & 64 \\
Convolution block & double $3 \times 3$ (BN, ReLU) \\
Downsampling & $2 \times 2$ max pooling \\
Upsampling & $2 \times 2$ transposed convolution, stride 2 \\
Output layer & $1 \times 1$ convolution \\
Trainable parameters & 121,751 \\
\hline
Noise model & Gaussian, $10\%$ of peak intensity \\
Loss & MSE \\
Optimizer & Adam, learning rate $10^{-5}$ \\
Batch size & 64 \\
Train / validation split & 90 / 10 \\
Epochs & $\le 50$, early stopping (patience 10) \\
\hline
\end{tabular*}
\end{table}

\FloatBarrier

\section{SIREN architecture and training}
\label{app:siren}

The surrogate $\Phi(q, \omega, \boldsymbol{\theta}) \approx S(q, \omega; \boldsymbol{\theta})$ of Sec.~\ref{sec:siren} is a fully connected network with six inputs, the coordinates $(q, \omega)$ and the four Hamiltonian parameters $\boldsymbol{\theta}$, five hidden layers of width $128$ with sine activations, and a linear scalar output, for a total of $67{,}073$ trainable parameters. The frequency scale $\omega_0 = 30$ multiplies the pre-activations of the first and of the hidden layers, and the weights are initialized following Ref.~\cite{Sitzmann2020}, which keeps the pre-activations of every sine of order unity through the depth and is what makes a stack of sinusoidal layers trainable. The same configuration is used for both forward models, with a separate surrogate trained on each database.

Every pixel of every spectrum in $\mathcal{D}$ provides one training point $\bigl((q, \omega, \boldsymbol{\theta}_n),\, S(q, \omega; \boldsymbol{\theta}_n)\bigr)$, $\approx 5.2 \times 10^{7}$ in total, split $80/20$ into training and validation sets. The weights are optimized with Adam at a learning rate of $10^{-4}$ for $50$ epochs under the MSE loss between predicted and simulated intensities. The MSE is used rather than the Pearson cost for the reason given for the U-Net in Sec.~\ref{sec:unet}, since the affine invariance of the correlation would leave the absolute intensity scale of $\Phi$ undetermined. At inference the weights are frozen and the cost is minimized with respect to $\boldsymbol{\theta}$ by gradient descent from $\boldsymbol{\theta}_{\mathrm{opt}}$, with the gradient obtained by automatic differentiation through the surrogate, for $10^{4}$ iterations, by which point the loss has saturated (Fig.~\ref{fig:siren_inference}). The settings are collected in Table~\ref{tab:siren}.

\begin{table}[!htbp]
\centering
\caption{Architecture and training settings of the SIREN surrogate. The same configuration is used for the extended Fermi--Hubbard and the $t$--$J$--$V$ forward models.}
\label{tab:siren}
\normalsize
\renewcommand{\arraystretch}{1.25}
\begin{tabular*}{0.55\textwidth}{@{\extracolsep{\fill}} l l @{}}
\hline
Input features & 6, $(q, \omega, \boldsymbol{\theta})$ \\
Hidden layers & 5 \\
Hidden width & 128 \\
Activation & sine, $\omega_0 = 30$ \\
Output & 1, linear \\
Trainable parameters & 67,073 \\
\hline
Training points & $\approx 5.2 \times 10^{7}$, all pixels of $\mathcal{D}$ \\
Train / validation split & 80 / 20 \\
Loss & MSE \\
Optimizer & Adam, learning rate $10^{-4}$ \\
Epochs & 50 \\
Refinement & gradient descent, $10^{4}$ iterations \\
\hline
\end{tabular*}
\end{table}

\end{document}